\RequirePackage{fix-cm}
\documentclass[12pt]{article}
\usepackage{afterpage}
\usepackage[normalem]{ulem}
\usepackage[a4paper]{geometry}
\usepackage{graphicx}	
\usepackage{verbatim} 
\usepackage{enumitem}
\usepackage{fontawesome5}
\usepackage[dvipsnames]{xcolor}
\newcommand\ignore[1]{}			
\usepackage{amsmath}
\usepackage{amssymb}
\usepackage{amsmath,amssymb}
\usepackage{amsthm}
\usepackage{tikz}
\usetikzlibrary{decorations.pathmorphing}
\usepackage{multirow}
\usepackage{slashed}
\usepackage{array}
\usepackage{amsmath,amssymb}
\usepackage{bm}         
\usepackage{longtable}
\usepackage{booktabs}
\usepackage{array}
\definecolor{DarkGreen}{RGB}{1,100,62}
\usepackage[urlcolor=black,colorlinks=true,linkcolor = black,citecolor=DarkGreen]{hyperref}
\usepackage{mathtools}
\usepackage{float}
\usepackage{fullpage}
\usepackage{braket}
\usepackage{url}

\usepackage{tabularx}

\usepackage[section]{placeins}

\usepackage{cite}
\usepackage{subcaption}
\usepackage{upgreek}
\usepackage{outlines}
\usepackage{braket}
\usepackage{appendix}
\def\0{{(0)}}
\def\1{{(1)}}
\usepackage{xspace}

\usepackage{dsfont}

\DeclareSymbolFontAlphabet{\mathbb}{AMSb}

\newcommand{\dif}{\, \mathrm{d}}
\newcommand{\I}{\mathrm{i}}

\definecolor{caribbeangreen}{rgb}{0.0, 0.8, 0.6}

\usepackage[compat=1.1.0]{tikz-feynhand}

\begin{document}

\pagestyle{plain}

\makeatletter
\@addtoreset{equation}{section}
\makeatother
\renewcommand{\theequation}{\thesection.\arabic{equation}}
\pagestyle{empty}

	\begin{flushright}
        \text{}
        \end{flushright}

\begin{center}
\phantom{a}\\
\vspace{0.8cm}

\scalebox{0.90}[0.90]{{
\fontsize{20}{30}\selectfont\bfseries
\shortstack{Complete D3-brane actions at order $(\alpha')^2$}
}}

\end{center}

\vspace{0.4cm}
\begin{center}
\scalebox{0.95}[0.95]{{\fontsize{15}{30}Federico Compagnin$^{a}$, Andreas Schachner$^{a,b}$}}
\end{center}

\begin{center}
\vspace{0.25 cm}

\textsl{$^{a}$Department of Physics, Cornell University, Ithaca, NY 14853, USA}\\
\textsl{$^{b}$Institute for Theoretical Physics, Heidelberg University, Philosophenweg 19, 69120~Heidelberg, Germany}\\

	 \vspace{1.1cm}
	\normalsize{\bf Abstract} \\[8mm]
\end{center}
\begin{center}
	\begin{minipage}[h]{15.0cm}

         We determine the corrections at order $(\alpha')^2$ to the bosonic Dirac--Born--Infeld and Wess--Zumino actions of a single D3-brane at disk level, up to and including four fields. 
        The M-theory calculation of the companion paper \cite{Compagnin:2026yal} determines these interactions for a restricted set of light-cone polarisations. 
        To obtain a covariant action, including the worldvolume gauge field, we combine this information with T-duality, S-duality, supersymmetry Ward identities and disk amplitudes.
        Among others, we compute novel tree-level scattering amplitudes involving massless closed-string states scattering off a flat D3-brane, up to four points and including RR states.
        These results, including the new disk amplitudes and couplings in both frames are available on GitHub \href{https://github.com/Federico-Compagnin/d3-brane-alpha2-couplings}{\faGithub}.
        We provide a proposal for the $(\alpha')^2$ corrections to all orders in the string coupling by organising the disk couplings according to their $\mathrm{U}(1)_{\mathrm R}$ charge and proposing a modular completion using the coefficient functions derived in \cite{Compagnin:2026yal}.
        As an application and verification, we evaluate these couplings for different background solutions.
        We also compute the potential of a D3-brane probe in the Klebanov--Strassler throat. The corrections cancel even upon adding a supersymmetry-breaking component to the imaginary self-dual three-form flux and adjusting the warp factor accordingly.

 	\end{minipage}
\end{center}
\vfill
\today
\newpage

\setcounter{page}{1}
\pagestyle{plain}
\renewcommand{\thefootnote}{\arabic{footnote}}
\setcounter{footnote}{0}
%
%
\setcounter{tocdepth}{2}

\tableofcontents

\newpage

\section{Introduction}\label{sec:intro}

A D3-brane couples differently to curvature tangent and normal to its worldvolume. This distinction is already visible in the scattering of two gravitons from a flat brane: the first correction to the Dirac--Born--Infeld (DBI) action contains a particular combination of tangent and normal curvatures, rather than the square of the ambient Riemann tensor \cite{Garousi:1996ad,Bachas:1999um}. In a general Type~IIB background, the curvature is accompanied by gradients of the axio-dilaton and by the NSNS and RR field strengths. Our aim is to determine how these fields enter the DBI and Wess--Zumino (WZ) actions of a single D3-brane at order $(\alpha')^2$, i.e., at the level of four-derivative operators.

Our starting point is the M-theory calculation of the companion paper \cite{Compagnin:2026yal}. There we described the D3-brane as an M5-brane wrapped on a two-torus and computed the one-loop response of its worldvolume modes to external supergravity fields. The sum over quantised momenta on the torus determines modular functions of its complex structure, which becomes the Type~IIB axio-dilaton. These functions contain both perturbative and D-instanton contributions. The tensor contractions that they multiply are initially known on a more restricted set of states: the light-cone calculation probes two of the four tangent directions and five of the six normal directions. For the maximally $\mathrm{U}(1)_{\mathrm{R}}$-violating couplings $RG_3^2$, $(\nabla F_5)G_3^2$ and $G_3^4$, linearised supersymmetry determines the covariant on-shell vertices once their normalisations are fixed on those states \cite{Green:2000ke,Lin:2015ixa,Compagnin:2026yal}.

The question here is how to recover the couplings of the individual physical fields. 
For example, consider a graviton and two three-forms. The charged interaction $RG_3^2$ and its complex conjugate determine the difference between the CP-even $RF_3^2$ and $RH_3^2$ couplings. Neither coupling is fixed separately, since the neutral interaction $RG_3\overline G_3$ contributes to both. T-duality gives an independent constraint on the NSNS coupling. Combining it with the charged M-theory result then gives access to the RR coupling. This example illustrates why the present calculation needs both kinds of information. 

The general strategy implemented in this paper is as follows: We first impose T-duality on the string frame NSNS action, following \cite{Garousi:2009dj,Garousi:2014oya}, and then use the charged M-theory vertices and supersymmetry Ward identities to constrain the RR interactions. We determine the combinations left undetermined by these constraints from disk amplitudes  \cite{Garousi:1996ad,Stieberger:2009hq,Bischof:2023uor}. This comparison requires a common choice of fields. For example, eliminating a Ricci tensor from a curvature-squared term by Einstein's equations also shifts couplings of the form $RG_3\overline G_3$. We therefore expand the lower-order action in the same fields and include both its induced contact terms and its full exchange diagrams. The intermediate states include not only bulk supergravity fields but also the worldvolume photon and transverse displacements.

The result is a single covariant action at the four-derivative level up to quartic order in the fields. We determine it at tree level in string frame through T-duality, and subsequently present an expression in Einstein frame in terms of $\mathrm{SL}(2,\mathbb{Z})$-covariant fields. 
We provide a list of all the couplings in Einstein frame in Appendix~\ref{app:Einstein_frame_couplings}, and give them in machine-readable form in a public repository \cite{D3couplings}.
The Einstein frame action separates into classes of definite $\mathrm U(1)_{\mathrm{R}}$ charge. The M-theory calculation supplies the dependence of each class on the string coupling, provided that the factorisation between modular functions and tensor contractions, which holds on the light-cone states, also holds for the contractions that vanish on them.

As an application, we compute the potential of a D3-brane probe in backgrounds with non-trivial fluxes. In particular, 
we explicitly demonstrate the cancellation of DBI and WZ contributions at order $(\alpha')^{2}$ for parallel stacks of D3-branes in the $\mathrm{AdS}_5\times S^5$ limit.
We subsequently show that the cancellation of the DBI and WZ contributions in the Klebanov--Strassler throat persists even in the presence of a supersymmetry-breaking $(0,3)$-component of the three-form flux $G_3$. We further consider a Euclidean D3-brane with self-dual worldvolume flux, for which the corrections vanish in agreement with the BPS bound. A complementary test is provided by a D3-brane probe in the background of a D7-brane, where the axion and dilaton vary along the two directions transverse to the D7-brane. Here, the couplings involving gradients of the axion and dilaton combine with the curvature couplings to give a vanishing correction to the probe potential. These cancellations provide non-trivial checks of the relative coefficients of interactions determined by different methods.

The paper is organised as follows. In \S\ref{sec:framework} we collect the methods: the input from M-theory, T-duality, disk amplitudes and the supersymmetry Ward identities. In \S\ref{sec:NSNS_Tduality} we determine the NSNS couplings by T-duality. In \S\ref{sec:RR_sector} we turn to the couplings with RR fields, which we determine by combining T-duality, $\mathrm{SL}(2,\mathbb Z)$ and disk amplitudes. In \S\ref{sec:covariant_action} we collect the covariant action and propose its modular completion. In \S\ref{sec:probes} we test the resulting disk couplings on D3-brane probes in several supergravity backgrounds. We conclude in \S\ref{sec:conclusions}. Appendix~\ref{app:C0C0_amplitude} works out the simplest disk amplitude, and Appendix~\ref{app:Einstein_frame_couplings} lists the couplings in Einstein frame.

\section{Determining the D3-brane action}\label{sec:framework}

In this section, we collect the tools and sources used to determine the fully covariant D3-brane action at order $(\alpha')^2$. We start from the light-cone results of \cite{Compagnin:2026yal}, obtained from a Schwinger proper-time calculation in M-theory, which capture only a subset of the kinematic information.
We then employ T-duality following \cite{Garousi:2009dj,Garousi:2014oya} to determine the missing kinematics in the NSNS sector.
For the remaining couplings, which involve RR fields, we compute disk amplitudes and extract the corresponding local couplings, cf.~\cite{Garousi:1996ad,Hashimoto:1996bf,Stieberger:2009hq,Mafra:2011nv,Mafra:2011nw,Broedel:2013aza,Mafra:2015vca,Bischof:2023uor}. Lastly, we use the supersymmetry Ward identities as in \cite{Lin:2015ixa} to verify the consistency of our results.

Throughout, indices $\alpha,\beta,\gamma,\ldots$ from the beginning of the Greek alphabet are tangent to the worldvolume of the brane, $a,b,c,\ldots$ are normal to it, and $\mu,\nu,\rho,\ldots$ run over all ten directions. Tensors are written in an orthonormal frame adapted to the brane, and repeated indices are contracted with the metric. We denote by $\gamma$ the induced metric on the worldvolume, by $\Omega_{a\alpha\beta}$ the second fundamental form, by $\widehat\nabla$ the derivative on the worldvolume, and by $\varepsilon_T$ and $\varepsilon_N$ the volume forms of the worldvolume and of its normal bundle, with $\varepsilon_T^{0123} = \varepsilon_N^{456789} = +1$.

 \subsection{The D3-brane couplings from M-theory}\label{sec:LCD3action}

We recall the results of the companion paper \cite{Compagnin:2026yal}
that enter our analysis. An M5-brane wrapped on a two-torus describes
a D3-brane in the limit of vanishing torus volume at fixed complex structure $\tau=C_0+\I \,\mathrm{e}^{-\phi}$. 
In the M-theory description, the states circulating in the loop are the Kaluza--Klein modes of the wrapped M5-brane worldvolume multiplet. Their lattice sum determines the dependence on the Type~IIB axio-dilaton $\tau$. At weak coupling, the part independent of $C_0$ contains the disk term proportional to $\tau_2$ and contributions of annulus order, whereas the non-zero Fourier modes in $C_0$ describe D$(-1)$-instantons and anti-instantons \cite{Bachas:1999um,Compagnin:2026yal}. The contraction of the external fields is fixed separately by the integral over the eight fermionic zero modes.
Four fermion bilinears saturate the integral over the eight zero modes. We denote the resulting kinematic tensor by $t_N$, where $N$ counts the vector indices carried by the four bilinears. Thus $t_8R^2$, $t_{10}RG_3^2$ and $t_{12}G_3^4$ denote particular contractions of the indicated fields fixed by the light-cone computation. Superscripts $z$ and $\bar z$ specify indices taken along the two complex basis directions of the M-theory torus \cite{Compagnin:2026yal}. For example, in $t_8^{zz\bar z\bar z}|\nabla\mathcal P|^2$ four of the eight indices are fixed in this way, leaving four to contract with $\nabla\mathcal P$ and $\nabla\overline{\mathcal P}$. We follow the index ordering and normalisations of the subsection on kinematic tensor structures in \cite{Compagnin:2026yal}. For related computations of the eight-derivative corrections to the bulk Type~IIB and Type~IIA effective actions from one-loop amplitudes in eleven-dimensional supergravity, see \cite{Liu:2022bfg} and \cite{Herderschee:2026ygp,Herderschee:2026completion}, respectively.

Through fourth order in the bulk fluctuations, the result in Einstein
frame takes the form
\begin{equation}\label{eq:effective_lagrangian}
    \frac{\mathcal L_{\mathrm{D3}}}{T_{\mathrm{D3}}\sqrt{-g}}
    = 1-\frac{(\alpha')^2\pi^3}{64}
    \Bigl[\mathcal E_0\,\Gamma_0+\Gamma_{\rm a}
    +\bigl(\mathcal E_1\,\Gamma_2+\mathcal E_2\,\Gamma_4
    +\mathrm{c.c.}\bigr)\Bigr]\, .
\end{equation}
Here $g$ is the determinant of the induced Einstein frame metric, and
the leading DBI term is written at vanishing worldvolume flux $\mathcal{F}=0$. The
common normalisation is fixed by the two-graviton disk amplitude
\cite{Bachas:1999um,Compagnin:2026yal}. The subscript on $\Gamma_Q$
denotes the total $\mathrm U(1)_{\mathrm{R}}$ charge of the external fields.
The curvature $R$ and the self-dual five-form $F_5$ are neutral,
whereas 
\begin{equation}
    G_3=\dfrac{1}{\sqrt{\tau_2}}(\dif C_2-\tau\,\dif B_2)\; ,\quad \mathcal P=\frac{\I \,\dif \tau}{2\tau_2}
\end{equation}
carry charges one and two, respectively, with $\tau_2=\mathrm{Im}(\tau)$. The functions $\mathcal E_w(\tau,\bar\tau)$ in
\eqref{eq:effective_lagrangian} are the full modular coefficients
defined in the companion paper \cite{Compagnin:2026yal}. For $Q=2w$, the modular
weight $(w,-w)$ of $\mathcal E_w$ compensates the transformation of
$\Gamma_Q$, so that their product is $\mathrm{SL}(2,\mathbb Z)$
invariant. In the weak coupling limit $\tau_2\rightarrow\infty$, the leading contribution from $\mathcal E_w(\tau,\bar\tau)$ arises from disk-level amplitudes
\begin{equation}\label{eq:EwDisk}
    \left.\mathcal E_0\right|_{\rm disk}
    =\left.\mathcal E_1\right|_{\rm disk}
    =\tfrac{1}{2}\left.\mathcal E_2\right|_{\rm disk} = \frac{\pi}{6}\tau_2\,\, .
\end{equation}

The remaining contribution $\Gamma_{\rm a}$ in \eqref{eq:effective_lagrangian} arises when the vertex operators insert equal, non-zero powers of the two conjugate Kaluza--Klein momenta in the Schwinger integral. As shown in \cite{Compagnin:2026yal}, the resulting coefficients are independent of $\tau$ and hence of annulus order in Einstein frame. These interactions are therefore not probed by the disk amplitudes considered in this work. We leave their covariant completion and their relation to the remaining contributions at annulus order to future work \cite{Compagnin:2027annulus}.

The kinematic information in \eqref{eq:effective_lagrangian} is more restricted than its modular dependence: the light-cone states probe only two of the four tangent directions and five of the six normal directions of the D3-brane. A component of a field strength with more than two tangent indices therefore vanishes on these states. For instance, the coefficient of $(\nabla_\delta H_{\alpha\beta\gamma})^2$, in which all the indices are tangent, cannot be read off from the light-cone result, and neither can that of any coupling of the components $F_{\alpha\beta\gamma\delta a}$ of the five-form. In other words, merely extending the range of the light-cone indices does not, in general, recover the missing contractions. In the companion paper \cite{Compagnin:2026yal} we went further for couplings that saturate the charge bound $|Q|=2(P-2)$, where $P$ is the number of external fields. Such couplings are called maximally $\mathrm{U}(1)_{\mathrm{R}}$-violating (MUV). By imposing the spinor projection of the oriented D3-brane on the vertices before performing the fermionic zero-mode integral, we obtained the covariant on-shell contractions for $RG_3^2$ and $(\nabla F_5)G_3^2$ at charge two, and for $G_3^4$ at charge four. We take these charged vertices as input here. For example, $RG_3^2$ fixes the charged contribution to the amplitudes for $RF_3^2$ and $RH_3^2$, but neither amplitude separately: both also receive a neutral contribution, as shown in \eqref{eq:N_pm_U}. To determine the remaining interactions in a common field basis, we supplement the M-theory result with T-duality, supersymmetry Ward identities and disk amplitudes.

\subsection{T-duality}\label{sec:sumtduality}

T-duality relates a D$p$-brane wrapped on a circle to a D$(p-1)$-brane transverse to the dual circle. Let a single circle $S^1$ extend along a compactified direction $y$. For fields independent of $y$, the two reductions must give equivalent actions when expressed in the same frames \cite{Garousi:2009dj,Garousi:2014oya}. Crucially, this requirement relates contractions that are distinct on a brane of fixed dimension: the direction $y$ is tangent to the wrapped brane but normal to its dual. For example, at linear order a two-form fluctuation $B_{\mu y}$ is mapped to a metric fluctuation $h'_{\mu y}$. A curvature coupling on one brane can therefore determine a three-form coupling on the other, even when the latter is invisible on the light-cone states of the M-theory calculation. In \S\ref{sec:NSNS_Tduality} we impose these conditions on the full NSNS action, thereby determining the missing couplings required to ensure consistency with T-duality.

In the following, we consider a D$p$-brane wrapped on the circle $S^1$, and take all fields to be independent of $y$. As explained above, T-duality along the circle gives a D$(p-1)$-brane transverse to the dual circle $\widetilde{S}^1$. We denote the dual fields by a prime and use $\mu,\nu$ for spacetime directions other than $y$. In string frame, with the circle metric in string units, T-duality implies \cite{Buscher:1987sk,Buscher:1987qj}
\begin{equation}\label{eq:buscher_nl}
\begin{aligned}
 g'_{yy} &= \frac{1}{g_{yy}}\, ,&
 \phi' &= \phi-\frac12\log g_{yy}\, ,\\
 g'_{\mu y} &= \frac{B_{\mu y}}{g_{yy}}\, ,&
 B'_{\mu y} &= \frac{g_{\mu y}}{g_{yy}}\, ,\\
 g'_{\mu\nu}
 &= g_{\mu\nu}
    -\frac{g_{\mu y}g_{\nu y}-B_{\mu y}B_{\nu y}}{g_{yy}}\, ,&
 B'_{\mu\nu}
 &= B_{\mu\nu}
    -\frac{B_{\mu y}g_{\nu y}-g_{\mu y}B_{\nu y}}{g_{yy}}\, .
\end{aligned}
\end{equation}
At two fields only the linear part of these rules is needed
\cite{Garousi:2009dj}. Expanding about a flat background with
$g_{yy}=1+h_{yy}$ and $B_2=0$ at zeroth order gives
\begin{equation}\label{eq:buscher_lin}
 h'_{yy}=-h_{yy}\, ,\qquad h'_{\mu y}=B_{\mu y}\, ,\qquad
 B'_{\mu y}=h_{\mu y}\, ,\qquad
 \delta\phi'=\delta\phi-\frac12h_{yy}\, ,
\end{equation}
while $h_{\mu\nu}$ and $B_{\mu\nu}$ are unchanged at this order.

On the brane, the gauge potential along the circle becomes the position
of the dual brane. In static gauge the map is \cite{Bergshoeff:1996cy}
\begin{equation}\label{eq:buscher_open}
 X'^{y}=2\pi\alpha' A_y\, ,\qquad
 A'_\alpha=A_\alpha\, ,\qquad X'^a=X^a\, ,
\end{equation}
where $\alpha$ runs over the common worldvolume directions and $a$ over
the directions normal to both branes. \\
Now consider the DBI volume form as an example: reducing the
determinant along $y$ gives a factor $\sqrt{g_{yy}}$, while
$2\pi\alpha'\partial_\alpha A_y$ enters the dual pullback as
$\partial_\alpha X'^y$. Since
$\mathrm{e}^{-\phi}\sqrt{g_{yy}}=\mathrm{e}^{-\phi'}$, the two reduced
densities agree:
\begin{equation}\label{eq:dbi_tdual}
 \mathrm{e}^{-\phi}\sqrt{-\det{}_{p+1}(\gamma+\mathcal F)}
 =
 \mathrm{e}^{-\phi'}\sqrt{-\det{}_{p}(\gamma'+\mathcal F')}\, .
\end{equation}

At leading order the equality follows directly from the determinant
and the dilaton shift. At order $(\alpha')^2$ we use the same comparison
in the opposite direction: we require the two reductions to agree in
order to constrain the unknown couplings. For example, a curvature
with one index along the circle can be mapped to a derivative of
$H_3$, so that a curvature coupling on one brane constrains a
three-form coupling on the other. We work in a choice of fields in
which the duality rules take the form \eqref{eq:buscher_nl} and
\eqref{eq:buscher_open}. In \S\ref{sec:tduality_rules} we apply this
requirement to the NSNS action through four fields.

\subsection{Disk amplitudes and local couplings}\label{sec:disk}

In the presence of non-trivial RR backgrounds, T-duality generally does not suffice to determine the remaining couplings. Therefore, we use scattering amplitudes as additional input in our quest for the fully covariant D-brane action at order $(\alpha')^2$. As before, we now provide a brief overview of the required methods before presenting our detailed calculation in \S\ref{sec:RR_sector}.

\subsubsection{Closed strings on the disk}

We consider the tree-level scattering of $n$ massless closed-string states off a flat D3-brane, described by a disk amplitude with $n$ vertex operators inserted in the interior of the disk.
The states carry ten-dimensional momenta $k_1,\ldots,k_n$ with $k_i^2 = 0$. The brane breaks translational invariance in the normal directions, so that only the momentum along the worldvolume is conserved,
\begin{equation}
    \sum_{i = 1}^n k_i^\alpha = 0\,,\quad D^\mu{}_\nu = \mathrm{diag}\left(\delta^\alpha{}_\beta, \,-\delta^a{}_b\right)\,,
\end{equation}
where $D$ is the reflection matrix across the worldvolume. The Mandelstam invariants of the disk are then of two kinds \cite{Garousi:1996ad,Hashimoto:1996kf, Hashimoto:1996bf,Garousi:1998fg}
\begin{equation}\label{eq:mandelstam}
    s_{ij} = \frac{\alpha'}{2}k_i\cdot k_j\,,\quad s_{i\bar j} = \frac{\alpha'}{2}k_i\cdot (D\cdot k_j)\,.
\end{equation}

On the disk the left- and right-moving parts of a closed-string vertex operator are identified by the boundary conditions \cite{Garousi:1996ad, Hashimoto:1996bf}. By the doubling trick, a closed-string state becomes a pair of open-string states on the boundary of the upper half plane, with momenta $k_i/2$ and $(D\cdot k_i)/2$, and its polarisation is split between the two. For the NSNS states the polarisation tensor $\varepsilon_{\mu\nu}$ is replaced by $\varepsilon_{\mu\rho}D^\rho{}_\nu$ and written as a sum of products of two gluon polarisations. For an RR state of field strength $F_{(n)}$ the two open strings are gluinos, and their wave functions form the bispinor
\begin{equation}
    \Psi_{(n)}^{\mathrm{RR}} = P_-\slashed{F}_{(n)}M\,,\quad \slashed{F}_{(n)} = \frac{1}{n!}F_{\mu_1\ldots\mu_n}\Gamma^{\mu_1\ldots\mu_n}\,,\qquad n=1,3,5\,,
\end{equation}
where $P_-$ is the chiral projector and $M \propto \Gamma^{0123}$ implements the reflection of the spinor indices. The polarisations of the dilaton and of the graviton are transverse, and the five-form is supplied as a single self-dual field strength. 

A disk amplitude of $n$ closed strings is in this way an amplitude of $2n$ open strings \cite{Chen:2009tr,Stieberger:2009hq}. The amplitude integrand can be written in terms of the open-string integrals of \cite{Mafra:2011nv,Mafra:2011nw}. The result is a linear combination of colour-ordered open-string amplitudes, with coefficients that are trigonometric functions of the invariants \eqref{eq:mandelstam}. Since the open-string amplitudes are in turn combinations of the amplitudes of ten-dimensional super-Yang--Mills theory, we can write
\begin{equation}\label{eq:disk_amplitude}
    \mathcal{A}_{\mathrm{disk}}(1,\ldots,n) = \sum_\rho W_\rho(s_{ij},s_{i\bar j}) A_{\mathrm{SYM}}(\rho)\,,
\end{equation}
where $\rho$ runs over a basis of $(2n-3)!$ orderings of the $2n$ open strings, $A_{\mathrm{SYM}}(\rho)$ is the colour-ordered tree amplitude of gluons and gluinos, and $W_\rho$ are functions of the closed-string invariants only. For two closed strings there is a single ordering, and \eqref{eq:disk_amplitude} reduces to the amplitude of \cite{Garousi:1996ad, Hashimoto:1996bf,Bischof:2020tnf}. For three closed strings there are six, and the weights are those given in \cite{Bischof:2023uor}. For four closed strings the basis contains $120$ orderings of eight open strings. In this work we compute their weights
at order $(\alpha')^2$, as described below.

At leading order in the low-energy expansion, the weights $W_\rho$ reproduce the amplitudes of the classical DBI and WZ actions coupled to two-derivative bulk supergravity. The first correction to the D-brane action occurs at order $(\alpha')^2$ and is proportional to $\zeta(2)$. It receives two contributions: one from the low-energy expansion of the open-string amplitudes, obtained from the Drinfeld associator \cite{Broedel:2013aza}, and one from expanding the trigonometric factors that arise when the closed-string integration contours are deformed onto the real axis. Denoting the corresponding weights by $W_\rho^{\mathrm{assoc}}$ and $W_\rho^{\mathrm{sin}}$, respectively, we obtain
\begin{equation}\label{eq:alpha'2_amplitude}
    \mathcal{A}_{\mathrm{disk}}\big|_{(\alpha')^2} = \zeta(2) \sum_\rho \left(W_\rho^{\mathrm{assoc}} + W_\rho^{\mathrm{sin}}\right)A_{\mathrm{SYM}}(\rho)\,.
\end{equation}
Both are homogeneous polynomials in the invariants \eqref{eq:mandelstam}. The super-Yang--Mills amplitudes are evaluated numerically with the Berends--Giele recursion for gluons and gluinos \cite{Berends:1987me}, see also \cite{Mafra:2015vca}.
As checks on our implementation, we verify that the colour-ordered amplitudes $A_{\mathrm{SYM}}(\rho)$ obey cyclic symmetry, the reflection identity and the Bern--Carrasco--Johansson (BCJ) relations \cite{Bern:2008qj}. For the full disk amplitude we check the on-shell Ward identities: the amplitude vanishes when a graviton or two-form polarisation is replaced by a pure-gauge polarisation, with the other external states kept physical. We also verify symmetry under the exchange of identical external states.

The low-energy expansions required for our analysis are known for some disk amplitudes. For the remaining cases, we compute the terms through order $(\alpha')^2$. For two closed strings we use the amplitude computed by \cite{Garousi:1996ad}, for the NSNS states and for the pairs of RR states $C_0C_0$, $C_2C_2$ and $F_5F_5$. We re-evaluated its traces over the gamma matrices and its expansion at order $(\alpha')^2$, and we derived the factors that arise when the five-form is supplied as a single self-dual field strength. The amplitude of one closed and two open strings is that of \cite{Hashimoto:1996kf} for an NSNS state, and that of \cite{Garousi:1998fg, Jalali:2015xca} for an RR state, and the amplitude of four open strings is the Veneziano amplitude, in the form of \cite{Wyllard:2000qe}. For three closed strings we take the weights $W_\rho $ from \cite{Bischof:2023uor}, and we re-derived them from the open-string integrals given there. The amplitudes themselves, for all the assignments of three external fields, are computed in this work. To our knowledge, no disk amplitude of three closed strings involving two RR states has appeared previously. Our results are available on GitHub \cite{D3couplings}.
For four closed strings the weights are not available in the literature, and we derived them following the prescriptions given in \cite{Bischof:2023uor}. Moving the positions of the four closed strings onto the real line gives the integrand on $420$ regions, and the monodromy relations \cite{Bjerrum-Bohr:2009ulz,Stieberger:2009hq} of the open-string integrals reduce these to the $120$ orderings of \eqref{eq:disk_amplitude}. The order-$\zeta(2)$ term of the eight-point open-string amplitude is obtained from the Drinfeld associator \cite{Broedel:2013aza}. The same construction reproduces the published terms at six and seven points \cite{Broedel:2013tta,Mafra:2016mcc}. All the amplitudes of four closed strings were instead computed in this work and are available on GitHub \cite{D3couplings}.

\subsubsection{From amplitudes to couplings}

The connected $n$-point disk amplitude in \eqref{eq:alpha'2_amplitude}
contains both a local $n$-point vertex, if present, and exchange
diagrams. At order $(\alpha')^2$, each exchange diagram contains one
vertex from the corrected brane action. All other vertices come from
the leading bulk, DBI or WZ action. Thus a brane coupling already
determined at lower multiplicity can also contribute to the
$n$-point amplitude.

\begin{figure}[t!]
\centering
\begin{tikzpicture}[
  x=0.9\linewidth,
  y=1cm,
  line width=.85pt,
  line cap=round,
  wave/.style={
    decorate,
    decoration={snake,amplitude=1.2pt,segment length=5.4pt,
                pre length=1pt,post length=1pt}
  },
  state/.style={inner sep=0pt,outer sep=0pt},
  corrected/.style={
    /tikzfeynhand/crossdot,
    fill=white,
    minimum size=9pt,
    line width=.75pt
  }
]

\foreach \centre/\arm/\kind/\ink/\titletext in {
  .14/.044/1/blue!55!black/{(a) Bulk exchange},
  .50/.044/2/blue!55!black/{(b) Brane exchange},
  .86/0/3/black/{(c) Local contact}
}{
  \begin{scope}[shift={(\centre,0)}]
    \coordinate (L) at (-\arm,0);
    \coordinate (R) at ( \arm,0);

    \foreach \v/\x/\y/\side/\j in {
      L/-.14/ 1.00/west/1,
      L/-.14/-1.00/west/2,
      R/ .14/ 1.00/east/3,
      R/ .14/-1.00/east/4
    }{
      \node[state,anchor=\side] (h\j) at (\x,\y) {$h_{\j}$};
      \draw[wave,draw=\ink,shorten >=2pt] (\v)--(h\j);
    }

    \ifnum\kind=1
      \draw[wave,draw=\ink] (L)--(R);
      \node[above=3pt] at (0,0) {$h$};
    \fi
    \ifnum\kind=2
      \draw[draw=\ink,dash pattern=on 3.5pt off 2.5pt] (L)--(R);
      \node[above=3pt] at (0,0) {$X^a$};
    \fi

    \ifnum\kind<3
      \fill[\ink] (L) circle[radius=2pt];
    \fi
    \node[corrected,draw=\ink] at (R) {};

    \node[font=\small] at (0,-1.58) {\titletext};
  \end{scope}
}
\end{tikzpicture}
\caption{Representative contributions to the four-graviton disk amplitude
at order $(\alpha')^2$. A dot denotes a leading vertex and a crossed
circle an order-$(\alpha')^2$ brane vertex. The exchanged field is
a bulk graviton $h$ in (a) and a transverse brane displacement $X^a$
in (b). In (c) all four gravitons meet at a local brane vertex.
Only one assignment of the external legs is shown.}
\label{fig:disk-contact-exchange}
\end{figure}
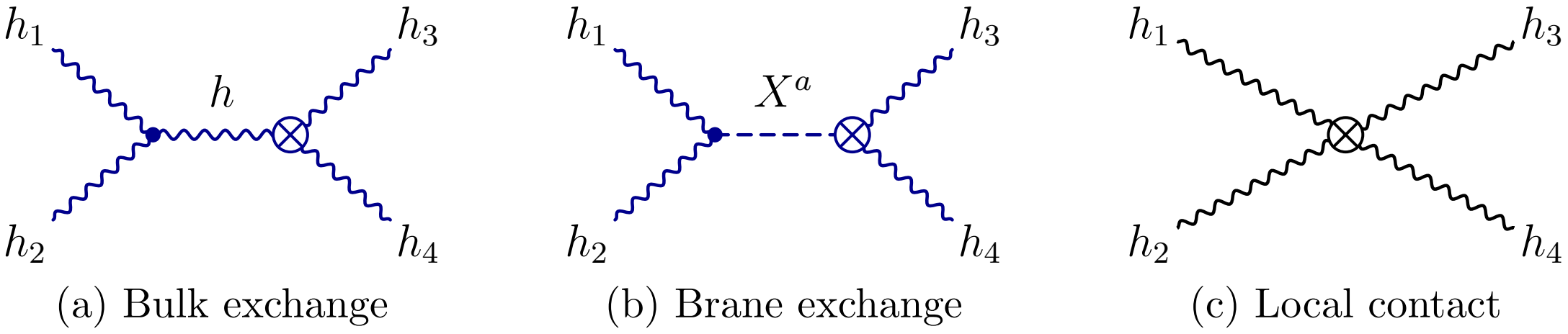

Consider, for example, the four-graviton amplitude in
Fig.~\ref{fig:disk-contact-exchange}. In (a), two external gravitons
source a bulk graviton through the Einstein three-graviton vertex.
The graviton propagates to the brane, where it couples to the other
two gravitons through a corrected cubic vertex. In (b), the two
vertices instead exchange a transverse displacement of the brane.
This distinction is visible in the poles: if $q=k_1+k_2$, the bulk
propagator has a pole at $q^2=0$, whereas the displacement propagator
has a pole at $q_\parallel^2=0$, with $q_\parallel$ the projection of
$q$ onto the worldvolume. In (c), by contrast, all four gravitons
couple at a single brane vertex.

To isolate the local vertex, we subtract the full exchange diagrams in a fixed field basis, rather than just their pole residues. A factor of $q^2$ in a bulk vertex, for instance, can cancel the propagator and leave a finite term which is still part of the exchange diagram.\footnote{We refer to Appendix~A of \cite{Liu:2025uqu} for worked examples in the context of Type II bulk eight-derivative corrections.} Nor is the entire local vertex necessarily new: the curvature-squared action fixed by the two-graviton amplitude already produces a four-graviton contact term when expanded to fourth order. It is only after accounting for both the exchanges and these induced contacts that we can identify interactions which first appear at $n$ fields.\footnote{The distinction between these contributions is already important for the bulk eight-derivative interactions, where five-point amplitudes reveal additional contractions of schematic form $H_3^2R^3$ that are not obtained by simply replacing the Riemann tensor in the four-graviton coupling by a curvature tensor with torsion \cite{Liu:2013dna,Liu:2019ses}.}

In practice, we organise this subtraction by expanding the bulk and
worldvolume fields in the number of external waves,
\begin{equation}\label{eq:wave_expansion}
    \Phi = \Phi^{(1)} + \Phi^{(2)} + \Phi^{(3)} + \dots\,.
\end{equation}
Here $\Phi^{(r)}$ denotes the part of the field of degree $r$ in the
external waves. At first order we specify the incoming waves and
include any brane fields that they source. For example, an external
$B_2$ wave can source the worldvolume photon through the combination
$\mathcal F=P[B_2]+2\pi\alpha'\,\dif A$ in the DBI action, even
when there is no external photon. At each subsequent order, we solve
the leading field equations with sources built from the lower-order
solutions. Inverting the bulk or worldvolume kinetic operator then
supplies the corresponding propagator.

To obtain the $(\alpha')^2$ piece from an amplitude, we insert this solution
into the corrected brane action and retain the disk contribution
linear in each external wave.\footnote{A closely related procedure was recently employed in \cite{Bobev:2026eight} to determine the complete bosonic eight-derivative action of eleven-dimensional supergravity from supersymmetry Ward identities.} For example, a term cubic in the fields
contributes at four points when one of its fields is replaced by
$\Phi^{(2)}$ and the other two by $\Phi^{(1)}$. This generates the
exchange of two cubic vertices illustrated in Fig.~\ref{fig:disk-contact-exchange}, with the full
propagator numerator. Expanding the same action to fourth order
also retains its induced contact terms. We subtract these known
contributions from the disk amplitude and match the remainder to
the local interactions not yet determined. Appendix~\ref{app:C0C0_amplitude}
illustrates the procedure for two external axions.

\subsection{Supersymmetry Ward identities}\label{sec:susy}

A flat D3-brane preserves sixteen of the thirty-two Type IIB
supercharges \cite{Polchinski:1995mt,Green:1996um}. Acting with any one of the preserved supercharges on
a scattering process leaves the amplitude invariant. The external
states do transform, however: a supercharge maps a boson to a
fermion, or a fermion to a boson, at the same momentum. Invariance
therefore means that the sum of the variations of the external legs
vanishes. Explicitly, if $Q$ is a preserved supercharge and
$s_1,\ldots,s_n$ are all-incoming one-particle states, then
\begin{equation}\label{eq:d3_susy_ward}
  \sum_{r=1}^{n}(-1)^{\sum_{j<r}f_j}\,
  \mathcal A_{\rm disk}(s_1,\ldots,Q s_r,\ldots,s_n)=0\, .
\end{equation}
Here $f_j=0$ for a boson and $f_j=1$ for a fermion. The sign arises
when $Q$ passes the preceding fermionic states. These are the
supersymmetry Ward identities. For example, starting with one
fermion and otherwise bosonic states, the term in which $Q$ acts
on the fermion is a purely bosonic amplitude, whereas the other
terms contain two fermions. Solving the identities together thus
relates different bosonic amplitudes without equating them pairwise.

We use the relations \eqref{eq:d3_susy_ward} to predict RR amplitudes from the NSNS action whenever the latter supplies enough independent polarisation data. The identities apply to the connected amplitude and hold separately at each order in $\alpha'$. In the disk representation \eqref{eq:disk_amplitude}, the colour-ordered super-Yang--Mills amplitudes obey the identities for each ordering, and the weights $W_\rho$ are the same for all members of the multiplet. We may therefore work directly with the amplitude restricted to order $(\alpha')^2$, which we call $\mathcal A^{(2)}$.

As a concrete example, consider the amplitude for one graviton and two self-dual five-forms.
To solve \eqref{eq:d3_susy_ward} we use the on-shell superspace of
\cite{Lin:2015ixa}, which collects the amplitudes for different
external states as coefficients of a single polynomial. At fixed
generic momenta, the three-graviton amplitude and the $hF_5F_5$
amplitude belong to the same part of this polynomial. It has $70$
independent coefficients allowed by the Ward identities.\footnote{Each
of the three legs carries eight Grassmann variables. A graviton or a
four-form potential is selected by a term of degree four on its leg,
so both amplitudes have total degree twelve. Eight supercharges
require eight common linear factors; the other eight leave eight
independent variables for the remaining degree-four polynomial.
This gives $\binom{8}{4}=70$ coefficients at fixed momenta, not
$70$ couplings in the action.}

We first evaluate the connected three-graviton amplitude of the NSNS
action of \S\ref{sec:NSNS_Tduality} at a single set
of momenta, varying only the three graviton polarisations. We choose
$70$ triples for which the resulting linear system has full rank.
Their amplitudes then determine all $70$ coefficients. Projecting
the same polynomial onto a graviton and two five-forms gives
\begin{equation}
  \mathcal A^{(2)}(h,F_5,F_5)
  =\sum_{r=1}^{70}c_r\,
    \mathcal A^{(2)}(h_1^{(r)},h_2^{(r)},h_3^{(r)})\, ,
\end{equation}
where the $c_r$ are determined by the external momenta and
polarisations, with the relative normalisation of the graviton and
RR states fixed at two points. No three-point RR disk amplitude is
used on the right-hand side. For eight choices of polarisations at
these momenta the prediction agrees with the independently evaluated
$hF_5F_5$ disk amplitude. What is predicted here is the connected
amplitude. Identifying its local $hF_5F_5$ vertex still requires
the subtraction described in \S\ref{sec:disk}.

\subsection{Ansatz and strategy}\label{sec:procedure}

Having introduced the individual ingredients of our computation, let us now explain how we combine them to determine the D3-brane action at order $(\alpha')^2$. To this end, we first introduce the ansatz for the action and the notation used throughout the remainder of this work.

We write the D3-brane action as
\begin{equation}
    S_{\mathrm{D3}} = S_{\mathrm{D3}}^{(0)} + S_{\mathrm{D3}}^{(2)} + \mathcal{O}((\alpha')^3)\,,
\end{equation}
where the superscript denotes the order in $\alpha'$. At leading order, the action is the sum of the DBI and WZ actions and reads in string frame
\begin{equation}\label{eq:SD3_0}
\begin{split}
    S_{\mathrm{D3}}^{(0)} = & {} -T_{\mathrm{D3}}\int \dif ^4\sigma\mathrm{e}^{-\phi}\sqrt{-\det\left(\gamma+\mathcal{F}\right)} \\
    & + T_{\mathrm{D3}}\int \left(P[C_4] - P[C_2]\wedge \mathcal{F} + \frac{1}{2}C_0\mathcal{F}\wedge \mathcal{F}\right)\,.
    \end{split}
\end{equation}
Here $\gamma$ is the induced string frame metric and $\mathcal{F} = P[B_2] + 2\pi\alpha'\dif A$ is the worldvolume flux, with $P$ the pullback and $A$ the worldvolume gauge potential. The corrections to the D3-brane action at order $(\alpha')^2$ take the form
\begin{equation}\label{eq:SD3_2}
    S_{\mathrm{D3}}^{(2)} = -T_{\mathrm{D3}}\, \mathcal{N}\int \dif ^4\sigma \,\mathrm{e}^{-\phi}\,\sqrt{-\gamma}\,\bigg[\mathcal{L}_{\mathrm{lift}} + \Delta\mathcal{L}\bigg]+\ldots\,,
\end{equation}
where we have displayed explicitly the disk contribution. The ellipsis denotes higher-order corrections in string perturbation theory, starting at annulus order, as well as non-perturbative contributions from D-instantons.
The normalisation factor is given by
\begin{equation}\label{eq:mathcalN}
    \mathcal{N} = -\frac{\pi^2(\alpha')^2}{24576}\,,
\end{equation}
which is fixed by the two-graviton disk amplitude in the conventions of \cite{Compagnin:2026yal}. Our starting point is the disk contribution to the effective Lagrangian \eqref{eq:effective_lagrangian} of the companion paper \cite{Compagnin:2026yal}, lifted to ten dimensions and expressed in string frame, which we denote in \eqref{eq:SD3_2} by
\begin{equation}\label{eq:Llift}
    \mathcal{L}_{\mathrm{lift}}
    \coloneqq 64\pi^2\Bigl[\Gamma_0+(\Gamma_2+2\Gamma_4+\mathrm{c.c.})\Bigr]_{\mathrm{10D,\,string}}\, .
\end{equation}
The relative factor of two multiplying $\Gamma_4$ follows from \eqref{eq:EwDisk}. By a lift we mean the following. We first decompose the light-cone tensors $t_N$ into contractions of the external fields with the metric, the reflection matrix and the Levi-Civita tensors. We then extend the range of the contracted indices to all four tangent and six normal directions of the D3-brane, replacing the metric and reflection matrix by their ten-dimensional counterparts. For the MUV couplings for which the covariant expressions were derived in \cite{Compagnin:2026yal}, we use these expressions directly. Finally, we perform the Weyl rescaling $g_{\mu\nu}^{(E)}=\mathrm{e}^{-\phi/2}g_{\mu\nu}$ to string frame, keeping all terms generated by derivatives of the dilaton. 

As discussed in \S\ref{sec:LCD3action}, the light-cone result does not, in general, determine its covariant extension uniquely. We denote by $\Delta\mathcal L$ the additional couplings required to complete $\mathcal L_{\mathrm{lift}}$ in a common choice of fields. These include contractions which vanish on the light-cone states, as well as couplings involving the worldvolume field strength $\mathcal F$ and the second fundamental form $\Omega$.

To present our results, it is convenient to organise the couplings according to the number of fields and to distinguish between NSNS and RR fields. Through quartic order, we write
\begin{equation}\label{eq:Llift_plus_DeltaL}
    \mathcal{L}_{\mathrm{lift}} + \Delta \mathcal{L}
    \simeq \sum_{n=2}^4 \sum_{N_{\mathrm{NSNS}}+N_{\mathrm{RR}}=n}
    \mathrm{e}^{N_{\mathrm{RR}}\phi}\,
    \Delta_n^{(N_{\mathrm{NSNS}},N_{\mathrm{RR}})}\, ,
\end{equation}
where $\simeq$ denotes equality up to total derivatives and terms proportional to the leading equations of motion. The superscripts count the number of NSNS and RR fields, respectively, with the worldvolume fields included in the former. We have furthermore extracted a factor of $\mathrm e^\phi$ for each RR field, which, together with the overall factor in \eqref{eq:SD3_2}, gives the expected string frame dilaton dependence $\mathrm e^{(N_{\mathrm{RR}}-1)\phi}$ of the disk couplings. Notice that the $\Delta_n^{(N_{\mathrm{NSNS}},N_{\mathrm{RR}})}$ receive contributions from both $\mathcal{L}_{\mathrm{lift}}$ and $\Delta\mathcal{L}$.

Since we write the couplings covariantly, an interaction first contributing at $n$ fields will in general also contribute at higher orders in the fluctuations. For example, expanding the contractions of $(\nabla H_3)^2$ in the metric generates couplings of two NSNS three-forms to an arbitrary number of gravitons. We include these contributions in $\Delta_2^{(2,0)}$ and reserve $\Delta_3^{(3,0)}$ for the additional cubic interactions, such as $RH_3^2$, which are not generated by expanding the quadratic action. We proceed analogously at quartic order. 

With this notation in place, we can now summarise how the individual contributions to \eqref{eq:Llift_plus_DeltaL} are determined.

\paragraph{The NSNS action.} In \S\ref{sec:NSNS_Tduality} we first restrict \eqref{eq:Llift_plus_DeltaL} to the NSNS sector and determine the remaining couplings by imposing T-duality as in \eqref{eq:tduality_criterion}. We proceed successively at two, three and four fields, retaining at each order the non-linear contributions from the couplings already determined. This also fixes the couplings involving $\mathcal F$ and $\Omega$, without requiring higher-point NSNS disk amplitudes as additional input.

\paragraph{Predictions for RR amplitudes.} In \S\ref{sec:RR_sector} we use T-duality to relate RR field strengths of different rank and S-duality to identify partners of known NSNS couplings. The latter step requires separating contributions of different $\mathrm U(1)_{\rm R}$ charge. For example, \eqref{eq:N_pm_U} shows that $RH_3^2$ and $RF_3^2$ contain the same neutral contraction but opposite charged contributions. The NSNS result and the charged $RG_3^2$ vertex from M-theory therefore determine the $RF_3^2$ combination in \eqref{eq:Delta3RR}. Simply replacing $H_3$ by $F_3$ would miss the charged contribution to their difference. Supersymmetry supplies a distinct relation: as shown in \S\ref{sec:susy}, the connected three-graviton amplitudes determine the $hF_5F_5$ amplitude at the same momenta, even though $F_5$ has no NSNS partner under S-duality.

\paragraph{Determining the remaining couplings.} Where these relations leave a coefficient undetermined, we use the disk amplitude \eqref{eq:alpha'2_amplitude} as input. Following \S\ref{sec:disk}, we subtract the contributions of the action already determined: both the contact terms induced by expanding lower-point couplings and the full exchange diagrams, including exchange of the brane photon and transverse displacements. We match the local remainder to covariant contractions in the same field basis. In this way a contact already fixed at lower order is not counted a second time as a new DBI or WZ coupling.

\paragraph{Checks and scope.} Where the symmetries predict an amplitude, comparison with the corresponding disk is an independent check. Where disk data were used to determine coefficients, we instead test the resulting connected amplitude on momenta and polarisations not used in the determination. We also evaluate the combined DBI and WZ corrections on probe backgrounds, including the D3-brane no-force test in \S\ref{sec:AdS5xS5}. The result collected in \eqref{eq:D3_disk} is a covariant representative at disk order through four fields, not a unique off-shell action. In \S\ref{sec:beyond_tree_level} we distinguish the modular coefficients fixed by the M-theory computation from the proposed extension to contractions determined only at disk order.

\section{The NSNS action at order \texorpdfstring{$(\alpha')^2$}{(alpha')²} from T-duality}\label{sec:NSNS_Tduality}

In this section, we use T-duality to determine the NSNS couplings of the D3-brane at order $(\alpha')^2$ at disk level. Our starting point is the covariant lift $\mathcal{L}_{\mathrm{lift}}$ introduced in \eqref{eq:Llift}. As we shall see, T-duality not only relates the coefficients of the various contractions already present in $\mathcal{L}_{\mathrm{lift}}$, but also determines additional couplings which cannot be inferred from the light-cone computation alone. We explain how this is achieved in \S\ref{sec:tduality_rules} and present the resulting action in \S\ref{sec:NSNS_couplings}. The RR couplings are discussed separately in \S\ref{sec:RR_sector}.

\begin{table}[!t]
\centering
\renewcommand{\arraystretch}{1.2}
\begin{tabular}{@{}c l c l@{}}
\hline
Fields & Coupling & Sector & NSNS interaction\\
\hline
\multirow{3}{*}{2} & $R^2$ & $\Gamma_0$ & $R^2$\\
 & $|\nabla G_3|^2$ & $\Gamma_0$ & $(\nabla H_3)^2$\\
 & $|\nabla\mathcal{P}|^2$ & $\Gamma_0$ & $(\nabla\partial\phi)^2$\\
\hline
\multirow{4}{*}{3} & $R|G_3|^2$ & $\Gamma_0$ & $RH_3^2$\\
 & $RG_3^2$ & $\Gamma_2$ & $RH_3^2$\\
 & $\mathcal{P}^2\nabla\overline{\mathcal{P}}$ & $\Gamma_2$ & $(\partial\phi)^2\nabla\partial\phi$\\
 & $\mathcal{P}G_3\nabla\overline{G}_3$ & $\Gamma_2$ & $\partial\phi\,H_3\nabla H_3$\\
\hline
\multirow{4}{*}{4} & $|G_3|^4$ & $\Gamma_0$ & $H_3^4$\\
 & $|G_3|^2G_3^2$ & $\Gamma_2$ & $H_3^4$\\
 & $G_3^4$ & $\Gamma_4$ & $H_3^4$\\
 & $|\mathcal{P}|^2G_3^2$ & $\Gamma_2$ & $(\partial\phi)^2H_3^2$\\
\hline
\end{tabular}
\caption{Couplings of \eqref{eq:effective_lagrangian} that contribute to the NSNS sector, ordered by the number of fields, and the schematic form of the interactions they give after the truncation \eqref{eq:nsns_truncation}.}
\label{tab:nsns_truncation}
\end{table}

The input for the T-duality analysis is the NSNS part of $\mathcal{L}_{\mathrm{lift}}$ in \eqref{eq:Llift}. It is obtained by setting the RR potentials to zero,
\begin{equation}\label{eq:nsns_truncation}
    \mathcal{P}_\mu = \frac{1}{2}\partial_\mu\phi\,,\qquad G_3 = -\I \,\mathrm{e}^{-\phi/2}H_{3}\,,\qquad \nabla G_3 = -\I \,\mathrm{e}^{-\phi/2}\left(\nabla H_{3} - \frac{1}{2}\partial\phi\, H_{3}\right)\,.
\end{equation}
The resulting couplings are collected in Table~\ref{tab:nsns_truncation}. Notice that restricting to the NSNS sector is not equivalent to restricting to the neutral sector of \eqref{eq:effective_lagrangian}. For instance, both $R|G_3|^2$ and $RG_3^2$ together with its complex conjugate contribute to $RH_3^2$, whilst the quartic interactions $H_3^4$ receive contributions from all three charge sectors $\Gamma_0$, $\Gamma_2$ and $\Gamma_4$.

Following the general discussion in \S\ref{sec:procedure}, our ansatz for the NSNS action in string frame is therefore
\begin{equation}\label{eq:SD3NSNS}
    \left.S_{\mathrm{D3}}^{(2)}\right|_{\mathrm{NSNS},\,\mathrm{disk}}
    = -T_{\mathrm{D3}}\,\mathcal{N}\int \dif^4\sigma\,\mathrm{e}^{-\phi}\sqrt{-\gamma}\,
    \big[\mathcal{L}_{\mathrm{lift}}+\Delta\mathcal{L}\big]_{\mathrm{NSNS}}\, ,
\end{equation}
where, in the notation of \eqref{eq:Llift_plus_DeltaL},
\begin{equation}\label{eq:LNSNS}
    \big[\mathcal{L}_{\mathrm{lift}}+\Delta\mathcal{L}\big]_{\mathrm{NSNS}}
    \simeq \Delta_2^{(2,0)}+\Delta_3^{(3,0)}+\Delta_4^{(4,0)}\, .
\end{equation}
Whilst the contribution of $\mathcal{L}_{\mathrm{lift}}$ to each of these terms is now known, it remains to determine the coefficients of the additional contractions in $\Delta\mathcal{L}$. To this end, we require the full action \eqref{eq:SD3NSNS}, rather than its two contributions separately, to be consistent with T-duality.

\subsection{Determining the NSNS coefficients}\label{sec:tduality_rules}

To determine the unknown coefficients in \eqref{eq:SD3NSNS}, we follow the procedure outlined in \S\ref{sec:sumtduality}. Denoting by $\mathcal T$ the transformations \eqref{eq:buscher_nl} and \eqref{eq:buscher_open}, we require
\begin{equation}\label{eq:tduality_criterion}
    \mathcal T\!\left[S_{\mathrm{D}p}^{\rm wrapped}\right]
    -S_{\mathrm{D}(p-1)}^{\rm transverse}\simeq 0\, ,
\end{equation}
where both actions are reduced on the circle and equality is understood up to worldvolume total derivatives, Bianchi identities and field redefinitions.

Before explaining how we solve \eqref{eq:tduality_criterion}, let us comment on the freedom to perform field redefinitions. A change of bulk or worldvolume fields $\psi\to\psi+(\alpha')^2\delta\psi$ induces a shift
\begin{equation}\label{eq:field_redefinition}
    S^{(2)}\longrightarrow S^{(2)}
    +(\alpha')^2\sum_\psi\int
    \frac{\delta S^{(0)}}{\delta\psi}\,\delta\psi\, ,
\end{equation}
where $S^{(0)}$ denotes the leading bulk and brane action. Consequently, two Lagrangians which differ by terms proportional to the leading equations of motion are physically equivalent. Importantly, removing such a term at a given order in the fluctuations generally induces additional interactions at higher orders. These must be retained when solving the T-duality constraints successively at two, three and four fields.

In string frame, the relevant bulk equations of motion are
\begin{equation}\label{eq:nsns_eom}
\begin{aligned}
 R_{\mu\nu}+2\nabla_\mu\nabla_\nu\phi
    -\frac14 H_{\mu\rho\sigma}H_\nu{}^{\rho\sigma}&=0\, ,\\
 \nabla^\rho H_{\rho\mu\nu}-2\nabla^\rho\phi\,H_{\rho\mu\nu}&=0\, ,\\
 R+4\nabla^2\phi-4(\nabla\phi)^2
    -\frac1{12}H_{\mu\nu\rho}H^{\mu\nu\rho}&=0\, .
\end{aligned}
\end{equation}
On the brane, varying the leading DBI action \eqref{eq:SD3_0} with respect to the gauge potential and the transverse displacements gives, respectively,
\begin{equation}
\begin{aligned}
 \partial_\alpha\!\left[
   \mathrm{e}^{-\phi}\sqrt{-\det(\gamma+\mathcal F)}\,
   \bigl[(\gamma+\mathcal F)^{-1}\bigr]^{[\alpha\beta]}
 \right]&=0\, ,\\
 \bigl[(\gamma+\mathcal F)^{-1}\bigr]^{(\alpha\beta)}
       \Omega_{\alpha\beta}{}^a
 +\nabla^a\phi
 +\frac12\bigl[(\gamma+\mathcal F)^{-1}\bigr]^{[\alpha\beta]}
       H^a{}_{\alpha\beta}&=0\, .
\end{aligned}
\end{equation}
The second equation is understood modulo the gauge-field equation. We furthermore use the Bianchi identities for the Riemann tensor, together with $\dif H_3=0$ and $\dif\mathcal F=P[H_3]$.

As an example of the interplay between different orders in the fluctuations, consider the first equation in \eqref{eq:nsns_eom}. At linear order it allows us to replace $R_{\mu\nu}$ by $-2\nabla_\mu\nabla_\nu\phi$. At the next order, however, the same replacement also generates a contribution proportional to $H_{\mu\rho\sigma}H_\nu{}^{\rho\sigma}$. In particular, eliminating a Ricci tensor from a curvature-squared interaction affects the coefficients of the cubic $RH_3^2$ couplings.

We can now describe how we determine the coefficients of $\Delta\mathcal L$ in \eqref{eq:Llift_plus_DeltaL} in practice. The computation proceeds in four steps:
\begin{enumerate}
\item \emph{Constructing the ansatz.} We supplement the NSNS truncation of $\mathcal L_{\mathrm{lift}}$ in \eqref{eq:Llift_plus_DeltaL} with the independent four-derivative contractions of $R$, $H_3$, $\nabla\phi$, $\mathcal F$, $\Omega$ and their covariant derivatives. In converting the M-theory result to string frame, traces of the tangent projector are evaluated on the D3-brane, where the original computation was performed. We subsequently write the resulting contractions in terms of the tangent and normal projectors of a D$p$-brane, taking the coefficients of the completed action to be independent of $p$.

\item \emph{Choosing the external states.} We expand about flat space and a flat brane in static gauge. At $n$ fields, we consider a superposition of $n$ plane waves, for instance
\begin{equation}
    h_{\mu\nu}=\sum_{r=1}^n\epsilon_r h_{\mu\nu}^{(r)}
    \mathrm{e}^{\I k_r\cdot x}\, ,
\end{equation}
and similarly for $B_{\mu\nu}$ and $\phi$. Here the $\epsilon_r$ are auxiliary parameters which allow us to isolate the contribution linear in each external field. The momenta satisfy
\begin{equation}
    k_r^2=0\, ,\qquad k_{r,y}=0\, ,\qquad
    \sum_{r=1}^n k_r^\alpha=0\, ,
\end{equation}
where $y$ denotes the circle direction. The last condition ensures that worldvolume total derivatives do not contribute. For each wave we impose the linearised bulk equations of motion in string frame, choosing
\begin{equation}
    k^\mu h_{\mu\nu}=0\, ,\qquad
    h_\mu{}^\mu=4\phi\, ,\qquad
    k^\mu B_{\mu\nu}=0\, .
\end{equation}
At three and four fields we furthermore restrict to polarisations which do not source the worldvolume gauge field or transverse displacements at linear order.

\item \emph{Imposing T-duality.} We evaluate the two reduced actions in \eqref{eq:tduality_criterion} on these configurations, expanding both the action and the Buscher rules to the required order. We then extract the coefficient of $\epsilon_1\cdots\epsilon_n$ in their difference. At each order, this coefficient receives a known contribution from the lift and the interactions already determined at lower orders, as well as a contribution linear in the unknown coefficients of the new contractions. For instance, at three fields we must include both the cubic expansion of the quadratic action and the quadratic part of the Buscher transformations acting on its two-field terms.

Although the individual waves satisfy the linearised equations of motion, their superposition does not satisfy the non-linear equations. We therefore include in the comparison the shifts \eqref{eq:field_redefinition} generated by the bulk and worldvolume equations of motion, allowing for independent field redefinitions on the two branes.

\item \emph{Determining the coefficients.} Each choice of momenta and polarisations gives a linear equation for the unknown coefficients and the parameters of the field redefinitions. Evaluating \eqref{eq:tduality_criterion} on sufficiently many independent configurations gives an overdetermined linear system, which we solve using exact arithmetic over finite fields and rational reconstruction.

Since some contractions vanish identically on branes of sufficiently low dimension, imposing T-duality for a single value of $p$ need not suffice. We therefore solve the constraints simultaneously for $p=3,4$ at cubic order and for $p=3,4,5$ at quartic order. As an independent check, we verify the resulting action on further configurations for $p=5$ and $p=6$, respectively, without adjusting any of the coefficients. 
\end{enumerate}

In this way we determine a representative of the NSNS action through four fields, modulo the equivalences discussed above. The comparison \eqref{eq:tduality_criterion} is performed at the level of local interactions. An independent test of the resulting action is provided by the connected disk amplitudes, for which the exchange diagrams involving both bulk and worldvolume fields must also be included, as explained in \S\ref{sec:disk}.

\subsection{The NSNS \texorpdfstring{$(\alpha')^2$}{(alpha')²} couplings from T-duality}\label{sec:NSNS_couplings}

Before presenting our results, let us comment on how our approach compares with previous applications of T-duality to higher-derivative corrections to D-brane actions. At quadratic order, our results agree with those of \cite{Garousi:2009dj}. There, the starting point was the curvature-squared interaction derived in \cite{Bachas:1999um}. Requiring consistency with linear T-duality allowed the author to determine the corresponding couplings of the NSNS two-form $B_2$, which were subsequently checked against the two-form disk amplitude.

In our case, the Schwinger computation of \cite{Compagnin:2026yal} already determines the relative coefficients of the graviton, NSNS two-form $B_2$ and dilaton couplings on light-cone states, with the overall normalisation fixed by the two-graviton disk amplitude. Consider, for instance, the couplings of two NSNS three-forms. In the field basis of \cite{Garousi:2009dj}, the light-cone computation determines the coefficients of the contractions involving $H_{\alpha\beta a}$ and $H_{abc}$, but is insensitive to the coupling $(\nabla_a H_{\alpha\beta\gamma})(\nabla^a H^{\alpha\beta\gamma})$, since only two tangent directions remain transverse to the light cone. T-duality determines its coefficient and, at the same time, provides an independent check of the relative coefficients obtained in \cite{Compagnin:2026yal}.

At cubic and quartic order, the M-theory computation likewise provides information about the bulk couplings, including those of the form $RH_3^2$ and $H_3^4$. However, determining the remaining contractions now requires the non-linear T-duality transformations \eqref{eq:buscher_nl}. Moreover, as we shall see below, at these orders the couplings of the bulk fields can no longer be determined independently of those of the worldvolume fields. The latter have previously been studied using T-duality in flat spacetime \cite{Garousi:2015mdg,Garousi:2022rcv} and, for the interactions of one closed and two open strings, in \cite{Jalali:2015xca}.

Non-linear T-duality has also been used to determine the NSNS couplings of orientifold planes at order $(\alpha')^2$ \cite{Robbins:2014ara,Garousi:2014oya}. In contrast, we impose T-duality on the D-brane action before taking the orientifold projection. Our analysis therefore also determines couplings which are projected out in the orientifold case. As a check, we have imposed the orientifold projection on our final result and found agreement with the cubic and quartic couplings of \cite{Robbins:2014ara} on the configurations tested, with the relative normalisation fixed at quadratic order.

We now present our results in order of increasing field number.

\subsubsection*{Quadratic couplings}\label{sec:tduality_two}

At quadratic order, the linear transformations \eqref{eq:buscher_lin} suffice. Within our ansatz, the two-graviton amplitude together with T-duality determines the remaining two-field couplings uniquely, up to field redefinitions and total derivatives. The former follows from the contraction $t_8R^2$ in $\Gamma_0$. Introducing the partial traces
\begin{equation}
    \widehat R_{\alpha\beta}=\gamma^{\gamma\delta}R_{\gamma\alpha\delta\beta}\,,\qquad \widehat R_{ab}=\gamma^{\alpha\beta}R_{\alpha a\beta b}\,,
\end{equation}
and the normal projection $R_{ab}$ of the Ricci tensor, we find
\begin{equation}\label{eq:L2_tdual}
\begin{split}
   \Delta_2^{(2,0)} =512\bigg[{}& 2\,\widehat R_{\alpha\beta}\widehat R^{\alpha\beta}+\frac{1}{2}(2\widehat R_{ab}-R_{ab})(2\widehat R^{ab}-R^{ab})-\frac{1}{2}(\widehat R_\alpha{}^\alpha)^2\\ 
    & -\frac{1}{2}(\widehat R_a{}^a)^2-R_{\alpha\beta ab}R^{\alpha\beta ab}
    +2(\nabla^\alpha H_{\alpha\beta a})(\nabla_\gamma H^{\gamma\beta a})\\
    &-\frac{1}{2}(\nabla_\alpha H_{\beta\gamma a})(\nabla^\alpha H^{\beta\gamma a})  -\frac{1}{6}\left(\nabla_\alpha H_{abc}\right)(\nabla^\alpha H^{abc})\bigg]\,,
\end{split}
\end{equation}
where the overall factor of $512$ follows from the normalisation of $t_8R^2$ in \cite{Compagnin:2026yal}. Using the linearised equations of motion \eqref{eq:nsns_eom} and integrating by parts along the worldvolume, we recover the quadratic couplings of \cite{Garousi:2009dj}, in agreement with the corresponding disk amplitudes \cite{Garousi:1996ad,Bachas:1999um}.

It is instructive to see how T-duality relates the curvature and three-form couplings of \eqref{eq:L2_tdual}. Consider a D3-brane wrapped on $y$, and a single metric perturbation with one leg on the circle, $h_{\mu y}=v_\mu(x)$, where $v_\mu$ does not depend on the coordinate $y$ of the circle,
and all other components of $h$, $B_2$ and $\phi$ vanishing. At linear order its curvature has exactly one leg on the circle,
\begin{equation}\label{eq:riemann_one_y}
    R_{\mu\nu\rho y} = -\frac{1}{2}\,\partial_\rho\left(\partial_\mu v_\nu-\partial_\nu v_\mu\right)\,,\qquad R_{\mu y\nu y}=0\,.
\end{equation}
By \eqref{eq:buscher_lin}, the dual configuration on the D2-brane is a pure two-form, $B'_{\mu y}=v_\mu$, whose field strength is $H'_{\mu\nu y}=\partial_\mu v_\nu-\partial_\nu v_\mu$, so that
\begin{equation}\label{eq:riemann_to_H}
    R_{\mu\nu\rho y} = -\frac{1}{2}\,\partial_\rho H'_{\mu\nu y}\,.
\end{equation}
The circle is tangent to the D3-brane and normal to the D2-brane. Take the components $R_{ab\beta y}$, where $a$ and $b$ are normal to the D3-brane, and $\beta \neq y$ is tangent to it. By \eqref{eq:riemann_to_H} they are mapped to $-\tfrac{1}{2}\partial_\beta H'_{aby}$, where all three indices of $H'_{aby}$ are normal to the D2-brane, differentiated along the brane. On each side a single term of \eqref{eq:L2_tdual} contains these components:
\begin{equation}\label{eq:L2_tdual_example}
\begin{aligned}
    \text{D3:}\qquad & -R_{\alpha\beta ab}R^{\alpha\beta ab}\;\supset\;-2R_{y\beta ab}R^{y\beta ab} = -\frac{1}{2}(\partial_\beta H'_{aby})(\partial^\beta H'^{aby})\,,\\
    \text{D2:}\qquad & -\frac{1}{6}(\nabla_\alpha H'_{abc})(\nabla^\alpha H'^{abc})\;\supset\;-\frac{1}{2}(\partial_\beta H'_{aby})(\partial^\beta H'^{aby})\,.
\end{aligned}
\end{equation}
The factor of two in the first line counts the two positions of $y$ among the tangent indices of the curvature, and the factor of three in the second one the three positions of $y$ among the normal indices of $H_3'$. The other curvature terms of \eqref{eq:L2_tdual} do not contribute, since they contain a trace over the tangent directions and $R_{\mu y \nu y} = 0$. The two lines agree, which fixes the coefficient $-1/6$ of the normal three-form coupling in terms of $R_{\alpha\beta ab}R^{\alpha\beta ab}$. The other two three-form couplings are fixed in the same way by the curvature couplings with tangent indices only.

Similarly, the transformation of $h_{yy}$ in \eqref{eq:buscher_lin} relates the graviton and dilaton couplings. Upon converting the result to Einstein frame, we recover the coefficient $1/8$ of $t_8^{zz\bar z\bar z}|\nabla\mathcal P|^2$ in $\Gamma_0$, in agreement with the Schwinger computation of \cite{Compagnin:2026yal}.

Let us now compare \eqref{eq:L2_tdual} with the two-field couplings of $\mathcal L_{\mathrm{lift}}$. Whilst the graviton and dilaton couplings agree, the three-form couplings differ by terms which vanish on light-cone states. To see this explicitly, we use the Bianchi identity $\dif H_3=0$ and integrate by parts along the worldvolume. At quadratic order, this gives
\begin{equation}\label{eq:H3_quadratic_identities}
\begin{aligned}
    \frac13(\nabla_a H_{\alpha\beta\gamma})(\nabla^a H^{\alpha\beta\gamma})
    &\simeq (\nabla_\alpha H_{\beta\gamma a})(\nabla^\alpha H^{\beta\gamma a})
    -2(\nabla^\alpha H_{\alpha\beta a})(\nabla_\delta H^{\delta\beta a})\, ,\\
    \frac13(\nabla_\delta H_{\alpha\beta\gamma})(\nabla^\delta H^{\alpha\beta\gamma})
    &\simeq (\nabla^\alpha H_{\alpha\beta\gamma})(\nabla_\delta H^{\delta\beta\gamma})\, .
\end{aligned}
\end{equation}
Using the first identity, the three-form couplings of \eqref{eq:L2_tdual} can be brought to the form given in \cite{Garousi:2009dj}. In particular, we recover the relative coefficient $-1/3$ of the contraction involving $\nabla_a H_{\alpha\beta\gamma}$ discussed at the beginning of this subsection. Using both identities, we can further express the difference between \eqref{eq:L2_tdual} and the covariant lift \eqref{eq:Llift} as
\begin{equation}\label{eq:DeltaL2}
    \Delta_2^{(2,0)}-\mathcal L_{\mathrm{lift}}\big|_{\mathrm{NSNS},2}
    \simeq -\frac{512}{3}
    (\nabla_\mu H_{\alpha\beta\gamma})(\nabla^\mu H^{\alpha\beta\gamma})\, .
\end{equation}
Here $\mu$ runs over all ten spacetime directions, and the subscript $2$ denotes the two-field part of the Lagrangian. Since $H_{\alpha\beta\gamma}$ vanishes identically on light-cone states, \eqref{eq:DeltaL2} makes explicit which contribution to the quadratic action could not be determined in \cite{Compagnin:2026yal}.

We stress that the identities \eqref{eq:H3_quadratic_identities} have been used at quadratic order only. At higher orders, commuting covariant derivatives and integrating by parts generate additional interactions. In the following, we therefore keep \eqref{eq:L2_tdual} as our choice of the non-linear representative of the quadratic couplings.

\subsubsection*{Cubic and quartic couplings}

We now turn to the cubic and quartic interactions. In contrast to the quadratic case, we need to take into account both the non-linear T-duality transformations \eqref{eq:buscher_nl} and the contributions obtained by expanding the lower-order couplings. For instance, the three-point interaction of a graviton and two NSNS two-forms receives contributions from the expansion of the $(\nabla H_3)^2$ terms in \eqref{eq:L2_tdual}, as well as from the explicit $RH_3^2$ couplings in $\Delta_3^{(3,0)}$. The former are already fixed, whilst the latter are only partially determined by the M-theory computation, cf.~Table~\ref{tab:nsns_truncation}.

A further difference arises when imposing T-duality at cubic order. Restricting our ansatz to contractions of the bulk fields $R$, $H_3$, $\nabla\phi$ and their derivatives, we find no solution to \eqref{eq:tduality_criterion}. To obtain a consistent action, we must also include couplings involving the worldvolume field strength $\mathcal F$ and the second fundamental form $\Omega$.

To understand how these enter the computation, consider a D$p$-brane wrapped on the circle. At linear order, the symmetrised derivative of $\mathcal F_{\beta y}$ is given by
\begin{equation}
    \partial_{(\alpha}\mathcal F_{\beta)y}
    =\partial_{(\alpha}B_{\beta)y}
    +2\pi\alpha'\partial_\alpha\partial_\beta A_y\, .
\end{equation}
On the dual D$(p-1)$-brane, the circle direction is normal to the worldvolume. The corresponding component of the second fundamental form in static gauge reads
\begin{equation}
    \Omega'_{\alpha\beta}{}^y
    =\partial_\alpha\partial_\beta X'^y+\Gamma'{}^y_{\alpha\beta}
    =\partial_\alpha\partial_\beta X'^y+\partial_{(\alpha}h'_{\beta)y}\, .
\end{equation}
By \eqref{eq:buscher_lin} and \eqref{eq:buscher_open}, the two expressions are mapped into one another. Notice that even for vanishing worldvolume fluctuations, the pullback of $B_2$ in $\mathcal F$ and the Christoffel symbols in $\Omega$ give non-vanishing contributions. This allows us to constrain the couplings of the worldvolume fields using external bulk states alone.

Including these contributions, we find that $\Delta_3^{(3,0)}$ consists of $54$ contractions in our choice of fields. Of these, $29$ involve only bulk fields, including eleven contractions of $RH_3^2$, whilst the remaining $25$ contain $\mathcal F$ or $\Omega$. The complete expression is given in \cite{D3couplings}.

Among the purely gravitational terms, it is worth pointing out the following contribution:
\begin{equation}\label{eq:Delta3_GB}
    \Delta_3^{(3,0)}\supset 512\left[
    (\widehat R_\alpha{}^\alpha)^2
    -4\widehat R_{\alpha\beta}\widehat R^{\alpha\beta}
    +R_{\alpha\beta\gamma\delta}R^{\alpha\beta\gamma\delta}
    \right]\, .
\end{equation}
This is the Gauss--Bonnet combination formed from the tangent components of the ambient Riemann tensor. Although quadratic in the curvature, its contribution at two fields is a worldvolume total derivative and hence its coefficient cannot be determined from the two-graviton amplitude. It is for this reason that we include it in $\Delta_3^{(3,0)}$ rather than in $\Delta_2^{(2,0)}$. Moreover, the T-duality constraints for $p=3$ alone leave its coefficient undetermined. Including those for $p=4$, we obtain a unique solution within our ansatz, modulo field redefinitions and total derivatives.

At quartic order, we proceed analogously, now keeping the contributions obtained by expanding both $\Delta_2^{(2,0)}$ and $\Delta_3^{(3,0)}$. The remaining interactions are collected in $\Delta_4^{(4,0)}$, for which we obtain $260$ contractions, including seventeen contractions of $H_3^4$. At this order we also encounter interactions involving exclusively worldvolume fields, to which we turn below. The complete result in string frame is given in \cite{D3couplings}.

Finally, we have compared the connected three- and four-point amplitudes of gravitons, dilatons and NSNS two-forms obtained from \eqref{eq:SD3NSNS} with the corresponding disk amplitudes. Including all exchange diagrams of the lower-order action, in particular those involving the worldvolume gauge field and transverse displacements, we find agreement on all configurations tested.

\subsubsection*{Comparison with open string amplitudes}\label{sec:worldvolume_fields}

An immediate consequence of the preceding analysis is that we can predict amplitudes involving external open strings. Indeed, the couplings of $\mathcal F$ and $\Omega$ were determined by imposing T-duality on configurations of bulk fields, without using any open-string scattering amplitudes as input. We can therefore test both their relative coefficients and the overall normalisation \eqref{eq:mathcalN} against independently known disk amplitudes.

\paragraph{Four open strings.} Consider first a D3-brane in flat spacetime with constant dilaton and vanishing background form fields. In this case, $\Delta_2^{(2,0)}$ and $\Delta_3^{(3,0)}$ vanish, and the relevant contributions to $\Delta_4^{(4,0)}$ consist of ten contractions of $\widehat\nabla\mathcal F$ and $\Omega$. Since the leading abelian DBI action contains no cubic interaction of the open-string fields about this background, the four-point amplitude receives only a contact contribution. Explicitly, we find
\begin{align}\label{eq:Delta4_open}
\begin{split}
    \dfrac{\Delta_4^{(4,0)}}{512} &\supset  (\widehat\nabla_\alpha\mathcal{F}_{\beta\gamma})(\widehat\nabla^\alpha\mathcal{F}^{\beta}{}_{\delta}) \left [-2(\widehat\nabla^\gamma\mathcal{F}_{\epsilon\zeta})(\widehat\nabla^\delta\mathcal{F}^{\epsilon\zeta}) +4(\widehat\nabla_\epsilon\mathcal{F}^{\gamma}{}_{\zeta})(\widehat\nabla^\epsilon\mathcal{F}^{\delta\zeta})\right ]\\
    &\quad -4(\widehat\nabla_\alpha\mathcal{F}_{\beta\gamma})(\widehat\nabla^\alpha\mathcal{F}_{\delta\epsilon})(\widehat\nabla^\beta\mathcal{F}^{\gamma}{}_{\zeta})(\widehat\nabla^\delta\mathcal{F}^{\epsilon\zeta}) -(\widehat\nabla_\alpha\mathcal{F}_{\beta\gamma})(\widehat\nabla^\alpha\mathcal{F}^{\beta\gamma})\Omega_{a\delta\epsilon}\Omega^{a\delta\epsilon}\\
    &\quad +6(\widehat\nabla_\alpha\mathcal{F}_{\beta\gamma})(\widehat\nabla^\alpha\mathcal{F}_{\delta\epsilon})\Omega_a{}^{\beta\delta}\Omega^{a\gamma\epsilon}+12(\widehat\nabla_\alpha\mathcal{F}_{\beta\gamma})(\widehat\nabla^\beta\mathcal{F}^{\alpha}{}_{\delta})\Omega_a{}^{\gamma}{}_{\epsilon}\Omega^{a\delta\epsilon}\\
    &\quad +4(\widehat\nabla_\alpha\mathcal{F}_{\beta\gamma})(\widehat\nabla_\delta\mathcal{F}^{\beta}{}_{\epsilon})\Omega_a{}^{\alpha\gamma}\Omega^{a\delta\epsilon}+4(\widehat\nabla_\alpha\mathcal{F}_{\beta\gamma})(\widehat\nabla_\delta\mathcal{F}^{\beta}{}_{\epsilon})\Omega_a{}^{\alpha\delta}\Omega^{a\gamma\epsilon}\\
    &\quad -4\,\Omega_{a\alpha\beta}\Omega^{a\alpha}{}_{\gamma}\Omega_{b}{}^{\beta}{}_{\delta}\Omega^{b\gamma\delta}+4\,\Omega_{a\alpha\beta}\Omega^{a}{}_{\gamma\delta}\Omega_{b}{}^{\alpha\beta}\Omega^{b\gamma\delta}\,.
\end{split}
\end{align}
The corresponding disk amplitude is obtained by summing the three inequivalent orderings of the open-string Veneziano amplitude. Its low-energy expansion gives \cite{Wyllard:2000qe,Garousi:2015mdg,Garousi:2022rcv}
\begin{equation}\label{eq:veneziano_amplitude_fouropen}
    \mathcal A_4^{\mathrm{disk}}
    =\mathcal A_4^{\mathrm{DBI}}\left[
    1+\frac{\pi^2(\alpha')^2}{24}(s^2+t^2+u^2)
    +\ldots\right]\, ,
\end{equation}
where $\mathcal A_4^{\mathrm{DBI}}$ denotes the amplitude obtained from the leading DBI action and
\begin{equation}
    s=-(k_1+k_2)^2\, ,\qquad
    t=-(k_1+k_3)^2\, ,\qquad
    u=-(k_1+k_4)^2\, .
\end{equation}
All momenta are incoming, massless and tangent to the brane, so that $s+t+u=0$.

For example, consider four transverse displacements with the same unit normal polarisation. Using $\Omega_{\alpha\beta}{}^a=\partial_\alpha\partial_\beta X^a$ at linear order, only the last two contractions of \eqref{eq:Delta4_open} contribute. Relative to the quartic interaction of the leading DBI action, they give
\begin{equation}
    \frac{\mathcal A_4^{(2)}}{\mathcal A_4^{\mathrm{DBI}}}
    =-1024\,\mathcal N(s^2+t^2+u^2)
    =\frac{\pi^2(\alpha')^2}{24}(s^2+t^2+u^2)\, ,
\end{equation}
in agreement with \eqref{eq:veneziano_amplitude_fouropen}. We likewise recover the amplitudes of four photons and of two photons and two transverse displacements.

\paragraph{One closed and two open strings.} A complementary test of the cubic interactions is provided by the scattering of one massless NSNS state and two massless open strings \cite{Hashimoto:1996kf,Hashimoto:1996bf,Jalali:2015xca}. Denoting by $p_\parallel$ the projection of the closed-string momentum onto the worldvolume, momentum conservation implies $p_\parallel=-(k_1+k_2)$. The corresponding disk amplitude has the low-energy expansion
\begin{equation}\label{eq:veneziano_two_open_one_closed}
    \mathcal A_3^{\mathrm{disk}}
    =\mathcal A_3^{\mathrm{DBI}}\left[
    1+\frac{\pi^2(\alpha')^2}{24}(p_\parallel^2)^2
    +\ldots\right]\, .
\end{equation}
In our action, the relevant interactions are the thirteen contractions in $\Delta_3^{(3,0)}$ containing two worldvolume fields,
\begin{equation}\label{eq:Delta3_open}
\begin{split}
    \Delta_3^{(3,0)}\supset 512\bigg[&(\widehat\nabla_\alpha\mathcal{F}_{\beta\gamma})(\widehat\nabla^\alpha\mathcal{F}^{\beta\gamma})(\nabla_\delta\nabla^\delta\phi+\widehat R_\delta{}^\delta)-4(\widehat\nabla_\alpha\mathcal{F}_{\beta\gamma})(\widehat\nabla^\alpha\mathcal{F}^{\beta}{}_{\delta})\widehat R^{\gamma\delta}\\
    &-8\,\mathcal{F}_{\alpha\beta}\,\Omega_a{}^{\alpha}{}_{\gamma}\nabla^\gamma\nabla_\delta H^{\beta a\delta}+4\,\mathcal{F}_{\alpha\beta}\,\Omega_a{}^{\alpha}{}_{\gamma}\nabla_\delta\nabla^\delta H^{\beta a\gamma}\\
    &+2\,\Omega_{a\alpha\beta}\Omega^{a\alpha\beta}\nabla_\gamma\nabla^\gamma\phi+4\,\Omega_{a\alpha\beta}\Omega_b{}^{\alpha\beta}\nabla^a\nabla^b\phi\\
    &-4\,\Omega_{a\alpha}{}^{\alpha}\Omega^{a}{}_{\beta\gamma}\widehat R^{\beta\gamma}+4\,\Omega_{a\alpha\beta}\Omega^{a\alpha}{}_{\gamma}\widehat R^{\beta\gamma}\\
    &+4\,\Omega_{a\alpha\beta}\Omega^{a}{}_{\gamma\delta}R^{\alpha\gamma\beta\delta}+4\,\Omega_{a\alpha\beta}\Omega_b{}^{\alpha\beta}\widehat R^{ab}-4\,\Omega_{a\alpha\beta}\Omega_b{}^{\alpha}{}_{\gamma}(R^{a\beta b\gamma}+R^{a\gamma\beta b})\bigg]\,,
\end{split}
\end{equation}
whereas the quadratic couplings \eqref{eq:L2_tdual} and the Gauss--Bonnet combination \eqref{eq:Delta3_GB} require at least two external bulk fields.

As an example, consider a graviton polarised entirely in the normal directions and two transverse displacements. Taking the graviton polarisation to be transverse and traceless, we have $\widehat R_{ab}=\tfrac12 p_\parallel^2 h_{ab}$ at linear order. Evaluating \eqref{eq:Delta3_open} on these states, we obtain
\begin{equation}
    \frac{\mathcal A_3^{(2)}}{\mathcal A_3^{\mathrm{DBI}}}
    =-1024\,\mathcal N(p_\parallel^2)^2
    =\frac{\pi^2(\alpha')^2}{24}(p_\parallel^2)^2\, ,
\end{equation}
in agreement with \eqref{eq:veneziano_two_open_one_closed}. More generally, we recover the order $(\alpha')^2$ contribution for the combinations of gravitons, dilatons and NSNS two-forms with photons and transverse displacements. Whenever the leading amplitude vanishes, the corresponding correction vanishes as well.

These comparisons provide independent checks of the couplings involving the worldvolume fields and of their normalisation relative to the bulk couplings determined in \cite{Compagnin:2026yal}.

\section{The RR sector}\label{sec:RR_sector}

Having determined the NSNS action by T-duality, we now turn to the couplings involving RR fields. As explained in \S\ref{sec:procedure}, some of these interactions can be inferred directly from the results of the previous section and the M-theory computation of \cite{Compagnin:2026yal}. For instance, knowing the coupling $RH_3^2$ and the difference between the $RF_3^2$ and $RH_3^2$ couplings determined by the charged interaction $RG_3^2+\mathrm{c.c.}$, we can deduce the coupling $RF_3^2$. We shall work out this example explicitly in \S\ref{sec:RR:cubic}.

In general, however, the NSNS action and the M-theory results do not suffice to determine all RR couplings. In particular, the five-form $F_5$ is invariant under S-duality and has no NSNS partner. Further constraints follow from T-duality and the supersymmetry Ward identities, whilst the remaining coefficients are determined from disk amplitudes. We summarise the different inputs entering our computation in Table~\ref{tab:Delta_overview}.

\begin{table}[t!]
\centering
\renewcommand{\arraystretch}{1.25}
{\small\begin{tabular}{@{}c l c l l@{}}
\hline
$n$ & Couplings & Action & Input & Section\\
\hline
2, 3, 4 & $\Delta_2^{(2,0)}$, $\Delta_3^{(3,0)}$, $\Delta_4^{(4,0)}$ & DBI & M-theory, T-duality & \S\ref{sec:NSNS_couplings}\\
\hline
2 & $\Delta_2^{(0,2)}$ & DBI & T-duality, S-duality, M-theory & \S\ref{sec:rr_two}\\
2 & $\Delta_2^{(1,1)}$ & WZ & T-duality, M-theory, disk & \S\ref{sec:rr_two}\\
\hline
3 & $\Delta_3^{(1,2)}$ & DBI & S-duality, M-theory, SUSY, disk & \S\ref{sec:RR:cubic}\\
3 & $\Delta_3^{(2,1)}$, $\Delta_3^{(0,3)}$ & WZ & S-duality, M-theory, T-duality, disk & \S\ref{sec:RR:cubic}\\
\hline
4 & $\Delta_4^{(2,2)}$, $\Delta_4^{(0,4)}$ & DBI & Disk & \S\ref{sec:RR:quartic}\\
4 & $\Delta_4^{(3,1)}$, $\Delta_4^{(1,3)}$ & WZ & Disk & \S\ref{sec:RR:quartic}\\
\hline
\end{tabular}}
\caption{The couplings of the D3-brane at order $(\alpha')^2$ in the notation of \eqref{eq:Llift_plus_DeltaL}, together with the inputs used to determine them. We only indicate the additional information required at each order, leaving implicit the contributions from lower-point interactions. The axion coupling \eqref{eq:CP-odd_t8R2} is included in $\Delta_3^{(2,1)}$.}
\label{tab:Delta_overview}
\end{table}

Let us first extend the T-duality transformations of \S\ref{sec:sumtduality} to the RR sector. At linear order, the RR potentials transform as \cite{Green:1996bh,Hassan:1999bv}
\begin{equation}\label{eq:buscher_rr}
    C^{\prime(n-1)}_{\mu_1\ldots\mu_{n-1}}
    = C^{(n)}_{\mu_1\ldots\mu_{n-1}y}\, ,\qquad
    C^{\prime(n+1)}_{\mu_1\ldots\mu_n y}
    = C^{(n)}_{\mu_1\ldots\mu_n}\, ,
\end{equation}
where $\mu_i\neq y$. Whilst T-duality relates RR potentials of different rank, it does not relate them to the NSNS fields. For the D3-brane, additional relations between the two sectors follow from the $\mathrm{SL}(2,\mathbb Z)$ symmetry of Type~IIB string theory.

To make these relations manifest, recall the definition of the complex three-form in \S\ref{sec:LCD3action},
\begin{equation}\label{eq:G3_def}
    G_3=\frac{\dif C_2-\tau H_3}{\sqrt{\tau_2}}
    =\mathrm e^{\phi/2}F_3-\I\mathrm e^{-\phi/2}H_3\, ,
\end{equation}
where we use the gauge-invariant RR field strengths
\begin{equation}\label{eq:field_strengths_RR_sector}
    F_1=\dif C_0\, ,\qquad
    F_3=\dif C_2-C_0H_3\, ,\qquad
    F_5=\dif C_4-C_2\wedge H_3=\star F_5\, .
\end{equation}
At quadratic order, the neutral combinations $|\nabla G_3|^2$ and $|\nabla\mathcal P|^2$ relate the couplings of the two-form potentials $B_2$ and $C_2$, and of the two scalars $\phi$ and $C_0$, respectively. At cubic order, however, both the neutral interaction $R|G_3|^2$ and the charged interaction $RG_3^2$ together with its complex conjugate contribute to $RH_3^2$. We must therefore distinguish the different charge sectors before inferring the RR couplings from their NSNS counterparts.

To what extent do these duality relations, together with the M-theory results of \cite{Compagnin:2026yal}, determine the RR couplings? As we shall see in \S\ref{sec:rr_two}, this information suffices to determine the quadratic corrections to the DBI action. At higher orders, further relations between NSNS and RR amplitudes follow from the supersymmetry Ward identities, as illustrated in \S\ref{sec:susy} for the coupling of a graviton to two five-forms.

For the remaining interactions, we require additional information from disk amplitudes \cite{Garousi:1996ad,Stieberger:2009hq,Bischof:2023uor}, computed as described in \S\ref{sec:disk}. Following the strategy outlined in \S\ref{sec:procedure}, we distinguish two cases. Whenever we can predict the connected amplitude from the above considerations, the corresponding disk computation provides an independent check. Otherwise, we use the disk amplitude to determine the missing couplings, after subtracting the contact terms and exchange diagrams generated by the lower-point action. This becomes particularly important at quartic order, where we encounter, amongst others, the couplings of four RR field strengths.

Throughout this section, we impose the self-duality of $F_5$, including both its electric and magnetic components for each external five-form state. We distinguish the corrections to the DBI and WZ actions by their behaviour under reversal of the brane orientation. In terms of the real fields, the former contain an even number of RR fields and the latter an odd number.

\subsection{Quadratic couplings}\label{sec:rr_two}

Let us begin with the couplings at quadratic order.
Starting from the expression \eqref{eq:L2_tdual} for the NSNS-sector contribution $\Delta_2^{(2,0)}$,
we add on top the couplings $\Delta_2^{(0,2)}$ of two RR fields, which correct the DBI action, and the couplings $\Delta_2^{(1,1)}$ of one RR and one NSNS field, which correct the WZ action. 
Consider first the CP-even couplings. Using \eqref{eq:G3_def}, we find
\begin{equation}\label{eq:NablaG3Full} 
	\nabla G_3 = \mathrm{e}^{\phi/2} \left (\nabla F_3+\tfrac{1}{2}(\nabla \phi)F_{3}\right ) - \I \mathrm{e}^{-\phi/2}\left (\nabla H_3-\tfrac{1}{2}(\nabla \phi)H_{3}\right )\, ,
\end{equation}
which implies
\begin{equation}\label{eq:G3_split}
    |\nabla G_3|^2 = \mathrm{e}^{\phi}\left(\nabla F_3\right)^2+\mathrm{e}^{-\phi}\left(\nabla H_3\right)^2+\ldots\,,
\end{equation}
where the ellipses denote terms involving derivatives of the dilaton which contribute from cubic order onwards.
The two-form $C_2$ therefore has the same couplings as $B_2$, with the same numerical coefficients, but different weight with respect to the dilaton.
Analogously, one shows that
\begin{equation}\label{eq:P_split}
    |\nabla\mathcal{P}|^2 = \frac{1}{4}\left[\left(\nabla\partial\phi\right)^2+\mathrm{e}^{2\phi}\left(\nabla F_1\right)^2\right]+\ldots\,,\qquad F_1=\dif C_0\,,
\end{equation}
so that the quadratic couplings for the axion $C_{0}$ are in one-to-one correspondence with those of the dilaton $\phi$.
In making this comparison, we first express \eqref{eq:L2_tdual} in Einstein frame, since the string frame metric itself transforms under S-duality.
The situation is clearly different for the five-form $F_{5}$ which has no NSNS partner.
Its couplings are instead constrained by T-duality, since \eqref{eq:buscher_rr} relates $F_5$ on the D3-brane to the even forms on the D2- and D4-branes, and through them to $F_1$ and $F_3$.
The remaining coefficient is fixed by the M-theory result of \cite{Compagnin:2026yal}, as we explain below.
Collecting these three contributions, we find
\begin{equation}\label{eq:L2_rr}
\begin{split}
    \Delta_2^{(0,2)} ={} 512\bigg[& \left(\nabla_\alpha F_\beta\right)\left(\nabla^\alpha F^\beta\right)
    +2\left(\nabla^\alpha F_{\alpha\beta a}\right)\left(\nabla_\gamma F^{\gamma\beta a}\right)\\
    & -\frac{1}{2}\left(\nabla_\alpha F_{\beta\gamma a}\right)\left(\nabla^\alpha F^{\beta\gamma a}\right)-\frac{1}{6}\left(\nabla_\alpha F_{abc}\right)\left(\nabla^\alpha F^{abc}\right)\\
    &+\frac{1}{48}\left(\nabla_\gamma F_{\alpha\mu\nu\rho\sigma}\right)\left(\nabla^\gamma F^{\alpha\mu\nu\rho\sigma}\right)-\frac{1}{12}\left(\nabla_\mu F_{a\alpha\beta\gamma\delta}\right)\left(\nabla^\mu F^{a\alpha\beta\gamma\delta}\right)\bigg]\,.
\end{split}
\end{equation}
The rank of each RR field strength is indicated by the number of its indices. In the last line of \eqref{eq:L2_rr}, $\mu,\nu,\rho,\sigma$ run over all ten spacetime directions, whereas $\alpha,\beta,\gamma,\delta$ and $a$ are tangent and normal indices, respectively. As anticipated, the three-form couplings follow from those in \eqref{eq:L2_tdual} upon replacing $H_3$ by $F_3$, with the appropriate dilaton dependence extracted according to \eqref{eq:Llift_plus_DeltaL}.

Of the six coefficients left free by T-duality, five are fixed by the two-form and scalar relations above. The remaining coefficient multiplies an interaction involving only $F_5$. We fix this coefficient by requiring agreement with the light-cone contraction $t_{10}(\nabla F_5)^2$ of \cite{Compagnin:2026yal}. The two-RR disk amplitude \cite{Gubser:1996wt,Garousi:1996ad} then provides an independent check. Appendix~\ref{app:C0C0_amplitude} gives a separate check of the coefficient of the axion coupling.

The couplings of one RR and one NSNS field are odd under reversal of the brane orientation. They were studied in \cite{Garousi:2010ki} using the disk amplitude of one RR and one NSNS state. For $p=3,\ldots,6$, the T-duality conditions \eqref{eq:tduality_criterion} and \eqref{eq:buscher_rr} reduce the $15$ structures in our ansatz to five independent combinations. The terms involving $R\nabla F_5$ and $\nabla F_3\nabla H_3$ can also be compared with the CP-odd contractions of \cite{Compagnin:2026yal} on the light-cone states. 
To determine the remaining coefficients, we make use of the disk amplitude of one RR and one NSNS state \cite{Garousi:2010ki}.
In our conventions the resulting WZ couplings are
\begin{equation}\label{eq:L2_wz}
\begin{split}
   \Delta_2^{(1,1)} ={}512\bigg[& \frac{1}{6}\,\varepsilon^{\alpha\beta\gamma\delta}(\nabla^b F_{a\alpha\beta\gamma\delta})(\widehat R^{a}{}_{b}+\nabla^a\nabla_b\phi)+\frac{1}{3}\,\varepsilon^{\alpha\beta\gamma\delta}(\nabla_\lambda F_{ab\beta\gamma\delta})R_\alpha{}^{\lambda ab}\\
    &-\frac{1}{3}\,\varepsilon^{\alpha\beta\gamma\delta}(\nabla^a F_{\beta\gamma\delta})(\nabla^\lambda H_{\alpha a\lambda})-\frac{1}{2}\,\varepsilon^{\alpha\beta\gamma\delta}(\nabla^\lambda F_{a\gamma\delta})(\nabla^a H_{\alpha\beta\lambda})\\
    &+\frac{1}{6}\,\varepsilon^{abcdef}(\nabla^\lambda F_{def})(\nabla_a H_{bc\lambda})\bigg]\,.
\end{split}
\end{equation}
The first line agrees with the D3-brane couplings of \cite{Jalali:2016xtv}. In string frame the dilaton term $\nabla\nabla \phi$ enters together with $\widehat R^{ab}$. With one RR field the factor $\mathrm e^\phi$ in \eqref{eq:Llift_plus_DeltaL} cancels the overall $\mathrm e^{-\phi}$ in the action.

With \eqref{eq:L2_tdual}, \eqref{eq:L2_rr} and \eqref{eq:L2_wz} the action is now complete at quadratic order.
For completeness, let us collect the results as follows
\begin{equation}
    S_{\mathrm{D3}}^{(2)}\big|_{\mathrm{quadratic}} = -T_{\mathrm{D3}}\,\mathcal{N}\int\dif ^4\sigma\sqrt{-\gamma}\bigg[\mathrm{e}^{-\phi}\Delta_2^{(2,0)} + \mathrm{e}^\phi\Delta_2^{(0,2)} + \Delta_2^{(1,1)}\bigg]\,.
\end{equation}
In the remainder of this section
we successively add the full set of couplings involving three and four fields.

\subsection{Cubic couplings}\label{sec:RR:cubic}

Consider first the interaction of a graviton and two RR three-forms. Expanding the quadratic action \eqref{eq:L2_rr} in the metric already gives rise to cubic interactions through the inverse metrics and the connections entering the covariant derivatives. In addition, the quadratic couplings contribute to the corresponding amplitude through exchange diagrams. Following the procedure described in \S\ref{sec:disk}, we account for both contributions and determine which additional curvature couplings are required.

In \eqref{eq:effective_lagrangian} the relevant interactions are $R |G_3|^{2}$ and $R G_3^2$ together with its complex conjugate.
Suppressing the detailed tensor contractions and keeping only the CP-even part,
we can write (setting $C_{0}=0$ for simplicity)
\begin{equation}\label{eq:N_pm_U}
	c_0\, R |G_3|^{2} + \tfrac{c_2}{2}\, \bigl (R G_3^2+R \overline{G}_3^2\bigr ) = \mathrm{e}^{-\phi}\left(c_0-c_2\right)RH_{3}^{2}+\mathrm{e}^{\phi}\left(c_0+c_2\right)RF_{3}^{2}\, ,
\end{equation}
where $c_0$ and $c_2$ denote the coefficients of the neutral interaction and the real part of the charged interaction, respectively. Whilst the neutral interaction contributes equally to both couplings, the charged interaction enters with opposite signs.
The difference between the two interactions is therefore determined entirely by the charged coupling.\footnote{An analogous observation was made for the bulk interactions $H_3^2R^3$ and $F_3^2R^3$ in \cite{Liu:2019ses,Liu:2022bfg}. In particular, the difference between their tree-level kinematic structures, upon identifying the three-forms and extracting the appropriate dilaton dependence, is determined entirely by the MUV contraction $t_{18}$.}

Using the covariant expression for $RG_3^2$ derived in \cite{Compagnin:2026yal}, we find, in our conventions,
\begin{equation}\label{eq:Delta3RR}
    \left.\Delta_3^{(1,2)}\right|_{RF_3^2}
    \simeq \left.\Delta_3^{(3,0)}\right|_{RH_3^2,\,H_3\to F_3}
    -\frac{1}{576}\,t_{10}RF_3^2\, .
\end{equation}
Here and in the following equation, we retain only the CP-even part of the covariant $t_{10}$ contraction. The absolute value of the numerical coefficient follows from the coefficient $1/2304$ in Eq.~(4.10) of \cite{Compagnin:2026yal}, together with a factor of two from adding the complex conjugate and another factor of two from taking the difference in \eqref{eq:N_pm_U}. Explicitly, we have (cf.~\S\ref{sec:LCD3action})
\begin{align}
    \label{eq:U_tensor}
-\dfrac{t_{10}RF_{3}^{2}}{512\times 1152} &=  \frac{1}{2}R_{\alpha\beta\gamma\delta}F^{\alpha\beta}{}_{a}F^{\gamma\delta a}-\frac{1}{2}R_{\alpha\beta ab}F^{\alpha\beta}{}_{c}F^{abc}-R_{\alpha\beta ab}F^{\alpha a}{}_{\gamma}F^{\beta b\gamma}\nonumber\\
    &\quad -\widehat R_{\alpha\beta}F^{\alpha\gamma}{}_{a}F^{\beta}{}_{\gamma}{}^{a}+\frac{1}{2}\widehat R_{ab}F^{a\alpha\beta}F^{b}{}_{\alpha\beta}-\frac{1}{2}\widehat R_{ab}F^{acd}F^{b}{}_{cd}\\
    &\quad +\frac{1}{4}\widehat R_\alpha{}^\alpha F^{\beta\gamma a}F_{\beta\gamma a}-\frac{1}{12}\widehat R_\alpha{}^\alpha F^{abc}F_{abc}-\frac{1}{24}\varepsilon^{\alpha\beta\gamma\delta}_T \varepsilon^{abcdef}_N R_{\alpha\beta ab}F_{\gamma\delta c}F_{def}\,. \nonumber
\end{align}
We can independently check this result using T-duality. To this end, we impose \eqref{eq:tduality_criterion} for $p=3,4,5$, using \eqref{eq:buscher_rr} together with its non-linear completion. Omitting the charged contribution, we find no solution to the T-duality constraints. Including the combination of contractions on the right-hand side of \eqref{eq:U_tensor} with an undetermined coefficient, T-duality fixes this coefficient to $2\times512$, in agreement with \eqref{eq:Delta3RR}.

Equation~\eqref{eq:Delta3RR} does not yet determine the interactions of the worldvolume fields. To relate these to their NSNS counterparts, we must also transform the worldvolume gauge field. At $C_0=0$ the S-duality transformation in Einstein frame acts as
\begin{equation}\label{eq:Tduality_worldvolume}
    \phi \to -\phi\,,\quad B_2\to C_2 \,,\quad \mathcal{F}\to \widetilde{\mathcal{F}}\,,
\end{equation}
where the dual worldvolume field strength is \cite{Tseytlin:1996it,Green:1996qg}
\begin{equation}\label{eq:dual_fieldstrength_photon}
    \widetilde{\mathcal{F}} = C_0\mathcal{F} + \mathrm{e}^{-\phi} \star \mathcal{F} + \mathcal{O}(\mathcal{F}^3)\,,\quad \dif \left(\widetilde{\mathcal{F}}-C_0\mathcal{F}\right) = P[F_3] - P[\dif C_0]\wedge \mathcal{F}\,.
\end{equation}
We apply this transformation to the neutral couplings and add the charged contribution separately, as in \eqref{eq:Delta3RR}. For an external dilaton or axion we must also include the interaction $\mathcal P G_3\nabla\overline G_3+\mathrm{c.c.}$ of \cite{Compagnin:2026yal}. We find agreement with the disk for the connected amplitude of a dilaton and two RR three-forms on the states tested.

For the five-form it is useful to distinguish the prediction of a connected amplitude, such as the one in \S\ref{sec:susy}, from the actual expression for a local coupling. The latter requires the notion of contact terms induced by the quadratic action and the full exchange diagrams, including those involving the bulk Chern--Simons interaction. In varying a self-dual five-form we must also vary the metric entering the Hodge star. For instance, the couplings of an axion, a graviton and a five-form include
\begin{equation}
    \Delta_3^{(1,2)} \supset -512\,F^\gamma F_{\gamma\alpha\beta ab}R^{\alpha\beta ab}\, .
\end{equation}
We give the cubic contractions in \cite{D3couplings}.

We now turn to the cubic corrections to the WZ action, involving either one or three RR fields and contributing to $\Delta_3^{(2,1)}$ \cite{Becker:2010ij,Garousi:2011ut,Becker:2011ar,BabaeiVelni:2016lpf} and $\Delta_3^{(0,3)}$, respectively. Let us first return to the three-form couplings in \eqref{eq:N_pm_U}. The covariant expression for $RG_3^2$ derived in \cite{Compagnin:2026yal} also contains contractions with a single Levi-Civita tensor and an additional factor of $\I$. Upon adding the complex conjugate, these give rise to interactions involving one $F_3$ and one $H_3$. As in the CP-even case, the full coupling receives both neutral and charged contributions. For instance, combining entry $16$ of Table~\ref{tab:E-3-0-wz} with entry $7$ of Table~\ref{tab:E-3-2-wz}, we obtain
\begin{equation}\label{eq:RFH_WZ}
\begin{aligned}
    64\I\,\varepsilon_T^{\alpha\beta\gamma\delta}
    R_{\gamma\delta}{}^{bc}\,
    G_{abc}\left(\overline G_{\alpha\beta}{}^a
    +G_{\alpha\beta}{}^a\right)+\mathrm{c.c.} =256\,\varepsilon_T^{\alpha\beta\gamma\delta}
    R_{\gamma\delta}{}^{bc}\,
    H_{abc}F_{\alpha\beta}{}^a\, .
\end{aligned}
\end{equation}
We give the complete $RF_3H_3$ coupling and its decomposition into interactions of definite charge in \S\ref{sec:disk_action}.

The worldvolume gauge field gives rise to further CP-odd interactions. For instance, at $C_0=0$, \eqref{eq:dual_fieldstrength_photon} maps $\mathcal F$ to $\mathrm e^{-\phi}\star\mathcal F$ to linear order in the worldvolume field strength. A term containing one $\mathcal F$ and one $H_3$ thus gives rise to a coupling of $\star\mathcal F$ and $F_3$. For instance, at $\phi = 0$,
\begin{equation}
    2048\left(\widehat\nabla_\alpha\mathcal F_{\beta\gamma}\right)H^{\alpha\beta}{}_{\delta}\,R^{\gamma\epsilon\delta}{}_{\epsilon}
    \;\longrightarrow\;
    2048\left(\widehat\nabla_\alpha(\star\mathcal F)_{\beta\gamma}\right)F^{\alpha\beta}{}_{\delta}\,R^{\gamma\epsilon\delta}{}_{\epsilon}\,.
\end{equation}
In this way we obtain the cubic couplings of the worldvolume gauge field contributing to the WZ action. The part $C_0\mathcal F$ of \eqref{eq:dual_fieldstrength_photon} contributes only from four fields on.

One interaction involves the axion potential $C_0$ itself, rather than its field strength $F_1$. This is the CP-odd curvature coupling \cite{Green:1996dd,Cheung:1997az,Craps:1998tw}
\begin{equation}\label{eq:CP-odd_t8R2}
\begin{split}
    \mathcal{L}_{C_0R^2} & = -256\,C_0\,\varepsilon_T^{\alpha\beta\gamma\delta}\left[\left(R_T\right)_{\alpha\beta\epsilon\zeta}\left(R_T\right)_{\gamma\delta}{}^{\epsilon\zeta}-\left(R_N\right)_{\alpha\beta ab}\left(R_N\right)_{\gamma\delta}{}^{ab}\right]\\[0.5em]
    &  = -8192\pi^2\,C_0\star\!\left[p_1(T)-p_1(N)\right]\,,
    \end{split}
\end{equation}
where
\begin{equation}
	p_1(L)=-\frac{1}{8\pi^2}\operatorname{tr}\left(R_L\wedge R_L\right)
\end{equation}
is the first Pontryagin class of a bundle $L$ with curvature $R_L$.
The curvatures of the tangent and normal bundles are \cite{Bachas:1999um}
\begin{equation}
    \begin{split}
        \left(R_T\right)_{\alpha\beta\gamma\delta} & = R_{\alpha\beta\gamma\delta} + \Omega_{a\alpha\gamma}\Omega^a{}_{\beta\delta} - \Omega_{a\alpha\delta}\Omega^a{}_{\beta\gamma}\,,\\[0.5em]
        \left(R_N\right)_{\alpha\beta ab} & = R_{\alpha\beta ab} + \Omega_{a\alpha\epsilon}\Omega_{b\beta}{}^{\epsilon}-\Omega_{b\alpha\epsilon}\Omega_{a\beta}{}^\epsilon\,.
    \end{split}
\end{equation}
We include this interaction in $\Delta_3^{(2,1)}$ and discuss its completion beyond tree level in \S\ref{sec:beyond_tree_level}. The terms quadratic in $\Omega$ do not contribute to the amplitude of an axion and two gravitons. They first give rise to contact terms of the form $C_0\Omega^2 R$ at four fields.

For three RR fields, T-duality leaves three free coefficients in our ansatz. We determine them from the disk amplitudes with external field strengths $F_1F_3^{2}$, $F_1F_5^{2}$, $F_3^{2}F_5$ and $F_5^{3}$. The resulting interactions carry the common factor $\mathrm e^{2\phi}$ in string frame, as follows from \eqref{eq:Llift_plus_DeltaL} and the overall factor $\mathrm e^{-\phi}$ in the action. The explicit contractions are given in \cite{D3couplings}.

\subsection{Quartic couplings}\label{sec:RR:quartic}

At the level of the quartic action, there are $20$ combinations of two RR and two NSNS fields and $9$ involving four RR fields correcting the DBI action, see Tables~\ref{tab:E-4-0-dbi}, \ref{tab:E-4-2-dbi} and~\ref{tab:E-4-4-dbi} in App.~\ref{app:Einstein_frame_couplings}. To determine the corresponding quartic interactions, we use direct computations of disk amplitudes following the procedure of \S\ref{sec:disk} and \S\ref{sec:procedure}.
That is, starting from the connected amplitude,
we remove the contributions generated by the lower-point action.
In particular, this includes the quartic contact terms obtained by expanding the lower-point couplings. We then determine the additional interactions required to reproduce the amplitudes, allowing for both bulk and worldvolume fields.

Consider, for example, two dilatons and two RR three-forms. The term proportional to $P[C_2]\wedge\mathcal F$ in the leading WZ action allows an external RR two-form to source the worldvolume photon. A quartic vertex with one $F_3$, two dilatons and one $\mathcal F$ can therefore contribute to the same amplitude as a contact interaction with two RR three-forms and two dilatons. The former vertex belongs to the WZ action, whereas the latter belongs to the DBI action. In the representation of \cite{D3couplings} the two contributions involve $18$ and $37$ contractions, respectively.

Can we also obtain the coupling of four five-forms from the Type~IIB supersymmetry directly? In the bulk, with only the metric and the five-form turned on, the component of order $\theta^4$ contains the tensor \cite{Green:2003an,Paulos:2008tn,Liu:2022bfg}
\begin{equation}
\begin{aligned}
\widetilde{\mathcal R}_{\mu\nu\rho,\sigma\kappa\lambda}
={}&\frac18 g_{\rho\lambda}C_{\mu\nu\sigma\kappa}
+\frac{\I }{48}\nabla_\mu F_{\nu\rho\sigma\kappa\lambda} \\
&+\frac{1}{768}\left(
F_{\mu\nu\rho\chi\omega}F_{\sigma\kappa\lambda}{}^{\chi\omega}
-3F_{\mu\nu\lambda\chi\omega}F_{\sigma\kappa\rho}{}^{\chi\omega}
\right)\, ,
\end{aligned}
\end{equation}
where $C_{\mu\nu\sigma\kappa}$ is the ten-dimensional Weyl tensor. Antisymmetrisation within each of the two index triples $(\mu,\nu,\rho)$ and $(\sigma,\kappa,\lambda)$, as well as symmetrisation under their interchange, is understood. We have used the self-duality of $F_5$ and the projection described in App.~B.2 of \cite{Liu:2022bfg}. The corresponding bulk interactions at order $(\alpha')^3$ are contained in $t_{24}\widetilde{\mathcal R}^{\,4}$ \cite{Green:2005qr,Paulos:2008tn,Liu:2022bfg}. The analogous expression on the D3-brane would be $\mathcal E_0\,t_{12}^{\rm D3}\widetilde{\mathcal R}^{\,2}$, with $t_{12}^{\rm D3}$ the CP-even contraction over the eight fermionic zero modes selected by the brane.

Whilst this expression reproduces the quadratic couplings, we find that it does not reproduce the disk amplitude of four five-forms. To understand why, recall that on the D3-brane the supersymmetry Ward identities relate amplitudes involving both bulk and worldvolume fields \cite{Lin:2015ixa}. For instance, each external five-form can source a transverse displacement through the coupling to $C_4$ in \eqref{eq:SD3_0}. The interaction of four such displacements in \eqref{eq:Delta4_open} therefore contributes to the four-five-form amplitude, but is absent from the square of the bulk supercurvature. We have verified that the discrepancy persists even for polarisations for which the linear source for the displacements vanishes. Hence, the supersymmetric completion of the curvature-squared interaction on the D3-brane requires additional couplings beyond those obtained by projecting the bulk superfield. We determine the quartic five-form coupling from the disk amplitude and test its contribution to the D3-brane potential in \S\ref{sec:AdS5xS5}.

In the CP-odd sector, we consider a further $32$ combinations of external states involving one or three RR fields. The corresponding interactions are listed in Tables~\ref{tab:E-4-0-wz}, \ref{tab:E-4-2-wz} and~\ref{tab:E-4-4-wz} in App.~\ref{app:Einstein_frame_couplings}. As above, we first include the contributions generated by the lower-point action. For example, the coupling of $C_0$ to two curvatures in \eqref{eq:CP-odd_t8R2} already contributes to the amplitude of an axion and three gravitons. In our choice of fields no additional local interaction is required for this amplitude. For one five-form and three gravitons the second fundamental form becomes essential. The corresponding terms in \cite{D3couplings} contain one $F_5$ and three factors of $\Omega$, see Table~\ref{tab:E-4-0-wz}. They contribute even for a fixed embedding, since $\Omega$ contains the ambient connection. 

Combining the DBI and WZ interactions, we find agreement with the connected disk amplitudes on the states tested, within the numerical accuracy of the comparison. As explained in \S\ref{sec:procedure}, we distinguish the states used to determine the coefficients from those reserved for this comparison. In \S\ref{sec:disk_action} we perform a separate check of the change to Einstein frame.

\section{The covariant D3-brane action}\label{sec:covariant_action}

We now collect the DBI and WZ couplings of \S\ref{sec:NSNS_Tduality} and \S\ref{sec:RR_sector} in a single action in Einstein frame. We first give the result at disk level and then ask which of its coefficients can be determined beyond tree level to all orders in the string coupling using the M-theory calculation of \cite{Compagnin:2026yal}.

\subsection{The action at disk level}\label{sec:disk_action}

In string frame it was convenient to distinguish the couplings by their number of RR fields. To compare with \eqref{eq:effective_lagrangian}, we instead use the Einstein frame metric, with induced metric $\gamma_E=P[g^{(E)}]$, and combine the three-forms and the gradients of the two scalars into $G_3$ and $\mathcal P$. For the worldvolume gauge field we proceed in the same way. The field strength $\mathcal F$ and its dual $\widetilde{\mathcal F}$ of \eqref{eq:dual_fieldstrength_photon} form a doublet under $\mathrm{SL}(2,\mathbb Z)$. In analogy with \eqref{eq:G3_def}, the combination
\begin{equation}\label{eq:W_def}
    \mathcal{W} = \frac{\widetilde{\mathcal{F}}-\tau \mathcal{F}}{\sqrt{\tau_2}} = \mathrm{e}^{-\phi/2}\left(\star \mathcal{F}-\I \mathcal{F}\right) + \mathcal{O}(\mathcal{F}^3)
\end{equation}
has charge one. The curvature, the five-form and the second fundamental form are neutral. With these conventions the D3-brane action at disk level, including the corrections at order $(\alpha')^2$, reads
\begin{equation}\label{eq:D3_disk}
    \begin{split}
        S_{\mathrm{D3}} = \,& -T_{\mathrm{D3}}\int \dif ^4\sigma\,\sqrt{-\det\left(\gamma_E+\mathrm{e}^{-\phi/2}\mathcal{F}\right)} \\
        & + T_{\mathrm{D3}}\int \left( P[C_4] - P[C_2]\wedge \mathcal{F} + \frac{1}{2}C_0\mathcal{F}\wedge \mathcal{F}\right)\\
        & + 8192\,\pi^2T_{\mathrm{D3}} \,\mathcal{N}\int C_0\left[p_1(T)-p_1(N)\right]\\
        & - T_{\mathrm{D3}}\, \mathcal{N}\int \dif ^4\sigma\,\sqrt{-\gamma_E}\;\tau_2\Bigl[\Lambda_0+\bigl(\Lambda_2+\Lambda_4+\mathrm{c.c.}\bigr)\Bigr] \,. 
    \end{split}
\end{equation}
Here $\mathcal N$ is given in \eqref{eq:mathcalN}. The first two lines reproduce the leading DBI and WZ actions \eqref{eq:SD3_0} in Einstein frame, whilst the remaining two lines contain the corrections of order $(\alpha')^2$.
The corrections are given through quartic order in the fields. In \eqref{eq:D3_disk}, $\Lambda_0$ is real and already includes the complex conjugate contributions, whereas for $\Lambda_2$ and $\Lambda_4$ these are displayed explicitly.
The interactions of definite charge $\Lambda_Q$ generally contribute to both the DBI and WZ actions. As an example, let us return to the CP-odd curvature coupling $RF_3H_3$ of \S\ref{sec:RR:cubic}. Collecting the corresponding terms in \eqref{eq:D3_disk}, we find
\begin{equation}\label{eq:RFH_WZ_disk}
    \left.S_{\mathrm{D3}}^{(2)}\right|_{RF_3H_3}
    = -T_{\mathrm{D3}}\,\mathcal N
    \int\dif^4\sigma\,\sqrt{-\gamma_E}\,\tau_2\,
    \mathcal K(F_3,H_3)\, ,
\end{equation}
where, using the Schouten identities in four and six dimensions, the contractions can be written as
\begin{equation}\label{eq:RFH_explicit}
\begin{aligned}
    \frac{1}{256}\mathcal K(F_3,H_3)
    ={}& \frac{1}{3}\varepsilon_N^{abcdef}F_{abc}
    \left(H_{\alpha\beta d}R_{ef}{}^{\alpha\beta}
    -H_{deg}R_{hf}{}^{hg}\right)\\
    &+\varepsilon_T^{\alpha\beta\gamma\delta}
    \biggl[
    F_{\alpha\beta}{}^{a}
    \left(H_{abc}R_{\gamma\delta}{}^{bc}
    -H_{\lambda\sigma a}R_{\gamma\delta}{}^{\lambda\sigma}\right)\\
    &\qquad+\frac{2}{3}R_{\alpha}{}^{a\lambda\sigma}
    \left(F_{\lambda\sigma a}H_{\beta\gamma\delta}
    -H_{\lambda\sigma a}F_{\beta\gamma\delta}\right)\\
    &\qquad+2R_{\delta}{}^{b\lambda a}
    \left(F_{\alpha\beta a}H_{\lambda\gamma b}
    +H_{\alpha\beta a}F_{\lambda\gamma b}\right)
    \biggr]\, .
\end{aligned}
\end{equation}
To identify the contributions of definite charge, we invert \eqref{eq:G3_def},
\begin{equation}
    F_3=\frac{1}{2}\mathrm e^{-\phi/2}
    \left(G_3+\overline G_3\right)\, ,\qquad
    H_3=\frac{\I}{2}\mathrm e^{\phi/2}
    \left(G_3-\overline G_3\right)\, .
\end{equation}
Substituting these expressions into \eqref{eq:RFH_explicit}, the dilaton factors cancel between the two three-forms. Since $\mathcal K$ is linear in each of its arguments, we obtain
\begin{equation}\label{eq:RFH_charges}
\begin{aligned}
    \mathcal K(F_3,H_3)
    ={}&-\frac{\I}{4}\bigl[\mathcal K(G_3,\overline G_3)
                  -\mathcal K(\overline G_3,G_3)\bigr]\\
       &+\frac{\I}{4}\bigl[\mathcal K(G_3,G_3)
                  -\mathcal K(\overline G_3,\overline G_3)\bigr]\, .
\end{aligned}
\end{equation}
Separating the neutral and charged contributions according to \eqref{eq:D3_disk}, we thus have
\begin{equation}\label{eq:RFH_WZ_sectors}
    \mathcal K(F_3,H_3)
    =\left.\Lambda_0\right|_{RG_3\overline G_3}
    +\left(\left.\Lambda_2\right|_{RG_3^2}
    +\mathrm{c.c.}\right)\, ,
\end{equation}
where only the CP-odd contractions are understood. By \eqref{eq:RFH_charges}, only the antisymmetric part of $\mathcal K$ contributes to the neutral interaction. Explicitly, we find
\begin{equation}\label{eq:RFH_WZ_neutral}
\begin{aligned}
    \frac{1}{128}\left.\Lambda_0\right|_{RG_3\overline G_3}
    ={}&\operatorname{Im}\biggl\{
    \frac{1}{3}\varepsilon_N^{abcdef}G_{abc}
    \left(\overline G_{\alpha\beta d}R_{ef}{}^{\alpha\beta}
    -\overline G_{deg}R_{hf}{}^{hg}\right)\\
    &+\varepsilon_T^{\alpha\beta\gamma\delta}
    \biggl[
    G_{\alpha\beta}{}^{a}
    \left(\overline G_{abc}R_{\gamma\delta}{}^{bc}
    -\overline G_{\lambda\sigma a}
    R_{\gamma\delta}{}^{\lambda\sigma}\right)\\
    &\qquad +\frac{4}{3}R_{\alpha}{}^{a\lambda\sigma}
    G_{\lambda\sigma a}\overline G_{\beta\gamma\delta}
    \biggr]\biggr\}\, .
\end{aligned}
\end{equation}
Conversely, only the symmetric part of $\mathcal K$ contributes to the charge-two interaction. The terms involving the purely tangential component $G_{\beta\gamma\delta}$ therefore cancel, leaving
\begin{equation}\label{eq:RFH_WZ_charged}
\begin{aligned}
    \frac{1}{64\I}\left.\Lambda_2\right|_{RG_3^2}
    ={}&\frac{1}{3}\varepsilon_N^{abcdef}G_{abc}
    \left(G_{\alpha\beta d}R_{ef}{}^{\alpha\beta}
    -G_{deg}R_{hf}{}^{hg}\right)\\
    &+\varepsilon_T^{\alpha\beta\gamma\delta}
    \biggl[
    G_{\alpha\beta}{}^{a}
    \left(G_{abc}R_{\gamma\delta}{}^{bc}
    -G_{\lambda\sigma a}
    R_{\gamma\delta}{}^{\lambda\sigma}\right)\\
    &\qquad+4R_{\delta}{}^{b\lambda a}
    G_{\alpha\beta a}G_{\lambda\gamma b}
    \biggr]\, .
\end{aligned}
\end{equation}
Equation~\eqref{eq:RFH_WZ_charged} reproduces, on shell, the CP-odd part of the covariant MUV interaction $RG_3^2$ derived in \cite{Compagnin:2026yal}. The M-theory computation therefore determines the charged contribution to $RF_3H_3$, but not the neutral interaction \eqref{eq:RFH_WZ_neutral}.

To determine the $\Lambda_Q$, we require the connected amplitudes of \eqref{eq:D3_disk} to agree with those of the string frame action, including the exchange diagrams at each order. We solve the resulting linear systems modulo large primes and reconstruct the coefficients as rational numbers. Evaluating the resulting amplitudes in finite-field arithmetic, we find exact agreement between the two descriptions on all configurations tested at two, three and four fields, including amplitudes involving photons and transverse displacements. Table~\ref{tab:charge-counts} gives the number of entries in each sector.

\begin{table}[t!]
\centering
\begin{tabular}{c|rrr|r}
Fields & $\Lambda_0$ & $\Lambda_2$ & $\Lambda_4$ & Total \\
\hline
$2$ & $16$ & $0$ & $0$ & $16$ \\
$3$ & $130$ & $41$ & $0$ & $171$ \\
$4$ & $714$ & $455$ & $23$ & $1192$ \\
\hline
Total & $860$ & $496$ & $23$ & $1379$
\end{tabular}
\caption{Number of entries in the Einstein frame tables of \cite{D3couplings}. Complex conjugates are not counted separately. These counts depend on the choice of contractions. The axion coupling \eqref{eq:CP-odd_t8R2} is given separately.}
\label{tab:charge-counts}
\end{table}

We give the contractions and their coefficients in \cite{D3couplings}, separately for the DBI and WZ couplings and arranged by charge and number of fields. The coupling of the undifferentiated axion to the curvature in \eqref{eq:CP-odd_t8R2} is written separately in \eqref{eq:D3_disk}, since it cannot be expressed locally in terms of $\mathcal P$ alone. We discuss this term in \S\ref{sec:beyond_tree_level}.

\subsection{The action beyond tree level}\label{sec:beyond_tree_level}

What can we infer about the couplings in \eqref{eq:D3_disk} beyond tree level? Under $\mathrm{SL}(2,\mathbb Z)$ an interaction of charge $Q=2w$ requires a coefficient of modular weight $(w,-w)$. This fixes its transformation law, but not the function itself.

Further information comes from the M-theory computation of \cite{Compagnin:2026yal}. For the terms proportional to $\Gamma_0$, $\Gamma_2$ and $\Gamma_4$ in \eqref{eq:effective_lagrangian}, the sum over Kaluza--Klein momenta gives the functions $\mathcal E_0$, $\mathcal E_1$ and $\mathcal E_2$, respectively. The sum depends on the torus momenta inserted by the vertices, whereas the integral over fermionic zero modes contracts the polarisations. In particular, the covariant on-shell couplings $RG_3^2$ and $(\nabla F_5)G_3^2$ carry $\mathcal E_1$, whilst $G_3^4$ carries $\mathcal E_2$. For the remaining bulk interactions, the M-theory computation determines the modular dependence of the combinations probed in light-cone gauge. The disk amplitudes determine additional contractions, but do not by themselves fix their modular completion.

With the exception of the four-open-string interactions discussed below, we propose that the additional contractions in each $\Lambda_Q$ carry the same modular coefficient as the corresponding M-theory couplings. This leads us to the following modular completion of the disk interactions\footnote{It is important to distinguish the modular completion of interactions of definite charge from that of interactions involving only NSNS or RR fields. For instance, the bulk eight-derivative couplings of schematic form $H_3^2R^3$ exhibit different kinematic structures at tree level and one loop \cite{Liu:2013dna,Liu:2019ses}. As shown in \cite{Liu:2022bfg}, this difference can be understood from the distinct modular coefficients multiplying the charged and neutral three-form couplings. By contrast, the five-point interactions involving gravitons and axio-dilatons exhibit the same kinematic structures at both orders \cite{Liu:2025uqu}.}
\begin{equation}\label{eq:D3_modular}
    S^{(2)}_{\mathrm{D3}}=-T_{\rm D3}\,\mathcal N'\int\dif ^4\sigma\,\sqrt{-\gamma_E}\;\Bigl[\mathcal E_0\,\Lambda_0+\Bigl(\mathcal E_1\,\Lambda_2+\tfrac12\,\mathcal E_2\,\Lambda_4+\mathrm{c.c.}\Bigr)\Bigr]+S_{C_0R^2}\,.
\end{equation}
The normalisation $\mathcal N'=6\mathcal N/\pi=-\pi(\alpha')^2/4096$ and the factor of $1/2$ multiplying $\mathcal E_2$ follow directly from \eqref{eq:EwDisk}.

There can also be interactions which have no disk contribution. An example is provided by the finite neutral terms collected in $\Gamma_{\rm a}$ in \eqref{eq:effective_lagrangian}. Their coefficients are of annulus order, and their contractions need not be proportional to those in $\Lambda_0$. A constant shift of $\mathcal E_0$ would add a multiple of $\Lambda_0$ and would not in general account for these terms. We have not included them in \eqref{eq:D3_modular}. Establishing their covariant form and their relation to the full annulus amplitude requires further input \cite{Compagnin:2027annulus}.

An important distinction arises for the interactions of the worldvolume fields. For the coupling of one graviton and two photons in \eqref{eq:Delta3_open}, the modular dependence predicted by \eqref{eq:D3_modular} agrees with the result obtained from supersymmetry and S-duality in \cite{Lin:2015ixa}. The four-photon coupling in \eqref{eq:Delta4_open}, on the other hand, corresponds to the eight-derivative interaction $D^4F^4$, which is not protected by supersymmetry. Its leading one-instanton contribution agrees with the conjecture of \cite{Green:2000ke}, whereas the multi-instanton contributions computed in \cite{Scheinpflug:2026vaw} disagree with the prediction of $\mathcal E_0$. We therefore leave the modular completion of \eqref{eq:Delta4_open} undetermined.

The last term in \eqref{eq:D3_modular} requires a separate discussion. A constant shift of $C_0$ in \eqref{eq:CP-odd_t8R2} changes the action by a multiple of the difference of the Pontryagin numbers of the tangent and normal bundles, recall \eqref{eq:CP-odd_t8R2}. The completion proposed in \cite{Bachas:1999um} involves the phase of the Dedekind eta function,
\begin{equation}\label{eq:dedekind_eta}
    \eta(\tau)=q^{1/24}\prod_{n=1}^{\infty}\left(1-q^n\right)\,,\qquad  q=\mathrm e^{2\pi\mathrm i\tau}\, .
\end{equation}
In the orthonormal frame of \S\ref{sec:framework} the proposed coupling is
\begin{equation}\label{eq:SC0R2}
\begin{split}
 S_{C_0R^2}={}&512\,T_{\mathrm{D3}}\,\mathcal N'\int\mathrm d^4\sigma\,\sqrt{-\gamma_E}\,
     \arg\eta(\tau)\,\varepsilon_T^{\alpha\beta\gamma\delta}\\[0.5em]
 &\times\bigl[(R_T)_{\alpha\beta\epsilon\zeta}(R_T)_{\gamma\delta}{}^{\epsilon\zeta}
       -(R_N)_{\alpha\beta ab}(R_N)_{\gamma\delta}{}^{ab}\bigr]\, .
\end{split}
\end{equation}
At weak coupling $\arg\eta(\tau)=\pi C_0/12+\mathcal O(\mathrm e^{-2\pi\tau_2})$ on a fixed branch allowing us to recover the coefficient of \eqref{eq:CP-odd_t8R2} with the overall sign of the action in \eqref{eq:D3_disk}.

The phase of $\eta$ is not invariant under $\mathrm{SL}(2,\mathbb Z)$. For product geometries with trivial normal bundle, it was shown in \cite{Bachas:1999um} that the $\tau$-dependent variation of the CP-odd curvature coupling is cancelled by the duality anomaly of the massless worldvolume fermions and the Maxwell field \cite{Witten:1995gf}. The remaining constant phase imposes a topological condition on the first Pontryagin number. We do not address the cancellation of the anomaly for general embeddings.

To compare this coupling with the M-theory result, let us vary the axio-dilaton once. Using $\mathcal P=\mathrm i\,\mathrm d\tau/(2\tau_2)$ we obtain
\begin{equation}
    \mathrm d\log\eta(\tau)=\frac{\pi\tau_2}{6}E_2^{\rm hol}(\tau)\,\mathcal P\, ,\qquad
    E_2^{\rm hol}(\tau)=1-24\sum_{n\geq1}\sigma_1(n)q^n\, ,
\end{equation}
where $\sigma_1(n)$ is the sum of the positive divisors of $n$. The variation of the phase is the imaginary part of this expression. On the other hand, the modular function of weight $(1,-1)$ in \cite{Compagnin:2026yal} is
\begin{equation}
    \mathcal E_1=\frac{\pi\tau_2}{6}\left(E_2^{\rm hol}-\frac{3}{\pi\tau_2}\right)
    =\frac{\pi\tau_2}{6}E_2^{\rm hol}-\frac12\, .
\end{equation}
Thus the coefficient of $\mathcal P$ in $\mathrm d\log\eta$ agrees with $\mathcal E_1$ at disk order, but differs from it by a constant of annulus order. This comparison by itself does not determine the contribution of the massless worldvolume fields.

\section{D3-brane probes}\label{sec:probes}

The disk amplitudes determine interactions around flat space. We now ask how these interactions contribute to the energy of a D3-brane probe in a curved background. For a static probe the DBI and WZ terms contribute to the same potential, so that the absence of a force tests their relative normalisation. We first consider parallel D3-branes and then turn to backgrounds with three-form flux.
We work with the couplings up to quartic order given in \eqref{eq:D3_disk}. The remaining examples test the worldvolume field strength and the gradients of the axio-dilaton.

\subsection{Parallel D3-branes and the \texorpdfstring{$\mathrm{AdS}_5\times S^5$}{AdS5 x S5} limit}\label{sec:AdS5xS5}

A D3-brane parallel to a stack of D3-branes preserves the same supersymmetries and feels no force \cite{Tseytlin:1996hi}. At leading order this follows from a cancellation between the DBI and the WZ actions, and the corrections of order $(\alpha')^2$ must cancel in the same way. This tests the relative normalisation of the corrections to the two actions, independently of disk amplitudes from which they were obtained. Type~IIB supergravity receives no correction at order $(\alpha')^2$, the first being at order $(\alpha')^3$, so the supergravity solution is exact to the order at which we work.

In string frame, at vanishing dilaton and axion, the background for a stack of $N$ D3-branes at the origin is
\begin{equation}\label{eq:D3_background}
    \dif s^2=h^{-1/2}\,\eta_{\alpha\beta}\,\dif x^\alpha\dif x^\beta+h^{1/2}\,\dif y^a\dif y^a\,,\qquad h=1+\frac{L^4}{r^4}\,,\qquad C_{0123}=h^{-1}-1\,,
\end{equation}
with $r=|y|$ and the self-dual five-form $F_5=(1+\star)\,\dif C_4$. We place a static probe at fixed $r$, parallel to the stack and without worldvolume flux, with the orientation in which the leading WZ term is $+T_{\rm D3}\int P[C_4]$. Its induced metric is 
\begin{equation}
    \gamma = h^{-1/2}\eta\,,\quad \sqrt{-\gamma}=h^{-1}\,,
\end{equation} 
and the leading action gives the energy density $T_{\rm D3}\bigl(h^{-1}-C_{0123}\bigr)=T_{\rm D3}$, which does not depend on $r$. The corrections depend on the curvature, on the five-form and its derivatives, and on the second fundamental form of the embedding,  
\begin{equation}
    \Omega_{r\alpha\beta}=-(h-1)h^{-5/4}r^{-1}\,\eta_{\alpha\beta}\,,
\end{equation}
in the orthonormal frame, where $r$ denotes the radial normal direction.

We evaluated all the couplings of \eqref{eq:D3_disk} on this background. Of all the couplings through four fields, $17$ are non-zero: in the DBI action $8$ couplings of the curvature and the second fundamental form, $4$ with two five-forms and one with four five-forms, and in the WZ action $4$ couplings with one five-form. Their contributions to the energy density are
\begin{equation}
    \mathcal{E}_{\mathrm{DBI}} = -\frac{8\pi^2}{3}(\alpha')^2T_{\mathrm{D3}}\frac{L^8(13+4h-2h^2)}{r^{12}h^6}\,,\quad \mathcal{E}_{\mathrm{WZ}} = - \mathcal{E}_{\mathrm{DBI}}\,,
\end{equation}
so that the corrections to the potential cancel at every distance. For an anti-D3-brane the sign of the WZ term is reversed and the two corrections add instead.

In the near-horizon limit, $h\to L^4/r^4$, the background becomes $\mathrm{AdS}_5\times S^5$ with radius $L$ \cite{Maldacena:1997re}, and the probe sits at fixed radial position in Poincaré coordinates. Here the curvature is covariantly constant, $\nabla F_5=0$, and the second fundamental form is $\Omega_{r\alpha\beta}=-L^{-1}\eta_{\alpha\beta}$. 

In this limit, the corrections to the two actions give
\begin{equation}
    \mathcal E_{\mathrm{DBI}}=-\mathcal E_{\mathrm{WZ}}
    =\frac{16\pi^2}{3}(\alpha')^2T_{\mathrm{D3}}
    \frac{r^4}{L^8}\, .
\end{equation}
Since the axio-dilaton is constant and $G_3=\mathcal F=0$, only the neutral couplings in $\Lambda_0$ contribute. Notice, however, that the second fundamental form is non-vanishing. In particular, the quartic couplings of $\Omega$ in \eqref{eq:Delta4_open} contribute to the potential, whilst their modular completion remains undetermined, as discussed in \S\ref{sec:beyond_tree_level}. Although supersymmetry requires the absence of a force also beyond tree level, establishing this cancellation explicitly would therefore require additional information about the modular coefficients.

\subsection{D3-branes in backgrounds with imaginary self-dual flux}\label{sec:GKP}

In the Klebanov--Strassler solution \cite{Klebanov:2000hb}, a D3-brane filling the four non-compact directions preserves the supersymmetry of the background. Adding a $(0,3)$ component to the primitive $(2,1)$ three-form flux breaks supersymmetry but leaves $G_3$ imaginary self-dual (ISD) \cite{Giddings:2001yu}, and the leading DBI and WZ potentials still cancel \cite{DeWolfe:2002nn}. Does the cancellation persist at order $(\alpha')^2$?

We take $\tau=\mathrm i$ and $C_{0123}=h^{-1}$. With the orientation specified below, $\star_6 F_3=H_3$ and hence $\star_6G_3=\mathrm iG_3$ for $G_3=F_3-\mathrm iH_3$. The metric reads
\begin{equation}\label{eq:GKP_background}
    \dif s^2=h^{-1/2}\,\eta_{\alpha\beta}\,\dif x^\alpha\dif x^\beta+h^{1/2}\,\dif \widetilde s_6^2\, ,
\end{equation}
where $\dif \widetilde s_6^2$ is the Ricci-flat metric of the deformed conifold \cite{Candelas:1989js} and $h$ is the warp factor. The orientation in which $G_3$ is ISD is fixed by the Bianchi identity $\dif F_5=H_3\wedge F_3$, and therefore by the convention for the self-duality of $F_5$. We take
\begin{equation}
    (\star F)_{\mu_1\ldots\mu_5}=\frac{1}{5!}\,\varepsilon_{\mu_1\ldots\mu_5}{}^{\nu_1\ldots\nu_5}F_{\nu_1\ldots\nu_5}\,,
\end{equation}
with $\varepsilon_{0\ldots9}=+1$, which is the volume form in which the couplings were determined. Away from localised sources the Bianchi identity gives
\begin{equation}\label{eq:ks-warp-source}
    \widetilde\nabla^2h=-\mathcal S\,,\qquad \mathcal S\equiv\frac{1}{12}\,G_{abc}\overline G^{abc}\,,
\end{equation}
with indices raised by the unwarped metric $\widetilde g$. Since the Hodge star preserves the norm, $F_{abc}F^{abc}=H_{abc}H^{abc}$. Thus $\mathcal S=H_{abc}H^{abc}/6=F_{abc}F^{abc}/6$. The two real fluxes enter the source with the same sign.

Let $\Omega_3$ be the holomorphic volume form, normalised by $\Omega_{abc}\overline\Omega^{abc}/3!=1$. For a constant deformation of the flux the two components are orthogonal, so that
\begin{equation}\label{eq:ks-singlet}
    G_3=G_3^{(2,1)}+\lambda\,\overline\Omega_3\,,\qquad \mathcal S=\mathcal S^{(2,1)}+\frac{|\lambda|^2}{2}\,,
\end{equation}
where $\mathcal S^{(2,1)}$ is the source due to the primitive $(2,1)$ flux alone. Thus turning on $\lambda$ requires changing both $h$ and $F_5$. We consider the local solution in the throat and do not specify a compact embedding.

We evaluate \eqref{eq:D3_disk} on a static D3-brane with $\mathcal F=0$, leaving $h$ arbitrary for the moment. Since $\tau=\mathrm i$, we have $\mathcal P=\mathcal W=0$. The DBI and WZ contributions cancel separately in $\Lambda_2$ and $\Lambda_4$, before adding the complex conjugates. The remaining contribution to the potential per unit coordinate volume is
\begin{equation}\label{eq:ks-probe-potential}
    \delta V_{\mathrm{DBI}}+\delta V_{\mathrm{WZ}}=\frac{128\,T_{\mathrm{D3}}\mathcal N}{h^4}\left(\widetilde\nabla^2h+\mathcal S\right)\left(\widetilde\nabla^2h-\mathcal S-\frac{8}{h}\,(\widetilde\nabla h)^2\right)\,.
\end{equation}
By \eqref{eq:ks-warp-source} the first factor vanishes pointwise. The cancellation therefore holds away from the tip and persists when $\lambda\neq0$. It follows from imaginary self-duality and the five-form Bianchi identity and does not require supersymmetry. The cancellation holds separately in each charge sector at disk level. As in \S\ref{sec:AdS5xS5}, however, the quartic couplings of the second fundamental form contribute away from the tip, and their modular completion remains undetermined.

\subsection{A D3-brane probe in the NS5-brane background}\label{sec:NS5}

A further check of the NSNS couplings is provided by a D3-brane in the background of a stack of NS5-branes. In string frame the solution reads \cite{Callan:1991at}
\begin{equation}\label{eq:NS5_background}
\begin{aligned}
    \dif s^2 &= \dif s^2_{\mathbb R^{1,5}}
    + h(r)\left(\dif r^2+r^2\dif\Omega_3^2\right)\, ,\\
    \mathrm e^{2\phi} &= g_s^2 h(r)\, ,\qquad
    H_3=2q\,\mathrm{vol}(S^3)\, ,\qquad
    h(r)=1+\frac{q}{r^2}\, ,
\end{aligned}
\end{equation}
where $\mathrm{vol}(S^3)$ is the volume form of the unit three-sphere, $g_s$ is the asymptotic string coupling and $q$ is the three-form charge. We consider two different embeddings of the D3-brane, both with vanishing worldvolume flux.

Let us first take the D3-brane to extend along four of the six worldvolume directions of the NS5-branes. This configuration breaks supersymmetry and the probe experiences an attractive force already at leading order \cite{Kutasov:2004dj}, as can be seen from the potential
\begin{equation}
    V^{(0)}_{\mathrm{D3}}(r)
    = T_{\mathrm{D3}}\,\mathrm e^{-\phi}
    = \frac{T_{\mathrm{D3}}}{g_s\sqrt{h(r)}}\, .
\end{equation}
The corrections of order $(\alpha')^2$ are likewise non-vanishing. Interestingly, although $\nabla H_3\neq0$, the quadratic couplings involving derivatives of $H_3$ do not contribute, since all four indices of $\nabla H_3$ are normal to the D3-brane.

Consider instead a D3-brane extending along time, two spatial directions of the NS5-branes and the transverse radial direction $r$. This is the supersymmetric orientation familiar from the construction of \cite{Hanany:1996ie}. The induced string frame metric now satisfies
\begin{equation}
    \gamma=\mathrm{diag}(-1,1,1,h)\, ,\qquad
    \mathrm e^{-\phi}\sqrt{-\gamma}=\frac{1}{g_s}\, ,
\end{equation}
so that the leading DBI Lagrangian is constant. Moreover, the radial derivative of $H_3$ now carries a tangent index and contributes to the higher-derivative couplings.

To evaluate \eqref{eq:D3_disk}, we use the Einstein frame metric $g^{(E)}=\mathrm e^{-\phi/2}g$, together with the NSNS truncation \eqref{eq:nsns_truncation}.
Of the DBI couplings, $30$ are non-vanishing, whilst the WZ couplings vanish identically. Writing $x=q/(q+r^2)$, we obtain
\begin{equation}\label{eq:NS5_sectors}
\begin{aligned}
    \mathcal L_{\mathrm{D3}}^{(2)}
    ={}&-\frac{512\,T_{\mathrm{D3}}\mathcal N}
    {g_s(q+r^2)^2}
    \biggl[
    {\frac{27}{4}x^3(x-1)}
    +{\frac{3}{4}x^3(13x-12)}
    +{x^4}
    \biggr]\, ,
\end{aligned}
\end{equation}
where the three terms in the bracket are the contributions of the DBI couplings with zero, two and four $\mathrm{U}(1)_{\mathrm{R}}$ charge, respectively.
In particular, the terms proportional to $x^2$ from the curvature, the derivatives of the axio-dilaton and the derivatives of the three-form cancel amongst themselves. Remarkably, combining the remaining contributions of the three charge sectors gives a total derivative,
\begin{equation}\label{eq:NS5_total_derivative}
    \mathcal L_{\mathrm{D3}}^{(2)}
    = \frac{7\pi^2(\alpha')^2T_{\mathrm{D3}}}{192g_s}
    \frac{\dif}{\dif r}
    \left[\frac{q^3r}{(q+r^2)^5}\right]\, .
\end{equation}

Thus, in contrast to the examples of \S\ref{sec:AdS5xS5} and \S\ref{sec:GKP}, the corrections do not vanish pointwise but reduce to a boundary contribution on the worldvolume of the probe. This provides a non-trivial check of the relative coefficients of the quadratic, cubic and quartic NSNS interactions. Notice that the coefficient of the total derivative depends on the choice of representative of the effective action. In contrast to the examples of \S\ref{sec:AdS5xS5} and \S\ref{sec:GKP}, the radial embedding has vanishing second fundamental form, so that the quartic couplings of $\Omega$ do not contribute. Nevertheless, the total derivative in \eqref{eq:NS5_total_derivative} results from combining three different charge sectors, which in \eqref{eq:D3_modular} carry different modular coefficients. Since the axio-dilaton varies along the worldvolume, it is not immediate whether their sum remains a total derivative beyond disk order. Although the expression in square brackets in \eqref{eq:NS5_total_derivative} vanishes both at infinity and as $r\to0$, the string coupling diverges in the latter limit. The contribution from the endpoint of the D3-brane therefore lies beyond the regime of validity of our disk computation.

\subsection{Self-dual worldvolume flux}\label{sec:selfdualF}

To test the derivative couplings of the worldvolume gauge field, we consider a flat Euclidean D3-brane with constant axio-dilaton and vanishing bulk form field strengths. For a self-dual flux $\mathcal F=\star_4\mathcal F$ the DBI action saturates a topological bound \cite{Gibbons:2000mx}, as can be seen from the identity
\begin{equation}
    \sqrt{\det(\delta+\mathcal{F})} = 1+\frac{1}{4}\mathcal{F}_{\alpha\beta}\mathcal{F}^{\alpha\beta}\,.
\end{equation}
For $P[B_2]=0$ we write $\mathcal F=2\pi\alpha' f$. Since $f$ is self-dual, the flux contribution to the integrated action is proportional to $k=(8\pi^2)^{-1}\int f\wedge f$ \cite{Douglas:1995bn}. With this normalisation the leading action reads
\begin{equation}
    S^{(0)}_{\mathrm{ED3}} = T_{\mathrm{D3}}\mathrm{e}^{-\phi}\mathrm{Vol} + 2\pi k \left(\mathrm{e}^{-\phi} - \I C_0\right)\,.
\end{equation}
The saturation of the BPS bound suggests that the derivative corrections should vanish for self-dual configurations. We can test a stronger statement, namely whether the corrections in \eqref{eq:Delta4_open} vanish pointwise, without making use of integrations by parts. To this end, we consider a local self-dual field strength of the form
\begin{equation}
    \mathcal{F} = \dif x^0 \wedge \dif U + \star_3 \dif U\,,
\end{equation}
with $U$ a function of the three coordinates $x^i,\,i=1,2,3$. Note that its Bianchi identity only holds if $U$ is harmonic:
\begin{equation}
    \dif \mathcal{F} = (\nabla^2 U)\dif x^1\wedge \dif x^2\wedge \dif x^3 \overset{!}{=} 0\,.
\end{equation}
Every correction at order $(\alpha')^2$ carries derivatives of $\mathcal F$, so the simplest non-trivial choice is a quadratic potential,
\begin{equation}
    U = S_{ij}\,x^i x^j\,, \qquad S_{ij}=S_{ji}\,, \qquad S_{ii}=0\,,
\end{equation}
where tracelessness is required by the Bianchi identity. On this configuration $\partial\mathcal F\propto S$ is constant and $\partial^2\mathcal F=0$, so the only couplings that survive are those with four fields, each carrying a single derivative. Every such coupling is a rotation-invariant quartic polynomial in $S_{ij}$. For a symmetric traceless $3\times 3$ matrix, the Cayley--Hamilton identity implies $\operatorname{tr}S^4=\tfrac12(\operatorname{tr}S^2)^2$, so there is a single such invariant. Each coupling therefore evaluates to a fixed number times $(\operatorname{tr}S^2)^2$, irrespective of the specific choice of $S_{ij}$. We therefore take $U=\tfrac{\lambda}{2}[(x^1)^2-(x^2)^2]$ and evaluate the Euclidean continuation of \eqref{eq:SD3_2} on this configuration. The three contractions involving four derivatives of the worldvolume field strength in \eqref{eq:Delta4_open} give, in the order in which they appear,
\begin{equation}
    \frac{1}{512}\Delta_4^{(4,0)}
    \big|_{\mathcal F=\star_4\mathcal F}
    =\lambda^4\left(-32+64-32\right)=0\, .
\end{equation}
The cancellation thus holds pointwise on the worldvolume, in agreement with the form of the four-photon interaction $(\partial F^+)^2(\partial F^-)^2$ obtained in \cite{Green:2000ke}. Notice that this cancellation is independent of the overall coefficient of the interaction and hence does not constrain its modular completion, cf.~\S\ref{sec:beyond_tree_level}.

\subsection{A D3-brane probe in a seven-brane background}\label{sec:D3D7}

Whilst the NS5-brane background in \S\ref{sec:NS5} probes the couplings involving derivatives of the dilaton, the axion is constant. To test the interactions involving both gradients, we now consider a D3-brane probe in a seven-brane background \cite{Greene:1989ya, Gibbons:1995vg}. 
A D3-brane parallel to a D7-brane preserves eight supercharges and can be used to probe the variation of the axio-dilaton sourced by the seven-brane \cite{Banks:1996nj}. On the Higgs branch, the D3-brane can be described as a gauge instanton on the D7-branes \cite{Douglas:1995bn,Banks:1996nj}. Here we consider a separated D3-brane, which experiences no force at leading order.

Let $z=X+\mathrm iY$ be the complex coordinate transverse to the seven-brane. Supersymmetry requires $\tau$ to be holomorphic
\begin{equation}
    \partial_{\bar z}\tau=0\qquad\Longleftrightarrow\qquad \partial_XC_0=\partial_Y\mathrm e^{-\phi}\,,\quad \partial_YC_0=-\partial_X\mathrm e^{-\phi}\,.
\end{equation}
The equation of motion of $\tau$ is then satisfied identically, and the Einstein equations are solved by
\begin{equation}
    \dif s_E^2=\eta_{\mu\nu}\,\dif x^\mu\dif x^\nu+\tau_2\,\dif z\,\dif \bar z\,,\qquad \mu,\nu=0,\ldots,7\,,
\end{equation}
up to a holomorphic change of coordinates \cite{Greene:1989ya,Vafa:1996xn,Grana:2001xn}. In the string frame the metric reads instead
\begin{equation}\label{eq:D7_background}
    \dif s^2=\tau_2^{-1/2}\,\eta_{\mu\nu}\,\dif x^\mu\dif x^\nu+\tau_2^{1/2}\,\bigl(\dif X^2+\dif Y^2\bigr)\,,
\end{equation}
and all other fields vanish. Near the D7-brane $\tau$ is logarithmic in $z$. Away from it, in a patch that does not contain the brane, the simplest holomorphic profile with nonzero gradient is linear,
\begin{equation}
    \tau=\I +\kappa\,z\,,\qquad\text{i.e.}\qquad C_0=\kappa X\,,\quad \mathrm e^{-\phi}=1+\kappa Y\,,
\end{equation}
with $\kappa$ a real constant. It is an exact solution in the patch $1+\kappa Y>0$, with $F_1=\kappa\,\dif X$ and a curvature induced by the factors of $\tau_2$ in \eqref{eq:D7_background}.
We place the probe along $x^0,\ldots,x^3$, at fixed $x^4,\ldots,x^7$ and at a fixed point of the transverse plane, without worldvolume flux. Its induced metric is
\begin{equation}
    \gamma=\tau_2^{-1/2}\,\eta\,,\qquad \sqrt{-\gamma}=\tau_2^{-1}=\mathrm e^{\phi}\,,
\end{equation}
so that the leading DBI action gives the energy density $T_{\rm D3}\,\mathrm e^{-\phi}\sqrt{-\gamma}=T_{\rm D3}$, independent of the position of the probe. The leading WZ action vanishes, since $C_4=C_2=0$ and $\mathcal F=0$.

At order $(\alpha')^2$, the probe is sensitive to the gradients of both the axion and the dilaton. In string frame, $29$ DBI couplings contribute, including those of the form $RF_1^2$, $(\nabla\nabla\phi)F_1^2$ and $F_1^4$, whilst the WZ couplings vanish individually. Writing $k=\kappa/(4\tau_2^{5/4})$ and including the induced measure, we find
\begin{equation}
    \delta V_{\mathrm{DBI}}
    =8192\,T_{\mathrm{D3}}\mathcal N\,k^4
    \bigl(-27+38-11\bigr)=0\, ,\qquad
    \delta V_{\mathrm{WZ}}=0\, ,
\end{equation}
where the three contributions arise from couplings with zero, two and four RR fields, respectively.

The origin of this cancellation becomes particularly transparent in Einstein frame. Since the metric along the seven-brane is flat and independent of $z$, the second fundamental form vanishes and the curvature has only normal components. Evaluating \eqref{eq:D3_disk}, we find that only the neutral sector contributes, with
\begin{equation}
    \Lambda_0
    =1024\left(R_{ab}-2\mathcal P_{(a}\overline{\mathcal P}_{b)}\right)
    \left(R^{ab}-2\mathcal P^{(a}\overline{\mathcal P}^{b)}\right)
    =0\, ,
\end{equation}
where the last equality follows from the Einstein equation. The cancellation thus holds for an arbitrary holomorphic profile of the axio-dilaton, away from localised sources. Moreover, since all contributing terms belong to $\Lambda_0$, it persists under the proposed modular completion \eqref{eq:D3_modular}. This does not constrain additional interactions absent at disk order.

\section{Conclusions}\label{sec:conclusions}

We have determined the corrections at order $(\alpha')^2$ to the bosonic DBI and WZ actions of a single D3-brane at disk level, up to and including four fields. Our starting point was the M-theory computation of the companion paper \cite{Compagnin:2026yal}, which determines the couplings for a restricted set of light-cone polarisations, as well as the covariant form of several maximally $\mathrm{U}(1)_{\mathrm R}$-violating interactions. Combining these results with T-duality, S-duality, supersymmetry Ward identities and disk amplitudes, we obtained a covariant action involving all the bosonic fields of Type~IIB supergravity and the worldvolume fields of the D3-brane.
In the course of this analysis, we also computed a number of disk amplitudes which, to our knowledge, had not previously been evaluated explicitly. In particular, we used the results of \cite{Bischof:2023uor} to compute the scattering amplitudes of three closed strings involving RR states. Extending their construction to four closed strings, we determined the coefficients of the $120$ colour-ordered eight-point super-Yang--Mills amplitudes entering \eqref{eq:disk_amplitude} through order $(\alpha')^2$. The resulting amplitudes, together with the couplings in both string and Einstein frame, are available in \cite{D3couplings}.

In Einstein frame the interactions organise themselves into classes of definite $\mathrm{U}(1)_{\mathrm R}$ charge. The charge bound $|Q|\leq 2(P-2)$ for interactions involving $P$ fields, inferred from the M-theory computation of \cite{Compagnin:2026yal}, is also respected by the disk amplitudes, despite not having been imposed a priori. Assuming that the additional contractions within each charge sector carry the same modular coefficient, we have proposed a completion of the disk couplings beyond tree level in \eqref{eq:D3_modular}.
An interesting exception is the coupling of the axion to the difference of the Pontryagin densities of the tangent and normal bundles. Its completion proposed in \cite{Bachas:1999um} involves the phase of the Dedekind eta function, whose anomalous transformation under $\mathrm{SL}(2,\mathbb Z)$ is related to the duality anomaly of the massless worldvolume fields. As discussed in \S\ref{sec:beyond_tree_level}, varying this coupling with respect to the axio-dilaton gives a coefficient which differs from the corresponding M-theory result by a constant of annulus order.

As direct applications of our results, we computed the corrections to the potential of a D3-brane probe in several supergravity backgrounds. For a D3-brane parallel to a stack of D3-branes, the corrections to the DBI and WZ actions cancel at every separation, as required by supersymmetry. The same cancellation occurs in the near-horizon limit $\mathrm{AdS}_5\times S^5$ and in the Klebanov--Strassler throat.
More interestingly, we find that the cancellation in the latter persists upon adding a supersymmetry-breaking $(0,3)$ component to the primitive $(2,1)$ flux and adjusting the warp factor accordingly. As is manifest from \eqref{eq:ks-probe-potential}, the correction to the potential is proportional to the equation of motion of the warp factor. Thus, at disk level and order $(\alpha')^2$, imaginary self-duality of the three-form flux and the Bianchi identity of the five-form suffice for the cancellation, even in the absence of supersymmetry.
A different cancellation occurs for a D3-brane extending along the radial direction of an NS5-brane background. In this case, the quadratic, cubic and quartic interactions involving the curvature, the dilaton and the NSNS three-form combine into a total derivative on the worldvolume of the probe.
We further verified that the corrections vanish for the self-dual worldvolume fluxes considered in \S\ref{sec:selfdualF} and for a D3-brane probe in the seven-brane background of \S\ref{sec:D3D7}. The latter provides an independent check of the relative coefficients of the couplings involving the curvature and the gradients of the axion and dilaton.

Several interesting questions remain. First, an independent test of the proposed modular completion requires a better understanding of the one-loop corrections to the D3-brane action. Of particular interest are the additional neutral interactions collected in $\Gamma_{\rm a}$ in \cite{Compagnin:2026yal}. Their coefficients are of annulus order, yet their kinematic structures need not coincide with those multiplying the modular form $\mathcal E_0$. Understanding their origin and their relation to the non-analytic contributions of massless open and closed strings should also shed light on the constraints imposed by supersymmetry beyond tree level. For recent progress on the treatment of infrared divergences in one-loop graviton amplitudes with half-maximal supersymmetry using string-theoretic methods, see \cite{Berg:2026ufz}. We will return to these questions in \cite{Compagnin:2027annulus}.

A second direction concerns the extension of our results to other D-branes and O-planes. As in earlier analyses \cite{Garousi:2009dj,Jalali:2015xca,Garousi:2022rcv}, the coefficients of the NSNS interactions determined by T-duality are independent of the dimension of the brane. In fact, in \S\ref{sec:tduality_rules} we made explicit use of this property by imposing T-duality simultaneously for several values of $p$. For the RR sector, on the other hand, our derivation relied in part on the $\mathrm{SL}(2,\mathbb Z)$ symmetry of the D3-brane and the self-duality of the Type~IIB five-form. It would be interesting to determine to what extent T-duality alone allows us to extend these results to other D$p$-branes.

Of particular interest are D7-branes and O7-planes in Type~IIB orientifold compactifications, where the curvature couplings induce D3-brane charge and contribute to the effective action of the K\"ahler moduli \cite{McAllister:2024lnt,McAllister:2025qwq,Compagnin:2026pwm,Compagnin:2027SMIIB}. For O-planes, the NSNS couplings at this order have been determined in \cite{Robbins:2014ara,Garousi:2014oya}. Extending the analysis to the remaining RR couplings would require, in particular, replacing the disk amplitudes by amplitudes on the real projective plane.

Finally, the corrections derived here should be particularly relevant for the metastability of anti-D3-branes at the tip of a Klebanov--Strassler throat \cite{Kachru:2002gs}. Corrections to the polarisation potential can become sizeable for small flux numbers \cite{Hebecker:2022zme,Schreyer:2022len,Schreyer:2024pml}, as are of interest in explicit constructions of candidate de Sitter vacua \cite{McAllister:2024lnt,Compagnin:2026pwm}. We will return to this question in \cite{Compagnin:2027V1}.

\subsection*{Acknowledgements}
We thank Michael Haack, Manki Kim, James T. Liu, Ruben Minasian, Raffaele Savelli, and Xi Yin for helpful discussions. The research of AS and FC was supported by NSF grant PHY-2309456.

\subsection*{AI disclosure}
The authors used Codex, GPT-6.2 and GPT-6.3 and Claude Opus 5.5 for assisted coding and text editing. All code and text have been subsequently edited and verified by the authors who take full responsibility for the published results.


\appendix

\addtocontents{toc}{\protect\setcounter{tocdepth}{1}}

\section{\texorpdfstring{$C_0$--$C_0$}{C0-C0} scattering amplitude}\label{app:C0C0_amplitude}

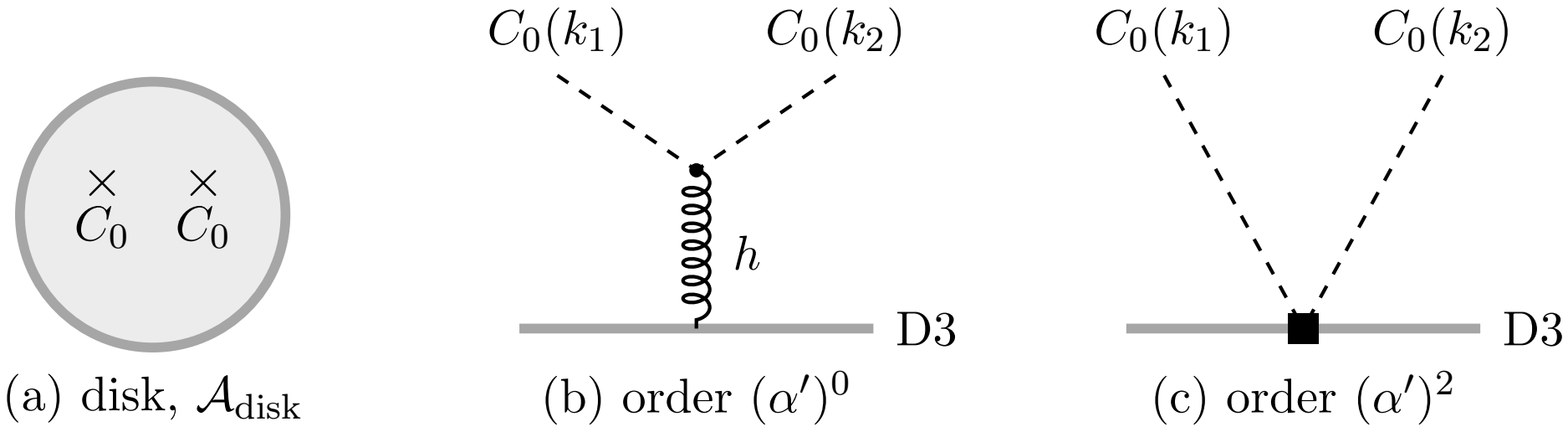
\begin{figure}[t!]
\centering
\begin{tikzpicture}[
    axion/.style={thick,dashed},
    graviton/.style={thick,decorate,decoration={coil,aspect=0.6,segment length=4pt,amplitude=3pt}},
    brane/.style={line width=2.2pt,gray!70},
    lab/.style={font=\small}]
\begin{scope}
  \fill[gray!15] (0,0) circle (1.05);
  \draw[brane] (0,0) circle (1.05);
  \node at (-0.4,0.25) {$\times$}; \node[lab] at (-0.4,-0.1) {$C_0$};
  \node at (0.4,0.25) {$\times$};  \node[lab] at (0.4,-0.1) {$C_0$};
  \node[lab] at (0,-1.45) {(a) disk, $\mathcal A_{\rm disk}$};
\end{scope}
\begin{scope}[xshift=4.3cm]
  \draw[brane] (-1.4,-0.9) -- (1.4,-0.9) node[right,lab,black] {D3};
  \draw[axion] (-1.1,1.1) node[above,lab] {$C_0(k_1)$} -- (0,0.35);
  \draw[axion] (1.1,1.1) node[above,lab] {$C_0(k_2)$} -- (0,0.35);
  \fill (0,0.35) circle (1.6pt);
  \draw[graviton] (0,0.35) -- (0,-0.9);
  \node[lab] at (0.4,-0.3) {$h$};
  \node[lab] at (0,-1.45) {(b) order $(\alpha')^0$};
\end{scope}
\begin{scope}[xshift=9.1cm]
  \draw[brane] (-1.4,-0.9) -- (1.4,-0.9) node[right,lab,black] {D3};
  \draw[axion] (-1.1,1.1) node[above,lab] {$C_0(k_1)$} -- (0,-0.9);
  \draw[axion] (1.1,1.1) node[above,lab] {$C_0(k_2)$} -- (0,-0.9);
  \fill[black] (-0.12,-1.02) rectangle (0.12,-0.78);
  \node[lab] at (0,-1.45) {(c) order $(\alpha')^2$};
\end{scope}
\end{tikzpicture}
\caption{The two-axion amplitude of Appendix~\ref{app:C0C0_amplitude}. (a) The disk with two closed-string insertions, whose boundary lies on the D3-brane. (b) At leading order the axions exchange a graviton $h$ with the brane, which gives the pole at $s_{12}=0$; the axion does not couple linearly to the worldvolume fields, so there is no open-string channel. (c) The term of order $(\alpha')^2$, $-\zeta(2)\,s_{12}s_{1\bar 1}$ times (b), has no pole and is the contact term of the local coupling $512\,(\nabla_\alpha F_\beta)(\nabla^\alpha F^\beta)$ on the brane, with $F=\dif C_0$.}
\label{fig:two_axions}
\end{figure}

For two closed strings there is a single ordering in \eqref{eq:disk_amplitude}, and every amplitude is a kinematic factor $K(1,2)$, which depends on the two states, times a universal function of the two invariants $s_{12}$ and $s_{1\bar 1}$,
\begin{equation}\label{eq:complete_12_amplitude}
    \mathcal{A}_{\mathrm{disk}}(1,2) = K(1,2) \frac{\Gamma(s_{12})\Gamma(s_{1\bar 1})}{\Gamma(1+s_{12}+s_{1\bar 1})} = \frac{K(1,2)}{s_{12}s_{1\bar 1}}\left[1-\zeta(2)s_{12}s_{1\bar 1} + \mathcal{O}((\alpha')^3)\right]\,.
\end{equation}
The poles at $s_{12} = 0$ and $s_{1\bar 1} = 0 $ are the exchange of massless closed strings between the two external states and the brane, and the exchange of a massless open string along the brane. The first term is therefore the amplitude $\mathcal{A}_0$ of the leading action, with all its exchange diagrams, and the term of order $(\alpha')^2$ is fixed by it:
\begin{equation}\label{eq:A(1,2)_disk}
    \mathcal{A}_{\mathrm{disk}}(1,2)\big|_{(\alpha')^2} = -\zeta(2) s_{12}s_{1\bar 1}\mathcal{A}_0(1,2)\,.
\end{equation}
We follow the steps of \S\ref{sec:disk} for two external axion states at vanishing background dilaton, with $k_{1,\parallel } = -k_{2,\parallel}$. At first order in the external waves \eqref{eq:wave_expansion}
\begin{equation}
    C_0^{(1)} = c_1 \mathrm{e}^{\I k_1\cdot x} + c_2 \mathrm{e}^{\I k_2\cdot x}\,,
\end{equation}
and all the other fields vanish. In particular, the axion does not couple linearly to the photon, nor to the displacements $X^\mu$, so that these are not sourced and there is no open-string pole. At second order the two waves source the metric through the stress tensor of the bulk kinetic term $\sqrt{-g}(\partial C_0)^2$. With $g_{\mu\nu}=\eta_{\mu\nu}+h_{\mu\nu}$, the solution of the linearised Einstein equations has the tangent trace
\begin{equation}
    \eta^{\alpha\beta}h^{(2)}_{\alpha\beta} = \frac{k_{1,\parallel}^2}{k_1\cdot k_2}\,c_1c_2\,\mathrm{e}^{\I (k_1+k_2)\cdot x}\,,
\end{equation}
with the pole of the graviton propagator at $(k_1+k_2)^2=2k_1\cdot k_2=0$. The two waves also source the dilaton, but in Einstein frame the D3-brane does not couple to it, and they source no RR potential. Inserting $h^{(2)}$ into the tension term $-T_{\mathrm{D3}}\sqrt{-\gamma}$ of the DBI action, whose term linear in $h$ is $-\tfrac12 T_{\mathrm{D3}}\eta^{\alpha\beta}h_{\alpha\beta}$, gives
\begin{equation}
    \mathcal{A}_0(C_0,C_0) = -T_{\mathrm{D3}}\frac{k_{1,\parallel}^2}{2 k_1\cdot k_2}c_1c_2\,,
\end{equation}
where we omit the factor $(2\pi)^4\delta^4(k_{1,\parallel}+k_{2,\parallel})$ common to all amplitudes. The dependence on Newton's constant $\kappa$ cancels between the bulk vertex and the propagator. With $s_{12} = \tfrac{\alpha'}{2}k_1\cdot k_2$ and $s_{1\bar 1} = \alpha' k_{1,\parallel}^2$, the pole in $k_1\cdot k_2$ cancels in \eqref{eq:A(1,2)_disk}, and the term of order $(\alpha')^2$ is a polynomial in the momenta, that is a contact term, as illustrated in Figure~\ref{fig:two_axions}:
\begin{equation}\label{eq:alpha'2_COCO}
    \mathcal{A}_{\mathrm{disk}}(C_0,C_0)\big|_{(\alpha')^2} = \frac{\pi^2(\alpha')^2}{24}T_{\mathrm{D3}}\left(k_{1,\parallel}^2\right)^2c_1c_2\,.
\end{equation}

At order $(\alpha')^2$ the action contains no coupling with fewer than two fields, so that only couplings with two fields contribute, with both fields replaced by $C_0^{(1)}$. The second-order fields do not enter, there is no exchange, and \eqref{eq:alpha'2_COCO} is directly the matrix element of a local coupling. The exchanges, and with them the Chern--Simons terms and the pull-backs, first enter at three fields, where a two-field coupling of order $(\alpha')^2$ can accommodate one field of second order. The amplitude \eqref{eq:alpha'2_COCO} depends only on the squared momentum parallel to the brane, which suggests a coupling with two worldvolume derivatives on each axion. On the two external waves, with $F = \dif C_0$,
\begin{equation}
    \left(\nabla_\alpha F_\beta\right)\left(\nabla^\alpha F^\beta\right)\big|_{c_1c_2} = 2\left(k_{1,\parallel} \cdot k_{2,\parallel}\right)^2 c_1c_2 = 2 \left(k_{1,\parallel}^2\right)^2 c_1c_2\,,
\end{equation}
and in the normalisation of \eqref{eq:L2_rr} a coupling $c \left(\nabla_\alpha F_\beta\right)\left(\nabla^\alpha F^\beta\right)$ contributes
\begin{equation}
    -T_{\mathrm{D3}}\,\mathcal{N}c \cdot 2\left(k_{1,\parallel}^2\right)^2 c_1c_2 = \frac{\pi^2(\alpha')^2}{12288}c T_{\mathrm{D3}}\left(k_{1,\parallel}^2\right)^2c_1c_2\,.
\end{equation}
Comparison with the above result fixes $c = 512$, the coefficient of the first term of \eqref{eq:L2_rr}. In Einstein frame this is the coupling $1024\,\mathcal D_\alpha\mathcal P_\beta\,\mathcal D_\alpha\overline{\mathcal P}_\beta+\mathrm{c.c.}$ of Table~\ref{tab:E-2-0-dbi}, since $\mathcal P=\tfrac{\I }{2}F$ at vanishing dilaton. The same coefficient follows from the dilaton and $\mathrm{SL}(2,\mathbb{Z})$, as we show in \S\ref{sec:rr_two}.

\section{Einstein frame couplings}\label{app:Einstein_frame_couplings}

We list the classes $\Lambda_Q$ of the action \eqref{eq:D3_disk}, and therefore of \eqref{eq:D3_modular}, at two, three and four fields. They are also given in machine-readable form in the repository \cite{D3couplings}. Each entry is a monomial $M$ of the Einstein frame curvature $R$, the second fundamental form $\Omega$, $F^{(5)}$, $G$ and $\mathcal P$ of \eqref{eq:G3_def} and $\mathcal W$ of \eqref{eq:W_def}, their complex conjugates and their derivatives, with an exact coefficient $c$, and it stands for $c\,M+\bar c\,\overline{M}$. All the indices are written down, in an orthonormal frame of the Einstein metric adapted to the brane. Greek indices are tangent and Latin indices normal, and repeated indices are contracted. The first index of $\Omega_{a\alpha\beta}$ is normal, and the first index of a derivative is the direction of differentiation. $\nabla$ is the Levi-Civita connection and $\mathcal D$ the derivative covariant under $\mathrm U(1)_{\mathrm{R}}$, $\mathcal D X=\nabla X+\frac{\I }{2}\,q\,\mathrm e^{\phi}F_1\,X$ for a field $X$ of charge $q$, and the hatted derivatives act on the worldvolume indices with the connection of the induced metric. The volume forms are normalised by $\sqrt{-\gamma_E}\,\varepsilon_T^{0123}=\varepsilon_N^{456789}=+1$. The couplings are grouped by the number of fields, by their charge and into DBI and WZ couplings, which are even and odd under the reversal of the orientation of the brane. Within each table they are divided into couplings of the bulk fields only, couplings with the second fundamental form and couplings with $\mathcal W$. The $\Lambda_Q$ are representatives, which are unique up to field redefinitions and total derivatives.

The coupling \eqref{eq:CP-odd_t8R2} of the axion to the Pontryagin densities is not part of the $\Lambda_Q$, and it is given in Table~\ref{tab:E-C0R2}, expanded with the Gauss and Ricci equations. It takes the same form in both frames, since the Pontryagin forms of the tangent and normal bundles do not change under a Weyl rescaling of the metric.

\subsection{Two fields}
{\fontsize{9}{12}\selectfont\setlength{\tabcolsep}{0pt}\setlength{\LTleft}{0pt plus 1fil}\setlength{\LTright}{0pt plus 1fil}
\begin{longtable}{@{}Wr{13pt}@{\hspace{4pt}}Wr{36pt}@{\hspace{4pt}}Wl{\dimexpr.5\linewidth-63pt\relax}@{\hspace{12pt}}Wr{13pt}@{\hspace{4pt}}Wr{36pt}@{\hspace{4pt}}Wl{\dimexpr.5\linewidth-63pt\relax}@{}}
\caption{$\Lambda_{0}$ with two fields, even under the reversal of the orientation of the brane (DBI). Each entry $c\,M$ stands for $c\,M+\bar c\,\overline{M}$.}\label{tab:E-2-0-dbi}\\
\toprule
\endfirsthead
\multicolumn{6}{@{}l}{\small Table~\ref{tab:E-2-0-dbi} (continued)}\\
\toprule
\endhead
\bottomrule
\endlastfoot
\addlinespace[3pt]\multicolumn{6}{@{}l}{$\boldsymbol{(\nabla{}F^{(5)})^{2}}$\enspace\textit{3 terms}}\\*
{\scriptsize 1} & $32/3$ & $\nabla_{a}F^{(5)}_{b c d e f}\,\nabla_{b}F^{(5)}_{a c d e f}$ & {\scriptsize 2} & $64$ & $\nabla_{a}F^{(5)}_{\alpha \beta b c d}\,\nabla_{b}F^{(5)}_{\alpha \beta a c d}$ \\
{\scriptsize 3} & $-32/3$ & $\nabla_{a}F^{(5)}_{\alpha \beta \gamma \delta b}\,\nabla_{b}F^{(5)}_{\alpha \beta \gamma \delta a}$ & && \\
\addlinespace[3pt]\multicolumn{6}{@{}l}{$\boldsymbol{\mathcal D{}G\,\mathcal D{}\overline{G}}$\enspace\textit{4 terms}}\\*
{\scriptsize 4} & $256$ & $\mathcal D_{a}G_{\alpha b c}\,\mathcal D_{b}\overline{G}_{\alpha a c}$ & {\scriptsize 5} & $-128$ & $\mathcal D_{a}G_{\alpha b c}\,\mathcal D_{a}\overline{G}_{\alpha b c}$ \\
{\scriptsize 6} & $-128/3$ & $\mathcal D_{a}G_{\alpha \beta \gamma}\,\mathcal D_{a}\overline{G}_{\alpha \beta \gamma}$ & {\scriptsize 7} & $256$ & $\mathcal D_{\alpha}G_{\beta \gamma a}\,\mathcal D_{\beta}\overline{G}_{\alpha \gamma a}$ \\
\addlinespace[3pt]\multicolumn{6}{@{}l}{$\boldsymbol{\mathcal D{}\mathcal{P}\,\mathcal D{}\overline{\mathcal{P}}}$\enspace\textit{1 term}}\\*
{\scriptsize 8} & $1024$ & $\mathcal D_{\alpha}\mathcal{P}_{\beta}\,\mathcal D_{\alpha}\overline{\mathcal{P}}_{\beta}$ & && \\
\end{longtable}}

{\fontsize{9}{12}\selectfont\setlength{\tabcolsep}{0pt}\setlength{\LTleft}{0pt plus 1fil}\setlength{\LTright}{0pt plus 1fil}
\begin{longtable}{@{}Wr{13pt}@{\hspace{4pt}}Wr{36pt}@{\hspace{4pt}}Wl{\dimexpr.5\linewidth-63pt\relax}@{\hspace{12pt}}Wr{13pt}@{\hspace{4pt}}Wr{36pt}@{\hspace{4pt}}Wl{\dimexpr.5\linewidth-63pt\relax}@{}}
\caption{$\Lambda_{0}$ with two fields, odd under the reversal of the orientation of the brane (WZ). Each entry $c\,M$ stands for $c\,M+\bar c\,\overline{M}$.}\label{tab:E-2-0-wz}\\
\toprule
\endfirsthead
\multicolumn{6}{@{}l}{\small Table~\ref{tab:E-2-0-wz} (continued)}\\
\toprule
\endhead
\bottomrule
\endlastfoot
\addlinespace[3pt]\multicolumn{6}{@{}l}{$\boldsymbol{R\,\nabla{}F^{(5)}\,\varepsilon_T}$\enspace\textit{2 terms}}\\*
{\scriptsize 1} & $-512/3$ & $\nabla_{a}F^{(5)}_{\alpha \beta \gamma \delta b}\,R_{\epsilon b \alpha a}\,(\varepsilon_T)_{\beta \gamma \delta \epsilon}$ & {\scriptsize 2} & $256$ & $\nabla_{\alpha}F^{(5)}_{\beta \gamma \delta a b}\,R_{a b \beta \epsilon}\,(\varepsilon_T)_{\alpha \gamma \delta \epsilon}$ \\
\addlinespace[3pt]\multicolumn{6}{@{}l}{$\boldsymbol{\mathcal D{}G\,\mathcal D{}\overline{G}\,\varepsilon_N}$\enspace\textit{1 term}}\\*
{\scriptsize 3} & $64\,\mathrm{i}$ & $\mathcal D_{a}G_{\alpha b c}\,\mathcal D_{d}\overline{G}_{\alpha e f}\,(\varepsilon_N)_{a b c d e f}$ & && \\
\addlinespace[3pt]\multicolumn{6}{@{}l}{$\boldsymbol{\mathcal D{}G\,\mathcal D{}\overline{G}\,\varepsilon_T}$\enspace\textit{1 term}}\\*
{\scriptsize 4} & $-256\,\mathrm{i}$ & $\mathcal D_{a}G_{\alpha \beta \gamma}\,\mathcal D_{\delta}\overline{G}_{\alpha \epsilon a}\,(\varepsilon_T)_{\beta \gamma \delta \epsilon}$ & && \\
\end{longtable}}

\subsection{Three fields}
{\fontsize{9}{12}\selectfont\setlength{\tabcolsep}{0pt}\setlength{\LTleft}{0pt plus 1fil}\setlength{\LTright}{0pt plus 1fil}
\begin{longtable}{@{}Wr{13pt}@{\hspace{4pt}}Wr{36pt}@{\hspace{4pt}}Wl{\dimexpr.5\linewidth-63pt\relax}@{\hspace{12pt}}Wr{13pt}@{\hspace{4pt}}Wr{36pt}@{\hspace{4pt}}Wl{\dimexpr.5\linewidth-63pt\relax}@{}}
\caption{$\Lambda_{0}$ with three fields, even under the reversal of the orientation of the brane (DBI). Each entry $c\,M$ stands for $c\,M+\bar c\,\overline{M}$.}\label{tab:E-3-0-dbi}\\
\toprule
\endfirsthead
\multicolumn{6}{@{}l}{\small Table~\ref{tab:E-3-0-dbi} (continued)}\\
\toprule
\endhead
\bottomrule
\endlastfoot
\addlinespace[6pt]\multicolumn{6}{@{}l}{\textbf{Bulk fields only} (49 terms)}\\*\midrule
\addlinespace[3pt]\multicolumn{6}{@{}l}{$\boldsymbol{F^{(5)}\,\mathcal D{}G\,\overline{G}}$\enspace\textit{10 terms}}\\*
{\scriptsize 1} & $64\,\mathrm{i}$ & $\mathcal D_{a}G_{\alpha b c}\,F^{(5)}_{\alpha b c d e}\,\overline{G}_{a d e}$ & {\scriptsize 2} & $128\,\mathrm{i}$ & $\mathcal D_{a}G_{\alpha b c}\,F^{(5)}_{\alpha a b d e}\,\overline{G}_{c d e}$ \\
{\scriptsize 3} & $128\,\mathrm{i}$ & $\mathcal D_{a}G_{\alpha b c}\,F^{(5)}_{\beta \gamma a b c}\,\overline{G}_{\alpha \beta \gamma}$ & {\scriptsize 4} & $-64\,\mathrm{i}$ & $\mathcal D_{a}G_{\alpha b c}\,F^{(5)}_{\alpha \beta \gamma b c}\,\overline{G}_{\beta \gamma a}$ \\
{\scriptsize 5} & $-128\,\mathrm{i}$ & $\mathcal D_{a}G_{\alpha b c}\,F^{(5)}_{\alpha \beta \gamma a b}\,\overline{G}_{\beta \gamma c}$ & {\scriptsize 6} & $64/3\,\mathrm{i}$ & $\mathcal D_{a}G_{\alpha \beta \gamma}\,F^{(5)}_{\alpha \beta \gamma b c}\,\overline{G}_{a b c}$ \\
{\scriptsize 7} & $128\,\mathrm{i}$ & $\mathcal D_{a}G_{\alpha \beta \gamma}\,F^{(5)}_{\alpha \beta \delta a b}\,\overline{G}_{\gamma \delta b}$ & {\scriptsize 8} & $-256/3\,\mathrm{i}$ & $\mathcal D_{a}G_{\alpha \beta \gamma}\,F^{(5)}_{\alpha \beta \gamma \delta b}\,\overline{G}_{\delta a b}$ \\
{\scriptsize 9} & $128\,\mathrm{i}$ & $\mathcal D_{\alpha}G_{\beta \gamma a}\,F^{(5)}_{\beta \gamma \delta a b}\,\overline{G}_{\alpha \delta b}$ & {\scriptsize 10} & $-128\,\mathrm{i}$ & $\mathcal D_{\alpha}G_{\beta \gamma a}\,F^{(5)}_{\beta \gamma \delta \epsilon a}\,\overline{G}_{\alpha \delta \epsilon}$ \\
\addlinespace[3pt]\multicolumn{6}{@{}l}{$\boldsymbol{G\,\mathcal D{}G\,\overline{\mathcal{P}}}$\enspace\textit{5 terms}}\\
\end{longtable}}

{\fontsize{9}{12}\selectfont\setlength{\tabcolsep}{0pt}\setlength{\LTleft}{0pt plus 1fil}\setlength{\LTright}{0pt plus 1fil}
\begin{longtable}{@{}Wr{13pt}@{\hspace{4pt}}Wr{36pt}@{\hspace{4pt}}Wl{\dimexpr.5\linewidth-63pt\relax}@{\hspace{12pt}}Wr{13pt}@{\hspace{4pt}}Wr{36pt}@{\hspace{4pt}}Wl{\dimexpr.5\linewidth-63pt\relax}@{}}
\caption{$\Lambda_{0}$ with three fields, odd under the reversal of the orientation of the brane (WZ). Each entry $c\,M$ stands for $c\,M+\bar c\,\overline{M}$.}\label{tab:E-3-0-wz}\\
\toprule
\endfirsthead
\multicolumn{6}{@{}l}{\small Table~\ref{tab:E-3-0-wz} (continued)}\\
\toprule
\endhead
\bottomrule
\endlastfoot
\addlinespace[6pt]\multicolumn{6}{@{}l}{\textbf{Bulk fields only} (31 terms)}\\*\midrule
\addlinespace[3pt]\multicolumn{6}{@{}l}{$\boldsymbol{F^{(5)}\,\mathcal D{}G\,\overline{G}\,\varepsilon_T}$\enspace\textit{6 terms}}\\*
{\scriptsize 1} & $128$ & $\mathcal D_{a}G_{\alpha b c}\,F^{(5)}_{\beta \gamma a b c}\,\overline{G}_{\beta \delta \epsilon}\,(\varepsilon_T)_{\alpha \gamma \delta \epsilon}$ & {\scriptsize 2} & $128/3$ & $\mathcal D_{a}G_{\alpha b c}\,F^{(5)}_{\beta \gamma \delta b d}\,\overline{G}_{a c d}\,(\varepsilon_T)_{\alpha \beta \gamma \delta}$ \\
{\scriptsize 3} & $-64/3$ & $\mathcal D_{a}G_{\alpha b c}\,F^{(5)}_{\beta \gamma \delta a d}\,\overline{G}_{b c d}\,(\varepsilon_T)_{\alpha \beta \gamma \delta}$ & {\scriptsize 4} & $-64$ & $\mathcal D_{a}G_{\alpha \beta \gamma}\,F^{(5)}_{\delta \epsilon \zeta a b}\,\overline{G}_{\delta \epsilon b}\,(\varepsilon_T)_{\alpha \beta \gamma \zeta}$ \\
{\scriptsize 5} & $-128/9$ & $\mathcal D_{a}G_{\alpha \beta \gamma}\,F^{(5)}_{\delta \epsilon \zeta \eta a}\,\overline{G}_{\delta \epsilon \zeta}\,(\varepsilon_T)_{\alpha \beta \gamma \eta}$ & {\scriptsize 6} & $128$ & $\mathcal D_{\alpha}G_{\beta \gamma a}\,F^{(5)}_{\delta \epsilon \zeta a b}\,\overline{G}_{\beta \delta b}\,(\varepsilon_T)_{\alpha \gamma \epsilon \zeta}$ \\
\addlinespace[3pt]\multicolumn{6}{@{}l}{$\boldsymbol{G\,\mathcal D{}G\,\overline{\mathcal{P}}\,\varepsilon_N}$\enspace\textit{2 terms}}\\*
{\scriptsize 7} & $128/3\,\mathrm{i}$ & $\mathcal D_{a}G_{\alpha b c}\,G_{d e f}\,\overline{\mathcal{P}}_{\alpha}\,(\varepsilon_N)_{a b c d e f}$ & {\scriptsize 8} & $-128\,\mathrm{i}$ & $\mathcal D_{a}G_{\alpha b c}\,G_{\alpha d e}\,\overline{\mathcal{P}}_{f}\,(\varepsilon_N)_{a b c d e f}$ \\
\addlinespace[3pt]\multicolumn{6}{@{}l}{$\boldsymbol{G\,\mathcal D{}G\,\overline{\mathcal{P}}\,\varepsilon_T}$\enspace\textit{4 terms}}\\
\end{longtable}}

{\fontsize{9}{12}\selectfont\setlength{\tabcolsep}{0pt}\setlength{\LTleft}{0pt plus 1fil}\setlength{\LTright}{0pt plus 1fil}
\begin{longtable}{@{}Wr{13pt}@{\hspace{4pt}}Wr{36pt}@{\hspace{4pt}}Wl{\dimexpr.5\linewidth-63pt\relax}@{\hspace{12pt}}Wr{13pt}@{\hspace{4pt}}Wr{36pt}@{\hspace{4pt}}Wl{\dimexpr.5\linewidth-63pt\relax}@{}}
\caption{$\Lambda_{2}$ with three fields, even under the reversal of the orientation of the brane (DBI). Each entry $c\,M$ stands for $c\,M+\bar c\,\overline{M}$.}\label{tab:E-3-2-dbi}\\
\toprule
\endfirsthead
\multicolumn{6}{@{}l}{\small Table~\ref{tab:E-3-2-dbi} (continued)}\\
\toprule
\endhead
\bottomrule
\endlastfoot
\addlinespace[3pt]\multicolumn{6}{@{}l}{$\boldsymbol{F^{(5)}\,G\,\mathcal D{}G}$\enspace\textit{7 terms}}\\*
{\scriptsize 1} & $64\,\mathrm{i}$ & $\mathcal D_{a}G_{\alpha b c}\,F^{(5)}_{\alpha b c d e}\,G_{a d e}$ & {\scriptsize 2} & $128\,\mathrm{i}$ & $\mathcal D_{a}G_{\alpha b c}\,F^{(5)}_{\alpha a b d e}\,G_{c d e}$ \\
{\scriptsize 3} & $-64\,\mathrm{i}$ & $\mathcal D_{a}G_{\alpha b c}\,F^{(5)}_{\alpha \beta \gamma b c}\,G_{\beta \gamma a}$ & {\scriptsize 4} & $-128\,\mathrm{i}$ & $\mathcal D_{a}G_{\alpha b c}\,F^{(5)}_{\alpha \beta \gamma a b}\,G_{\beta \gamma c}$ \\
{\scriptsize 5} & $-64/3\,\mathrm{i}$ & $\mathcal D_{a}G_{\alpha \beta \gamma}\,F^{(5)}_{\alpha \beta \gamma b c}\,G_{a b c}$ & {\scriptsize 6} & $128\,\mathrm{i}$ & $\mathcal D_{a}G_{\alpha \beta \gamma}\,F^{(5)}_{\alpha \beta \delta a b}\,G_{\gamma \delta b}$ \\
{\scriptsize 7} & $-128\,\mathrm{i}$ & $\mathcal D_{\alpha}G_{\beta \gamma a}\,F^{(5)}_{\beta \gamma \delta a b}\,G_{\alpha \delta b}$ & && \\
\addlinespace[3pt]\multicolumn{6}{@{}l}{$\boldsymbol{G\,\mathcal D{}\overline{G}\,\mathcal{P}}$\enspace\textit{3 terms}}\\*
{\scriptsize 8} & $256$ & $\mathcal D_{a}\overline{G}_{\alpha b c}\,G_{a b c}\,\mathcal{P}_{\alpha}$ & {\scriptsize 9} & $512$ & $\mathcal D_{a}\overline{G}_{\alpha \beta \gamma}\,G_{\alpha \beta a}\,\mathcal{P}_{\gamma}$ \\
{\scriptsize 10} & $-256$ & $\mathcal D_{\alpha}\overline{G}_{\beta \gamma a}\,G_{\beta \gamma a}\,\mathcal{P}_{\alpha}$ & && \\
\end{longtable}}

{\fontsize{9}{12}\selectfont\setlength{\tabcolsep}{0pt}\setlength{\LTleft}{0pt plus 1fil}\setlength{\LTright}{0pt plus 1fil}
\begin{longtable}{@{}Wr{13pt}@{\hspace{4pt}}Wr{36pt}@{\hspace{4pt}}Wl{\dimexpr.5\linewidth-63pt\relax}@{\hspace{12pt}}Wr{13pt}@{\hspace{4pt}}Wr{36pt}@{\hspace{4pt}}Wl{\dimexpr.5\linewidth-63pt\relax}@{}}
\caption{$\Lambda_{2}$ with three fields, odd under the reversal of the orientation of the brane (WZ). Each entry $c\,M$ stands for $c\,M+\bar c\,\overline{M}$.}\label{tab:E-3-2-wz}\\
\toprule
\endfirsthead
\multicolumn{6}{@{}l}{\small Table~\ref{tab:E-3-2-wz} (continued)}\\
\toprule
\endhead
\bottomrule
\endlastfoot
\addlinespace[3pt]\multicolumn{6}{@{}l}{$\boldsymbol{F^{(5)}\,\nabla{}F^{(5)}\,\mathcal{P}\,\varepsilon_T}$\enspace\textit{1 term}}\\*
{\scriptsize 1} & $128/3\,\mathrm{i}$ & $\nabla_{a}F^{(5)}_{\alpha \beta b c d}\,F^{(5)}_{\gamma a b c d}\,\mathcal{P}_{\delta}\,(\varepsilon_T)_{\alpha \beta \gamma \delta}$ & && \\
\addlinespace[3pt]\multicolumn{6}{@{}l}{$\boldsymbol{G\,\mathcal D{}\overline{G}\,\mathcal{P}\,\varepsilon_N}$\enspace\textit{1 term}}\\*
{\scriptsize 2} & $128/3\,\mathrm{i}$ & $\mathcal D_{a}\overline{G}_{\alpha b c}\,G_{d e f}\,\mathcal{P}_{\alpha}\,(\varepsilon_N)_{a b c d e f}$ & && \\
\addlinespace[3pt]\multicolumn{6}{@{}l}{$\boldsymbol{G\,\mathcal D{}\overline{G}\,\mathcal{P}\,\varepsilon_T}$\enspace\textit{2 terms}}\\*
{\scriptsize 3} & $-256/3\,\mathrm{i}$ & $\mathcal D_{a}\overline{G}_{\alpha \beta \gamma}\,G_{\delta \epsilon a}\,\mathcal{P}_{\delta}\,(\varepsilon_T)_{\alpha \beta \gamma \epsilon}$ & {\scriptsize 4} & $256\,\mathrm{i}$ & $\mathcal D_{\alpha}\overline{G}_{\beta \gamma a}\,G_{\delta \epsilon a}\,\mathcal{P}_{\beta}\,(\varepsilon_T)_{\alpha \gamma \delta \epsilon}$ \\
\addlinespace[3pt]\multicolumn{6}{@{}l}{$\boldsymbol{R\,{G}^{2}\,\varepsilon_N}$\enspace\textit{2 terms}}\\*
{\scriptsize 5} & $-64/3\,\mathrm{i}$ & $G_{a b c}\,G_{d e f}\,R_{g h d e}\,(\varepsilon_N)_{a b c f g h}$ & {\scriptsize 6} & $64/3\,\mathrm{i}$ & $G_{a b c}\,G_{\alpha \beta d}\,R_{e f \alpha \beta}\,(\varepsilon_N)_{a b c d e f}$ \\
\end{longtable}}

\subsection{Four fields}
{\fontsize{9}{12}\selectfont\setlength{\tabcolsep}{0pt}\setlength{\LTleft}{0pt plus 1fil}\setlength{\LTright}{0pt plus 1fil}
\begin{longtable}{@{}Wr{13pt}@{\hspace{4pt}}Wr{36pt}@{\hspace{4pt}}Wl{\dimexpr.5\linewidth-63pt\relax}@{\hspace{12pt}}Wr{13pt}@{\hspace{4pt}}Wr{36pt}@{\hspace{4pt}}Wl{\dimexpr.5\linewidth-63pt\relax}@{}}
\caption{$\Lambda_{0}$ with four fields, even under the reversal of the orientation of the brane (DBI). Each entry $c\,M$ stands for $c\,M+\bar c\,\overline{M}$.}\label{tab:E-4-0-dbi}\\
\toprule
\endfirsthead
\multicolumn{6}{@{}l}{\small Table~\ref{tab:E-4-0-dbi} (continued)}\\
\toprule
\endhead
\bottomrule
\endlastfoot
\addlinespace[6pt]\multicolumn{6}{@{}l}{\textbf{Bulk fields only} (149 terms)}\\*\midrule
\addlinespace[3pt]\multicolumn{6}{@{}l}{$\boldsymbol{F^{(5)}\,{G}^{2}\,\overline{\mathcal{P}}}$\enspace\textit{12 terms}}\\*
{\scriptsize 1} & $-64\,\mathrm{i}$ & $F^{(5)}_{\alpha a b c d}\,G_{a b e}\,G_{c d e}\,\overline{\mathcal{P}}_{\alpha}$ & {\scriptsize 2} & $-128\,\mathrm{i}$ & $F^{(5)}_{\alpha a b c d}\,G_{a b e}\,G_{\alpha c e}\,\overline{\mathcal{P}}_{d}$ \\
{\scriptsize 3} & $64\,\mathrm{i}$ & $F^{(5)}_{\alpha a b c d}\,G_{a b e}\,G_{\alpha c d}\,\overline{\mathcal{P}}_{e}$ & {\scriptsize 4} & $-256/3\,\mathrm{i}$ & $F^{(5)}_{\alpha \beta a b c}\,G_{a b c}\,G_{\alpha \beta \gamma}\,\overline{\mathcal{P}}_{\gamma}$ \\
{\scriptsize 5} & $128\,\mathrm{i}$ & $F^{(5)}_{\alpha \beta a b c}\,G_{\gamma a b}\,G_{\alpha \beta \gamma}\,\overline{\mathcal{P}}_{c}$ & {\scriptsize 6} & $-64/3\,\mathrm{i}$ & $F^{(5)}_{\alpha \beta \gamma a b}\,G_{a b c}\,G_{\alpha \beta \gamma}\,\overline{\mathcal{P}}_{c}$ \\
{\scriptsize 7} & $128\,\mathrm{i}$ & $F^{(5)}_{\alpha \beta \gamma a b}\,G_{\alpha a c}\,G_{\beta \gamma c}\,\overline{\mathcal{P}}_{b}$ & {\scriptsize 8} & $-64\,\mathrm{i}$ & $F^{(5)}_{\alpha \beta \gamma a b}\,G_{\alpha a b}\,G_{\beta \gamma c}\,\overline{\mathcal{P}}_{c}$ \\
{\scriptsize 9} & $-128\,\mathrm{i}$ & $F^{(5)}_{\alpha \beta \gamma a b}\,G_{\alpha \delta a}\,G_{\beta \gamma b}\,\overline{\mathcal{P}}_{\delta}$ & {\scriptsize 10} & $-128\,\mathrm{i}$ & $F^{(5)}_{\alpha \beta \gamma a b}\,G_{\alpha \delta a}\,G_{\beta \gamma \delta}\,\overline{\mathcal{P}}_{b}$ \\
{\scriptsize 11} & $512/3\,\mathrm{i}$ & $F^{(5)}_{\alpha \beta \gamma \delta a}\,G_{\alpha a b}\,G_{\beta \gamma \delta}\,\overline{\mathcal{P}}_{b}$ & {\scriptsize 12} & $-256\,\mathrm{i}$ & $F^{(5)}_{\alpha \beta \gamma \delta a}\,G_{\alpha \epsilon a}\,G_{\beta \gamma \epsilon}\,\overline{\mathcal{P}}_{\delta}$ \\
\end{longtable}}

{\fontsize{9}{12}\selectfont\setlength{\tabcolsep}{0pt}\setlength{\LTleft}{0pt plus 1fil}\setlength{\LTright}{0pt plus 1fil}
\begin{longtable}{@{}Wr{13pt}@{\hspace{4pt}}Wr{36pt}@{\hspace{4pt}}Wl{\dimexpr.5\linewidth-63pt\relax}@{\hspace{12pt}}Wr{13pt}@{\hspace{4pt}}Wr{36pt}@{\hspace{4pt}}Wl{\dimexpr.5\linewidth-63pt\relax}@{}}
\caption{$\Lambda_{0}$ with four fields, odd under the reversal of the orientation of the brane (WZ). Each entry $c\,M$ stands for $c\,M+\bar c\,\overline{M}$.}\label{tab:E-4-0-wz}\\
\toprule
\endfirsthead
\multicolumn{6}{@{}l}{\small Table~\ref{tab:E-4-0-wz} (continued)}\\
\toprule
\endhead
\bottomrule
\endlastfoot
\addlinespace[6pt]\multicolumn{6}{@{}l}{\textbf{Bulk fields only} (44 terms)}\\*\midrule
\addlinespace[3pt]\multicolumn{6}{@{}l}{$\boldsymbol{F^{(5)}\,{G}^{2}\,\overline{\mathcal{P}}\,\varepsilon_T}$\enspace\textit{8 terms}}\\*
{\scriptsize 1} & $128/3$ & $F^{(5)}_{\alpha \beta a b c}\,G_{a b c}\,G_{\gamma \delta \epsilon}\,\overline{\mathcal{P}}_{\gamma}\,(\varepsilon_T)_{\alpha \beta \delta \epsilon}$ & {\scriptsize 2} & $-64$ & $F^{(5)}_{\alpha \beta a b c}\,G_{\gamma a b}\,G_{\gamma \delta \epsilon}\,\overline{\mathcal{P}}_{c}\,(\varepsilon_T)_{\alpha \beta \delta \epsilon}$ \\
{\scriptsize 3} & $64/3$ & $F^{(5)}_{\alpha \beta \gamma a b}\,G_{a c d}\,G_{\delta c d}\,\overline{\mathcal{P}}_{b}\,(\varepsilon_T)_{\alpha \beta \gamma \delta}$ & {\scriptsize 4} & $128/3$ & $F^{(5)}_{\alpha \beta \gamma a b}\,G_{a c d}\,G_{\delta b c}\,\overline{\mathcal{P}}_{d}\,(\varepsilon_T)_{\alpha \beta \gamma \delta}$ \\
{\scriptsize 5} & $-128/3$ & $F^{(5)}_{\alpha \beta \gamma a b}\,G_{\delta \epsilon a}\,G_{\delta \zeta b}\,\overline{\mathcal{P}}_{\zeta}\,(\varepsilon_T)_{\alpha \beta \gamma \epsilon}$ & {\scriptsize 6} & $64$ & $F^{(5)}_{\alpha \beta \gamma a b}\,G_{\delta \epsilon a}\,G_{\delta \epsilon \zeta}\,\overline{\mathcal{P}}_{b}\,(\varepsilon_T)_{\alpha \beta \gamma \zeta}$ \\
{\scriptsize 7} & $64/3$ & $F^{(5)}_{\alpha \beta \gamma \delta a}\,G_{\epsilon \zeta a}\,G_{\epsilon \zeta \eta}\,\overline{\mathcal{P}}_{\eta}\,(\varepsilon_T)_{\alpha \beta \gamma \delta}$ & {\scriptsize 8} & $32/9$ & $F^{(5)}_{\alpha \beta \gamma \delta a}\,G_{\epsilon \zeta \eta}\,G_{\epsilon \zeta \eta}\,\overline{\mathcal{P}}_{a}\,(\varepsilon_T)_{\alpha \beta \gamma \delta}$ \\
\addlinespace[3pt]\multicolumn{6}{@{}l}{$\boldsymbol{G\,\overline{G}\,\mathcal{P}\,\overline{\mathcal{P}}\,\varepsilon_N}$\enspace\textit{3 terms}}\\
\end{longtable}}

{\fontsize{9}{12}\selectfont\setlength{\tabcolsep}{0pt}\setlength{\LTleft}{0pt plus 1fil}\setlength{\LTright}{0pt plus 1fil}
\begin{longtable}{@{}Wr{13pt}@{\hspace{4pt}}Wr{36pt}@{\hspace{4pt}}Wl{\dimexpr.5\linewidth-63pt\relax}@{\hspace{12pt}}Wr{13pt}@{\hspace{4pt}}Wr{36pt}@{\hspace{4pt}}Wl{\dimexpr.5\linewidth-63pt\relax}@{}}
\caption{$\Lambda_{2}$ with four fields, even under the reversal of the orientation of the brane (DBI). Each entry $c\,M$ stands for $c\,M+\bar c\,\overline{M}$.}\label{tab:E-4-2-dbi}\\
\toprule
\endfirsthead
\multicolumn{6}{@{}l}{\small Table~\ref{tab:E-4-2-dbi} (continued)}\\
\toprule
\endhead
\bottomrule
\endlastfoot
\addlinespace[6pt]\multicolumn{6}{@{}l}{\textbf{Bulk fields only} (77 terms)}\\*\midrule
\addlinespace[3pt]\multicolumn{6}{@{}l}{$\boldsymbol{F^{(5)}\,G\,\overline{G}\,\mathcal{P}}$\enspace\textit{18 terms}}\\*
{\scriptsize 1} & $128\,\mathrm{i}$ & $F^{(5)}_{\alpha a b c d}\,G_{a b e}\,\overline{G}_{\alpha c e}\,\mathcal{P}_{d}$ & {\scriptsize 2} & $-64\,\mathrm{i}$ & $F^{(5)}_{\alpha a b c d}\,G_{a b e}\,\overline{G}_{\alpha c d}\,\mathcal{P}_{e}$ \\
{\scriptsize 3} & $-128/3\,\mathrm{i}$ & $F^{(5)}_{\alpha \beta a b c}\,G_{a b c}\,\overline{G}_{\alpha \beta \gamma}\,\mathcal{P}_{\gamma}$ & {\scriptsize 4} & $128/3\,\mathrm{i}$ & $F^{(5)}_{\alpha \beta a b c}\,G_{\alpha \beta \gamma}\,\overline{G}_{a b c}\,\mathcal{P}_{\gamma}$ \\
{\scriptsize 5} & $-64/3\,\mathrm{i}$ & $F^{(5)}_{\alpha \beta \gamma a b}\,G_{a b c}\,\overline{G}_{\alpha \beta \gamma}\,\mathcal{P}_{c}$ & {\scriptsize 6} & $-128\,\mathrm{i}$ & $F^{(5)}_{\alpha \beta \gamma a b}\,G_{\delta a b}\,\overline{G}_{\alpha \beta \delta}\,\mathcal{P}_{\gamma}$ \\
{\scriptsize 7} & $-128/3\,\mathrm{i}$ & $F^{(5)}_{\alpha \beta \gamma a b}\,G_{\delta a b}\,\overline{G}_{\alpha \beta \gamma}\,\mathcal{P}_{\delta}$ & {\scriptsize 8} & $128\,\mathrm{i}$ & $F^{(5)}_{\alpha \beta \gamma a b}\,G_{\alpha a b}\,\overline{G}_{\beta \gamma \delta}\,\mathcal{P}_{\delta}$ \\
{\scriptsize 9} & $-128\,\mathrm{i}$ & $F^{(5)}_{\alpha \beta \gamma a b}\,G_{\alpha \beta c}\,\overline{G}_{a b c}\,\mathcal{P}_{\gamma}$ & {\scriptsize 10} & $-128\,\mathrm{i}$ & $F^{(5)}_{\alpha \beta \gamma a b}\,G_{\alpha \beta c}\,\overline{G}_{\gamma a c}\,\mathcal{P}_{b}$ \\
{\scriptsize 11} & $64\,\mathrm{i}$ & $F^{(5)}_{\alpha \beta \gamma a b}\,G_{\alpha \beta c}\,\overline{G}_{\gamma a b}\,\mathcal{P}_{c}$ & {\scriptsize 12} & $128\,\mathrm{i}$ & $F^{(5)}_{\alpha \beta \gamma a b}\,G_{\alpha \delta a}\,\overline{G}_{\beta \gamma b}\,\mathcal{P}_{\delta}$ \\
\end{longtable}}

{\fontsize{9}{12}\selectfont\setlength{\tabcolsep}{0pt}\setlength{\LTleft}{0pt plus 1fil}\setlength{\LTright}{0pt plus 1fil}
\begin{longtable}{@{}Wr{13pt}@{\hspace{4pt}}Wr{36pt}@{\hspace{4pt}}Wl{\dimexpr.5\linewidth-63pt\relax}@{\hspace{12pt}}Wr{13pt}@{\hspace{4pt}}Wr{36pt}@{\hspace{4pt}}Wl{\dimexpr.5\linewidth-63pt\relax}@{}}
\caption{$\Lambda_{2}$ with four fields, odd under the reversal of the orientation of the brane (WZ). Each entry $c\,M$ stands for $c\,M+\bar c\,\overline{M}$.}\label{tab:E-4-2-wz}\\
\toprule
\endfirsthead
\multicolumn{6}{@{}l}{\small Table~\ref{tab:E-4-2-wz} (continued)}\\
\toprule
\endhead
\bottomrule
\endlastfoot
\addlinespace[6pt]\multicolumn{6}{@{}l}{\textbf{Bulk fields only} (46 terms)}\\*\midrule
\addlinespace[3pt]\multicolumn{6}{@{}l}{$\boldsymbol{F^{(5)}\,G\,\overline{G}\,\mathcal{P}\,\varepsilon_T}$\enspace\textit{12 terms}}\\*
{\scriptsize 1} & $64/3$ & $F^{(5)}_{\alpha a b c d}\,G_{a b c}\,\overline{G}_{\beta \gamma d}\,\mathcal{P}_{\delta}\,(\varepsilon_T)_{\alpha \beta \gamma \delta}$ & {\scriptsize 2} & $64$ & $F^{(5)}_{\alpha a b c d}\,G_{\beta a b}\,\overline{G}_{\gamma c d}\,\mathcal{P}_{\delta}\,(\varepsilon_T)_{\alpha \beta \gamma \delta}$ \\
{\scriptsize 3} & $64/3$ & $F^{(5)}_{\alpha a b c d}\,G_{\beta \gamma a}\,\overline{G}_{b c d}\,\mathcal{P}_{\delta}\,(\varepsilon_T)_{\alpha \beta \gamma \delta}$ & {\scriptsize 4} & $-64/3$ & $F^{(5)}_{\alpha \beta a b c}\,G_{a b c}\,\overline{G}_{\gamma \delta \epsilon}\,\mathcal{P}_{\gamma}\,(\varepsilon_T)_{\alpha \beta \delta \epsilon}$ \\
{\scriptsize 5} & $-64/3$ & $F^{(5)}_{\alpha \beta a b c}\,G_{\gamma \delta \epsilon}\,\overline{G}_{a b c}\,\mathcal{P}_{\gamma}\,(\varepsilon_T)_{\alpha \beta \delta \epsilon}$ & {\scriptsize 6} & $-64/3$ & $F^{(5)}_{\alpha \beta \gamma a b}\,G_{a c d}\,\overline{G}_{b c d}\,\mathcal{P}_{\delta}\,(\varepsilon_T)_{\alpha \beta \gamma \delta}$ \\
{\scriptsize 7} & $-128/3$ & $F^{(5)}_{\alpha \beta \gamma a b}\,G_{\delta a b}\,\overline{G}_{\delta \epsilon \zeta}\,\mathcal{P}_{\epsilon}\,(\varepsilon_T)_{\alpha \beta \gamma \zeta}$ & {\scriptsize 8} & $256/3$ & $F^{(5)}_{\alpha \beta \gamma a b}\,G_{\delta \epsilon a}\,\overline{G}_{\delta \zeta b}\,\mathcal{P}_{\zeta}\,(\varepsilon_T)_{\alpha \beta \gamma \epsilon}$ \\
\end{longtable}}

{\fontsize{9}{12}\selectfont\setlength{\tabcolsep}{0pt}\setlength{\LTleft}{0pt plus 1fil}\setlength{\LTright}{0pt plus 1fil}
\begin{longtable}{@{}Wr{13pt}@{\hspace{4pt}}Wr{36pt}@{\hspace{4pt}}Wl{\dimexpr.5\linewidth-63pt\relax}@{\hspace{12pt}}Wr{13pt}@{\hspace{4pt}}Wr{36pt}@{\hspace{4pt}}Wl{\dimexpr.5\linewidth-63pt\relax}@{}}
\caption{$\Lambda_{4}$ with four fields, even under the reversal of the orientation of the brane (DBI). Each entry $c\,M$ stands for $c\,M+\bar c\,\overline{M}$.}\label{tab:E-4-4-dbi}\\
\toprule
\endfirsthead
\multicolumn{6}{@{}l}{\small Table~\ref{tab:E-4-4-dbi} (continued)}\\
\toprule
\endhead
\bottomrule
\endlastfoot
\addlinespace[3pt]\multicolumn{6}{@{}l}{$\boldsymbol{F^{(5)}\,{G}^{2}\,\mathcal{P}}$\enspace\textit{3 terms}}\\*
{\scriptsize 1} & $-64\,\mathrm{i}$ & $F^{(5)}_{\alpha a b c d}\,G_{a b e}\,G_{c d e}\,\mathcal{P}_{\alpha}$ & {\scriptsize 2} & $128\,\mathrm{i}$ & $F^{(5)}_{\alpha \beta \gamma a b}\,G_{a b c}\,G_{\alpha \beta c}\,\mathcal{P}_{\gamma}$ \\
{\scriptsize 3} & $256\,\mathrm{i}$ & $F^{(5)}_{\alpha \beta \gamma a b}\,G_{\alpha \delta a}\,G_{\beta \delta b}\,\mathcal{P}_{\gamma}$ & && \\
\addlinespace[3pt]\multicolumn{6}{@{}l}{$\boldsymbol{{G}^{4}}$\enspace\textit{10 terms}}\\*
{\scriptsize 4} & $-4/3$ & $G_{a b c}\,G_{d e f}\,G_{d e f}\,G_{a b c}$ & {\scriptsize 5} & $8$ & $G_{a b c}\,G_{d e f}\,G_{a d e}\,G_{b c f}$ \\
{\scriptsize 6} & $-16/3$ & $G_{a b c}\,G_{a d e}\,G_{b d f}\,G_{c e f}$ & {\scriptsize 7} & $-16$ & $G_{a b c}\,G_{a b d}\,G_{\alpha \beta d}\,G_{\alpha \beta c}$ \\
{\scriptsize 8} & $8/3$ & $G_{a b c}\,G_{a b c}\,G_{\alpha \beta d}\,G_{\alpha \beta d}$ & {\scriptsize 9} & $-64/3$ & $G_{a b c}\,G_{\alpha \beta a}\,G_{\alpha \gamma b}\,G_{\beta \gamma c}$ \\
{\scriptsize 10} & $4$ & $G_{\alpha \beta a}\,G_{\gamma \delta b}\,G_{\gamma \delta b}\,G_{\alpha \beta a}$ & {\scriptsize 11} & $8$ & $G_{\alpha \beta a}\,G_{\gamma \delta b}\,G_{\gamma \delta a}\,G_{\alpha \beta b}$ \\
\end{longtable}}

{\fontsize{9}{12}\selectfont\setlength{\tabcolsep}{0pt}\setlength{\LTleft}{0pt plus 1fil}\setlength{\LTright}{0pt plus 1fil}
\begin{longtable}{@{}Wr{13pt}@{\hspace{4pt}}Wr{36pt}@{\hspace{4pt}}Wl{\dimexpr.5\linewidth-63pt\relax}@{\hspace{12pt}}Wr{13pt}@{\hspace{4pt}}Wr{36pt}@{\hspace{4pt}}Wl{\dimexpr.5\linewidth-63pt\relax}@{}}
\caption{$\Lambda_{4}$ with four fields, odd under the reversal of the orientation of the brane (WZ). Each entry $c\,M$ stands for $c\,M+\bar c\,\overline{M}$.}\label{tab:E-4-4-wz}\\
\toprule
\endfirsthead
\multicolumn{6}{@{}l}{\small Table~\ref{tab:E-4-4-wz} (continued)}\\
\toprule
\endhead
\bottomrule
\endlastfoot
\addlinespace[3pt]\multicolumn{6}{@{}l}{$\boldsymbol{{G}^{4}\,\varepsilon_N}$\enspace\textit{3 terms}}\\*
{\scriptsize 1} & $-8/9\,\mathrm{i}$ & \multicolumn{4}{@{}l@{}}{$G_{a b c}\,G_{d e f}\,G_{g h i}\,G_{d g h}\,(\varepsilon_N)_{a b c e f i}$} \\
{\scriptsize 2} & $8/3\,\mathrm{i}$ & $G_{a b c}\,G_{d e f}\,G_{\alpha \beta g}\,G_{\alpha \beta d}\,(\varepsilon_N)_{a b c e f g}$ & {\scriptsize 3} & $32/9\,\mathrm{i}$ & $G_{a b c}\,G_{\alpha \beta d}\,G_{\alpha \gamma e}\,G_{\beta \gamma f}\,(\varepsilon_N)_{a b c d e f}$ \\
\addlinespace[3pt]\multicolumn{6}{@{}l}{$\boldsymbol{{G}^{4}\,\varepsilon_T}$\enspace\textit{5 terms}}\\*
{\scriptsize 4} & $8\,\mathrm{i}$ & $G_{a b c}\,G_{a b d}\,G_{\alpha \beta d}\,G_{\gamma \delta c}\,(\varepsilon_T)_{\alpha \beta \gamma \delta}$ & {\scriptsize 5} & $-4/3\,\mathrm{i}$ & $G_{a b c}\,G_{a b c}\,G_{\alpha \beta d}\,G_{\gamma \delta d}\,(\varepsilon_T)_{\alpha \beta \gamma \delta}$ \\
{\scriptsize 6} & $32/3\,\mathrm{i}$ & $G_{a b c}\,G_{\alpha \beta a}\,G_{\gamma \delta b}\,G_{\gamma \epsilon c}\,(\varepsilon_T)_{\alpha \beta \delta \epsilon}$ & {\scriptsize 7} & $-8\,\mathrm{i}$ & $G_{\alpha \beta a}\,G_{\gamma \delta b}\,G_{\epsilon \zeta b}\,G_{\epsilon \zeta a}\,(\varepsilon_T)_{\alpha \beta \gamma \delta}$ \\
{\scriptsize 8} & $4\,\mathrm{i}$ & $G_{\alpha \beta a}\,G_{\gamma \delta a}\,G_{\epsilon \zeta b}\,G_{\epsilon \zeta b}\,(\varepsilon_T)_{\alpha \beta \gamma \delta}$ & && \\
\end{longtable}}

\subsection{The axion and the Pontryagin densities}
{\fontsize{9}{12}\selectfont\setlength{\tabcolsep}{0pt}\setlength{\LTleft}{0pt plus 1fil}\setlength{\LTright}{0pt plus 1fil}
\begin{longtable}{@{}Wr{13pt}@{\hspace{4pt}}Wr{36pt}@{\hspace{4pt}}Wl{\dimexpr.5\linewidth-63pt\relax}@{\hspace{12pt}}Wr{13pt}@{\hspace{4pt}}Wr{36pt}@{\hspace{4pt}}Wl{\dimexpr.5\linewidth-63pt\relax}@{}}
\caption{The coupling \eqref{eq:CP-odd_t8R2} of the axion to the Pontryagin densities, expanded with the Gauss and Ricci equations for $R_T$ and $R_N$.}\label{tab:E-C0R2}\\
\toprule
\endfirsthead
\multicolumn{6}{@{}l}{\small Table~\ref{tab:E-C0R2} (continued)}\\
\toprule
\endhead
\bottomrule
\endlastfoot
\addlinespace[3pt]\multicolumn{6}{@{}l}{$\boldsymbol{C_0\,\varepsilon_T}$\enspace\textit{18 terms}}\\*
{\scriptsize 1} & $-256$ & $C_0\,(\varepsilon_T)_{\alpha \beta \gamma \delta}\,R_{\epsilon \zeta \alpha \beta}\,R_{\epsilon \zeta \gamma \delta}$ & {\scriptsize 2} & $-256$ & $C_0\,(\varepsilon_T)_{\alpha \beta \gamma \delta}\,R_{\epsilon \zeta \alpha \beta}\,\Omega_{b \epsilon \gamma}\,\Omega_{b \zeta \delta}$ \\
{\scriptsize 3} & $256$ & $C_0\,(\varepsilon_T)_{\alpha \beta \gamma \delta}\,R_{\epsilon \zeta \alpha \beta}\,\Omega_{b \epsilon \delta}\,\Omega_{b \zeta \gamma}$ & {\scriptsize 4} & $-256$ & $C_0\,(\varepsilon_T)_{\alpha \beta \gamma \delta}\,\Omega_{a \epsilon \alpha}\,\Omega_{a \zeta \beta}\,R_{\epsilon \zeta \gamma \delta}$ \\
{\scriptsize 5} & $-256$ & $C_0\,(\varepsilon_T)_{\alpha \beta \gamma \delta}\,\Omega_{a \epsilon \alpha}\,\Omega_{a \zeta \beta}\,\Omega_{b \epsilon \gamma}\,\Omega_{b \zeta \delta}$ & {\scriptsize 6} & $256$ & $C_0\,(\varepsilon_T)_{\alpha \beta \gamma \delta}\,\Omega_{a \epsilon \alpha}\,\Omega_{a \zeta \beta}\,\Omega_{b \epsilon \delta}\,\Omega_{b \zeta \gamma}$ \\
{\scriptsize 7} & $256$ & $C_0\,(\varepsilon_T)_{\alpha \beta \gamma \delta}\,\Omega_{a \epsilon \beta}\,\Omega_{a \zeta \alpha}\,R_{\epsilon \zeta \gamma \delta}$ & {\scriptsize 8} & $256$ & $C_0\,(\varepsilon_T)_{\alpha \beta \gamma \delta}\,\Omega_{a \epsilon \beta}\,\Omega_{a \zeta \alpha}\,\Omega_{b \epsilon \gamma}\,\Omega_{b \zeta \delta}$ \\
{\scriptsize 9} & $-256$ & $C_0\,(\varepsilon_T)_{\alpha \beta \gamma \delta}\,\Omega_{a \epsilon \beta}\,\Omega_{a \zeta \alpha}\,\Omega_{b \epsilon \delta}\,\Omega_{b \zeta \gamma}$ & {\scriptsize 10} & $256$ & $C_0\,(\varepsilon_T)_{\alpha \beta \gamma \delta}\,R_{a b \alpha \beta}\,R_{a b \gamma \delta}$ \\
\end{longtable}}

\bibliographystyle{JHEP}
\bibliography{references}

@article{Bachas:1999um,
    author = "Bachas, Constantin P. and Bain, Pascal and Green, Michael B.",
    title = "{Curvature terms in D-brane actions and their M theory origin}",
    eprint = "hep-th/9903210",
    archivePrefix = "arXiv",
    reportNumber = "LPTENS-99-07, DAMTP-1999-14",
    doi = "10.1088/1126-6708/1999/05/011",
    journal = "JHEP",
    volume = "05",
    pages = "011",
    year = "1999"
}

@article{Liu:2019ses,
    author = "Liu, James T. and Minasian, Ruben",
    title = "{Higher-derivative couplings in string theory: five-point contact terms}",
    eprint = "1912.10974",
    archivePrefix = "arXiv",
    primaryClass = "hep-th",
    reportNumber = "IPhT-t19/168, LCTP-19-36",
    doi = "10.1016/j.nuclphysb.2021.115386",
    journal = "Nucl. Phys. B",
    volume = "967",
    pages = "115386",
    year = "2021"
}

@article{Green:2000ke,
    author = "Green, Michael B. and Gutperle, Michael",
    title = "{D instanton induced interactions on a D3-brane}",
    eprint = "hep-th/0002011",
    archivePrefix = "arXiv",
    reportNumber = "DAMTP-2000-6, HUTP-00-A001",
    doi = "10.1088/1126-6708/2000/02/014",
    journal = "JHEP",
    volume = "02",
    pages = "014",
    year = "2000"
}

@article{Scheinpflug:2026vaw,
    author = "Scheinpflug, Jaroslav and Wang, Yuchen and Yin, Xi",
    title = "{D-instanton Effects on a D3-brane}",
    eprint = "2602.21281",
    archivePrefix = "arXiv",
    primaryClass = "hep-th",
    month = "2",
    year = "2026"
}

@article{Lin:2015ixa,
    author = "Lin, Ying-Hsuan and Shao, Shu-Heng and Wang, Yifan and Yin, Xi",
    title = "{Higher derivative couplings in theories with sixteen supersymmetries}",
    eprint = "1503.02077",
    archivePrefix = "arXiv",
    primaryClass = "hep-th",
    reportNumber = "MIT-CTP-4648",
    doi = "10.1103/PhysRevD.92.125017",
    journal = "Phys. Rev. D",
    volume = "92",
    number = "12",
    pages = "125017",
    year = "2015"
}

@article{Green:1996um,
    author = "Green, Michael B. and Gutperle, Michael",
    title = "{Light cone supersymmetry and d-branes}",
    eprint = "hep-th/9604091",
    archivePrefix = "arXiv",
    reportNumber = "DAMTP-96-34",
    doi = "10.1016/0550-3213(96)00352-5",
    journal = "Nucl. Phys. B",
    volume = "476",
    pages = "484--514",
    year = "1996"
}

@article{Garousi:1998fg,
    author = "Garousi, Mohammad R. and Myers, Robert C.",
    title = "{World volume interactions on D-branes}",
    eprint = "hep-th/9809100",
    archivePrefix = "arXiv",
    reportNumber = "UCSB-NSF-ITP-98-084, MCGILL-98-21, IPM-P-98-12",
    doi = "10.1016/S0550-3213(98)00792-5",
    journal = "Nucl. Phys. B",
    volume = "542",
    pages = "73--88",
    year = "1999"
}

@article{Garousi:1996ad,
    author = "Garousi, Mohammad R. and Myers, Robert C.",
    title = "{Superstring scattering from D-branes}",
    eprint = "hep-th/9603194",
    archivePrefix = "arXiv",
    reportNumber = "MCGILL-96-08",
    doi = "10.1016/0550-3213(96)00316-1",
    journal = "Nucl. Phys. B",
    volume = "475",
    pages = "193--224",
    year = "1996"
}

@article{Garousi:2009dj,
    author = "Garousi, Mohammad R.",
    title = "{T-duality of Curvature terms in D-brane actions}",
    eprint = "0911.0255",
    archivePrefix = "arXiv",
    primaryClass = "hep-th",
    doi = "10.1007/JHEP02(2010)002",
    journal = "JHEP",
    volume = "02",
    pages = "002",
    year = "2010"
}

@article{Robbins:2014ara,
    author = "Robbins, Daniel and Wang, Zhao",
    title = "{Higher Derivative Corrections to O-plane Actions: NS-NS Sector}",
    eprint = "1401.4180",
    archivePrefix = "arXiv",
    primaryClass = "hep-th",
    reportNumber = "MIFPA-14-03",
    doi = "10.1007/JHEP05(2014)072",
    journal = "JHEP",
    volume = "05",
    pages = "072",
    year = "2014"
}

@article{Garousi:2014oya,
    author = "Garousi, Mohammad R.",
    title = "{T-duality of O-plane action at order $ \alpha'^2$}",
    eprint = "1412.8131",
    archivePrefix = "arXiv",
    primaryClass = "hep-th",
    doi = "10.1016/j.physletb.2015.05.049",
    journal = "Phys. Lett. B",
    volume = "747",
    pages = "53--58",
    year = "2015"
}

@article{Liu:2022bfg,
    author = "Liu, James T. and Minasian, Ruben and Savelli, Raffaele and Schachner, Andreas",
    title = "{Type IIB at eight derivatives: insights from Superstrings, Superfields and Superparticles}",
    eprint = "2205.11530",
    archivePrefix = "arXiv",
    primaryClass = "hep-th",
    doi = "10.1007/JHEP08(2022)267",
    journal = "JHEP",
    volume = "08",
    pages = "267",
    year = "2022"
}

@article{Hashimoto:1996kf,
    author = "Hashimoto, A. and Klebanov, Igor R.",
    title = "{Decay of excited D-branes}",
    eprint = "hep-th/9604065",
    archivePrefix = "arXiv",
    reportNumber = "PUPT-1612",
    doi = "10.1016/0370-2693(96)00621-1",
    journal = "Phys. Lett. B",
    volume = "381",
    pages = "437--445",
    year = "1996"
}

@article{Bischof:2023uor,
    author = "Bischof, Andreas and Haack, Michael and Stieberger, Stephan",
    title = "{Scattering three closed strings off a Dp-brane in pure spinor formalism}",
    eprint = "2308.04175",
    archivePrefix = "arXiv",
    primaryClass = "hep-th",
    reportNumber = "MPP-2023-79, LMU-ASC 28/23",
    doi = "10.1007/JHEP10(2023)184",
    journal = "JHEP",
    volume = "10",
    pages = "184",
    year = "2023"
}

@article{Hashimoto:1996bf,
    author = "Hashimoto, Akikazu and Klebanov, Igor R.",
    editor = "Dijkgraaf, R. and Klebanov, Igor R. and Narain, K. S. and Randjbar-Daemi, S.",
    title = "{Scattering of strings from D-branes}",
    eprint = "hep-th/9611214",
    archivePrefix = "arXiv",
    reportNumber = "PUPT-1669",
    doi = "10.1016/S0920-5632(97)00074-1",
    journal = "Nucl. Phys. B Proc. Suppl.",
    volume = "55",
    pages = "118--133",
    year = "1997"
}

@article{Green:2005qr,
    author = "Green, Michael B. and Peeters, Kasper and Stahn, Christian",
    title = "{Superfield integrals in high dimensions}",
    eprint = "hep-th/0506161",
    archivePrefix = "arXiv",
    reportNumber = "AEI-2005-113, DAMTP-2005-54",
    doi = "10.1088/1126-6708/2005/08/093",
    journal = "JHEP",
    volume = "08",
    pages = "093",
    year = "2005"
}

@article{McAllister:2025qwq,
    author = "McAllister, Liam and Schachner, Andreas",
    title = "{TASI Lectures on de Sitter Vacua}",
    eprint = "2512.17095",
    archivePrefix = "arXiv",
    primaryClass = "hep-th",
    month = "12",
    year = "2025"
}

@article{Garousi:2010ki,
    author = "Garousi, Mohammad R.",
    title = "{Ramond-Ramond field strength couplings on D-branes}",
    eprint = "1002.0903",
    archivePrefix = "arXiv",
    primaryClass = "hep-th",
    doi = "10.1007/JHEP03(2010)126",
    journal = "JHEP",
    volume = "03",
    pages = "126",
    year = "2010"
}

@article{Jalali:2016xtv,
    author = "Jalali, Ali and Garousi, Mohammad R.",
    title = "{Higher derivative corrections to the Wess-Zumino action}",
    eprint = "1606.02082",
    archivePrefix = "arXiv",
    primaryClass = "hep-th",
    doi = "10.1103/PhysRevD.94.086002",
    journal = "Phys. Rev. D",
    volume = "94",
    number = "8",
    pages = "086002",
    year = "2016"
}

@article{Jalali:2015xca,
    author = "Jalali, Ali and Garousi, Mohammad R.",
    title = "{D-brane action at order {\ensuremath{\alpha}}'$^2$}",
    eprint = "1506.02130",
    archivePrefix = "arXiv",
    primaryClass = "hep-th",
    doi = "10.1103/PhysRevD.92.106004",
    journal = "Phys. Rev. D",
    volume = "92",
    number = "10",
    pages = "106004",
    year = "2015"
}

@article{Liu:2025uqu,
    author = "Liu, James T. and Minasian, Ruben and Savelli, Raffaele and Schachner, Andreas",
    title = "{Type IIB at eight derivatives: five-point axio-dilaton couplings}",
    eprint = "2507.07934",
    archivePrefix = "arXiv",
    primaryClass = "hep-th",
    reportNumber = "LITP-25-10, LMU-ASC 19/25",
    doi = "10.1007/JHEP09(2025)158",
    journal = "JHEP",
    volume = "09",
    pages = "158",
    year = "2025"
}

@article{Stieberger:2009hq,
    author = "Stieberger, S.",
    title = "{Open {\&} Closed vs. Pure Open String Disk Amplitudes}",
    eprint = "0907.2211",
    archivePrefix = "arXiv",
    primaryClass = "hep-th",
    reportNumber = "MPP-2008-01",
    month = "7",
    year = "2009"
}

@article{Mafra:2011nv,
    author = "Mafra, Carlos R. and Schlotterer, Oliver and Stieberger, Stephan",
    title = "{Complete N-Point Superstring Disk Amplitude I. Pure Spinor Computation}",
    eprint = "1106.2645",
    archivePrefix = "arXiv",
    primaryClass = "hep-th",
    reportNumber = "AEI-2011-34, MPP-2011-47",
    doi = "10.1016/j.nuclphysb.2013.04.023",
    journal = "Nucl. Phys. B",
    volume = "873",
    pages = "419--460",
    year = "2013"
}

@article{Mafra:2011nw,
    author = "Mafra, Carlos R. and Schlotterer, Oliver and Stieberger, Stephan",
    title = "{Complete N-Point Superstring Disk Amplitude II. Amplitude and Hypergeometric Function Structure}",
    eprint = "1106.2646",
    archivePrefix = "arXiv",
    primaryClass = "hep-th",
    reportNumber = "AEI-2011-35, MPP-2011-65",
    doi = "10.1016/j.nuclphysb.2013.04.022",
    journal = "Nucl. Phys. B",
    volume = "873",
    pages = "461--513",
    year = "2013"
}

@article{Bern:2008qj,
    author = "Bern, Z. and Carrasco, J. J. M. and Johansson, Henrik",
    title = "{New Relations for Gauge-Theory Amplitudes}",
    eprint = "0805.3993",
    archivePrefix = "arXiv",
    primaryClass = "hep-ph",
    reportNumber = "UCLA-07-TEP-15",
    doi = "10.1103/PhysRevD.78.085011",
    journal = "Phys. Rev. D",
    volume = "78",
    pages = "085011",
    year = "2008"
}

@article{Garousi:2022rcv,
    author = "Garousi, Mohammad R. and Karimi, Saman",
    title = "{Couplings of order six in the gauge field strength and the second fundamental form on Dp-branes at order {\ensuremath{\alpha}}'2}",
    eprint = "2207.09834",
    archivePrefix = "arXiv",
    primaryClass = "hep-th",
    doi = "10.1103/PhysRevD.106.066016",
    journal = "Phys. Rev. D",
    volume = "106",
    number = "6",
    pages = "066016",
    year = "2022"
}

@article{Wyllard:2000qe,
    author = "Wyllard, Niclas",
    title = "{Derivative corrections to D-brane actions with constant background fields}",
    eprint = "hep-th/0008125",
    archivePrefix = "arXiv",
    reportNumber = "DAMTP-2000-80",
    doi = "10.1016/S0550-3213(00)00780-X",
    journal = "Nucl. Phys. B",
    volume = "598",
    pages = "247--275",
    year = "2001"
}

@article{Broedel:2013aza,
    author = "Broedel, Johannes and Schlotterer, Oliver and Stieberger, Stephan and Terasoma, Tomohide",
    title = "{All order $\alpha^{\prime}$-expansion of superstring trees from the Drinfeld associator}",
    eprint = "1304.7304",
    archivePrefix = "arXiv",
    primaryClass = "hep-th",
    reportNumber = "DAMTP-2013-23, AEI-2013-195, MPP-2013-120",
    doi = "10.1103/PhysRevD.89.066014",
    journal = "Phys. Rev. D",
    volume = "89",
    number = "6",
    pages = "066014",
    year = "2014"
}

@article{Berends:1987me,
    author = "Berends, Frits A. and Giele, W. T.",
    title = "{Recursive Calculations for Processes with n Gluons}",
    reportNumber = "Print-88-0100 (LEIDEN)",
    doi = "10.1016/0550-3213(88)90442-7",
    journal = "Nucl. Phys. B",
    volume = "306",
    pages = "759--808",
    year = "1988"
}

@article{Mafra:2015vca,
    author = "Mafra, Carlos R. and Schlotterer, Oliver",
    title = "{Berends-Giele recursions and the BCJ duality in superspace and components}",
    eprint = "1510.08846",
    archivePrefix = "arXiv",
    primaryClass = "hep-th",
    reportNumber = "DAMTP-2015-69",
    doi = "10.1007/JHEP03(2016)097",
    journal = "JHEP",
    volume = "03",
    pages = "097",
    year = "2016"
}

@article{Giddings:2001yu,
    author = "Giddings, Steven B. and Kachru, Shamit and Polchinski, Joseph",
    title = "{Hierarchies from fluxes in string compactifications}",
    eprint = "hep-th/0105097",
    archivePrefix = "arXiv",
    doi = "10.1103/PhysRevD.66.106006",
    journal = "Phys. Rev. D",
    volume = "66",
    pages = "106006",
    year = "2002"
}

@article{Klebanov:2000hb,
    author = "Klebanov, Igor R. and Strassler, Matthew J.",
    title = "{Supergravity and a confining gauge theory: Duality cascades and chi SB resolution of naked singularities}",
    eprint = "hep-th/0007191",
    archivePrefix = "arXiv",
    doi = "10.1088/1126-6708/2000/08/052",
    journal = "JHEP",
    volume = "08",
    pages = "052",
    year = "2000"
}

@article{Grana:2001xn,
    author = "Gra\~na, Mariana and Polchinski, Joseph",
    title = "{Gauge/gravity duals with holomorphic dilaton}",
    eprint = "hep-th/0106014",
    archivePrefix = "arXiv",
    doi = "10.1103/PhysRevD.65.126005",
    journal = "Phys. Rev. D",
    volume = "65",
    pages = "126005",
    year = "2002"
}

@article{Green:1996dd,
    author = "Green, Michael B. and Harvey, Jeffrey A. and Moore, Gregory W.",
    title = "{I-brane inflow and anomalous couplings on D-branes}",
    eprint = "hep-th/9605033",
    archivePrefix = "arXiv",
    doi = "10.1088/0264-9381/14/1/008",
    journal = "Class. Quant. Grav.",
    volume = "14",
    pages = "47--52",
    year = "1997"
}

@article{Bischof:2020tnf,
    author = "Bischof, Andreas and Haack, Michael",
    title = "{Closed string disk amplitudes in the pure spinor formalism}",
    eprint = "2011.10392",
    archivePrefix = "arXiv",
    primaryClass = "hep-th",
    reportNumber = "LMU-ASC 45/20",
    doi = "10.1007/JHEP02(2021)206",
    journal = "JHEP",
    volume = "02",
    pages = "206",
    year = "2021"
}

@article{Bobev:2026eight,
    author = "Bobev, Nikolay and Gautason, Fridrik Freyr",
    title = "{The eight-derivative action of eleven-dimensional supergravity}",
    eprint = "2612.29286",
    archivePrefix = "arXiv",
    primaryClass = "hep-th",
    year = "2026"
}

@article{Berg:2026ufz,
    author = "Berg, Marcus and Haack, Michael and Zimmerman, Yonatan",
    title = "{One-loop amplitudes: string methods, infrared regularization, and automation}",
    eprint = "2603.26892",
    archivePrefix = "arXiv",
    primaryClass = "hep-th",
    doi = "10.1007/JHEP09(2026)104",
    journal = "JHEP",
    volume = "09",
    pages = "104",
    year = "2026"
}

@article{Kutasov:2004dj,
    author = "Kutasov, David",
    title = "{D-brane dynamics near NS5-branes}",
    eprint = "hep-th/0405058",
    archivePrefix = "arXiv",
    reportNumber = "EFI-04-16",
    year = "2004"
}

@misc{D3couplings,
    author = "Compagnin, Federico and Schachner, Andreas",
    title = "{The D3-brane couplings at order $(\alpha')^2$}",
    howpublished = "\url{https://github.com/Federico-Compagnin/d3-brane-alpha2-couplings}",
    year = "2026"
}

@article{Compagnin:2026yal,
    author = "Compagnin, Federico and Kim, Manki and Schachner, Andreas and Schreyer, Simon",
    title = "{D-brane actions at order $(\alpha')^2$ from M-theory}",
    eprint = "2612.27028",
    archivePrefix = "arXiv",
    primaryClass = "hep-th",
    month = "12",
    year = "2026"
}

@misc{Compagnin:2027annulus,
    author       = {Compagnin, Federico and Schachner, Andreas},
    title        = {{One-loop corrections to the D3-brane effective action}},
    howpublished = {\emph{In preparation}}
}

@misc{Compagnin:2027V1,
    author       = {Compagnin, Federico and Kim, Manki and Schachner, Andreas and Schreyer, Simon},
    title        = {{The Complete $(\alpha')^2$ Corrections to KPV}},
    howpublished = {\emph{In preparation}}
}

@misc{Compagnin:2027SMIIB,
    author       = {Compagnin, Federico and Halverson, James and Moritz, Jakob and Sheridan, Elijah},
    title        = {{Standard Models in type IIB string theory}},
    howpublished = {\emph{In preparation}}
}

@article{Liu:2013dna,
    author = "Liu, James T. and Minasian, Ruben",
    title = "{Higher-derivative couplings in string theory: dualities and the B-field}",
    eprint = "1304.3137",
    archivePrefix = "arXiv",
    primaryClass = "hep-th",
    doi = "10.1016/j.nuclphysb.2013.06.002",
    journal = "Nucl. Phys. B",
    volume = "874",
    pages = "413--470",
    year = "2013"
}

@article{Herderschee:2026ygp,
    author = "Herderschee, Aidan and Ivo, Victor and Lin, Henry W. and Wang, Yifan",
    title = "{Stringy Corrections from Gravity: Predictions for BFSS and ABJM}",
    eprint = "2611.25022",
    archivePrefix = "arXiv",
    primaryClass = "hep-th",
    month = "11",
    year = "2026"
}

@article{Green:2003an,
    author = "Green, Michael B. and Stahn, Christian",
    title = "{D3-branes on the Coulomb branch and instantons}",
    eprint = "hep-th/0308061",
    archivePrefix = "arXiv",
    doi = "10.1088/1126-6708/2003/09/052",
    journal = "JHEP",
    volume = "09",
    pages = "052",
    year = "2003"
}

@article{Kachru:2002gs,
    author = "Kachru, Shamit and Pearson, John and Verlinde, Herman L.",
    title = "{Brane / flux annihilation and the string dual of a nonsupersymmetric field theory}",
    eprint = "hep-th/0112197",
    archivePrefix = "arXiv",
    reportNumber = "SLAC-PUB-9083, SU-ITP-01-50, PUPT-2019",
    doi = "10.1088/1126-6708/2002/06/021",
    journal = "JHEP",
    volume = "06",
    pages = "021",
    year = "2002"
}

@article{Hebecker:2022zme,
    author = "Hebecker, Arthur and Schreyer, Simon and Venken, Victoria",
    title = "{Curvature corrections to KPV: do we need deep throats?}",
    eprint = "2208.02826",
    archivePrefix = "arXiv",
    primaryClass = "hep-th",
    doi = "10.1007/JHEP10(2022)166",
    journal = "JHEP",
    volume = "10",
    pages = "166",
    year = "2022"
}

@article{Schreyer:2022len,
    author = "Schreyer, Simon and Venken, Victoria",
    title = "{{\ensuremath{\alpha}}' corrections to KPV: an uplifting story}",
    eprint = "2212.07437",
    archivePrefix = "arXiv",
    primaryClass = "hep-th",
    doi = "10.1007/JHEP07(2023)235",
    journal = "JHEP",
    volume = "07",
    pages = "235",
    year = "2023"
}

@article{Schreyer:2024pml,
    author = "Schreyer, Simon",
    title = "{Higher order corrections to KPV: The nonabelian brane stack perspective}",
    eprint = "2402.13311",
    archivePrefix = "arXiv",
    primaryClass = "hep-th",
    doi = "10.1007/JHEP07(2024)075",
    journal = "JHEP",
    volume = "07",
    pages = "075",
    year = "2024"
}

@article{McAllister:2024lnt,
    author = "McAllister, Liam and Moritz, Jakob and Nally, Richard and Schachner, Andreas",
    title = "{Candidate de Sitter vacua}",
    eprint = "2406.13751",
    archivePrefix = "arXiv",
    primaryClass = "hep-th",
    reportNumber = "CERN-TH-2024-090",
    doi = "10.1103/PhysRevD.111.086015",
    journal = "Phys. Rev. D",
    volume = "111",
    number = "8",
    pages = "086015",
    year = "2025"
}

@article{Compagnin:2026pwm,
    author = "Compagnin, Federico and MacFadden, Nate and McAllister, Liam and Moritz, Jakob and Nally, Richard and Schachner, Andreas",
    title = "{A Landscape from a Polytope: One Million Candidate de Sitter Vacua}",
    eprint = "2612.06295",
    archivePrefix = "arXiv",
    primaryClass = "hep-th",
    reportNumber = "MIT-CTP/6157",
    month = "12",
    year = "2026"
}

@article{Buscher:1987sk,
    author = "Buscher, T. H.",
    title = "{A Symmetry of the String Background Field Equations}",
    reportNumber = "ITP-SB-87-21",
    doi = "10.1016/0370-2693(87)90769-6",
    journal = "Phys. Lett. B",
    volume = "194",
    pages = "59--62",
    year = "1987"
}

@article{Buscher:1987qj,
    author = "Buscher, T. H.",
    title = "{Path Integral Derivation of Quantum Duality in Nonlinear Sigma Models}",
    reportNumber = "ITP-SB-87-61",
    doi = "10.1016/0370-2693(88)90602-8",
    journal = "Phys. Lett. B",
    volume = "201",
    pages = "466--472",
    year = "1988"
}

@article{Bergshoeff:1996cy,
    author = "Bergshoeff, E. and De Roo, M.",
    title = "{D-branes and T duality}",
    eprint = "hep-th/9603123",
    archivePrefix = "arXiv",
    reportNumber = "UG-1-96",
    doi = "10.1016/0370-2693(96)00523-0",
    journal = "Phys. Lett. B",
    volume = "380",
    pages = "265--272",
    year = "1996"
}

@article{Chen:2009tr,
    author = "Chen, Yi-Xin and Du, Yi-Jian and Ma, Qian",
    title = "{Relations Between Closed String Amplitudes at Higher-order Tree Level and Open String Amplitudes}",
    eprint = "0901.1163",
    archivePrefix = "arXiv",
    primaryClass = "hep-th",
    doi = "10.1016/j.nuclphysb.2009.09.013",
    journal = "Nucl. Phys. B",
    volume = "824",
    pages = "314--330",
    year = "2010"
}

@article{Bjerrum-Bohr:2009ulz,
    author = "Bjerrum-Bohr, N. E. J. and Damgaard, Poul H. and Vanhove, Pierre",
    title = "{Minimal Basis for Gauge Theory Amplitudes}",
    eprint = "0907.1425",
    archivePrefix = "arXiv",
    primaryClass = "hep-th",
    reportNumber = "IHES-P-09-33, IPHT-T-09-092",
    doi = "10.1103/PhysRevLett.103.161602",
    journal = "Phys. Rev. Lett.",
    volume = "103",
    pages = "161602",
    year = "2009"
}

@article{Broedel:2013tta,
    author = "Broedel, Johannes and Schlotterer, Oliver and Stieberger, Stephan",
    title = "{Polylogarithms, Multiple Zeta Values and Superstring Amplitudes}",
    eprint = "1304.7267",
    archivePrefix = "arXiv",
    primaryClass = "hep-th",
    reportNumber = "DAMTP-2013-22, AEI-2013-194, MPP-2013-119",
    doi = "10.1002/prop.201300019",
    journal = "Fortsch. Phys.",
    volume = "61",
    pages = "812--870",
    year = "2013"
}

@article{Mafra:2016mcc,
    author = "Mafra, Carlos R. and Schlotterer, Oliver",
    title = "{Non-abelian $Z$-theory: Berends-Giele recursion for the $\alpha'$-expansion of disk integrals}",
    eprint = "1609.07078",
    archivePrefix = "arXiv",
    primaryClass = "hep-th",
    doi = "10.1007/JHEP01(2017)031",
    journal = "JHEP",
    volume = "01",
    pages = "031",
    year = "2017"
}

@article{Polchinski:1995mt,
    author = "Polchinski, Joseph",
    title = "{Dirichlet Branes and Ramond-Ramond charges}",
    eprint = "hep-th/9510017",
    archivePrefix = "arXiv",
    reportNumber = "NSF-ITP-95-122",
    doi = "10.1103/PhysRevLett.75.4724",
    journal = "Phys. Rev. Lett.",
    volume = "75",
    pages = "4724--4727",
    year = "1995"
}

@article{Garousi:2015mdg,
    author = "Garousi, Mohammad R.",
    title = "{Off-shell D-brane action at order $(\alpha')^2$ in flat spacetime}",
    eprint = "1511.01676",
    archivePrefix = "arXiv",
    primaryClass = "hep-th",
    doi = "10.1103/PhysRevD.93.066014",
    journal = "Phys. Rev. D",
    volume = "93",
    number = "6",
    pages = "066014",
    year = "2016"
}

@article{Green:1996bh,
    author = "Green, Michael B. and Hull, Christopher M. and Townsend, Paul K.",
    title = "{D-brane Wess-Zumino actions, t duality and the cosmological constant}",
    eprint = "hep-th/9604119",
    archivePrefix = "arXiv",
    reportNumber = "RU-96-20, DAMTP-96-41, QMW-PH-96-6",
    doi = "10.1016/0370-2693(96)00643-0",
    journal = "Phys. Lett. B",
    volume = "382",
    pages = "65--72",
    year = "1996"
}

@article{Hassan:1999bv,
    author = "Hassan, S. F.",
    title = "{T duality, space-time spinors and RR fields in curved backgrounds}",
    eprint = "hep-th/9907152",
    archivePrefix = "arXiv",
    reportNumber = "CPHT-S723-0799",
    doi = "10.1016/S0550-3213(99)00684-7",
    journal = "Nucl. Phys. B",
    volume = "568",
    pages = "145--161",
    year = "2000"
}

@article{Gubser:1996wt,
    author = "Gubser, Steven S. and Hashimoto, A. and Klebanov, Igor R. and Maldacena, Juan Martin",
    title = "{Gravitational lensing by p-branes}",
    eprint = "hep-th/9601057",
    archivePrefix = "arXiv",
    reportNumber = "PUPT-1586",
    doi = "10.1016/0550-3213(96)00182-4",
    journal = "Nucl. Phys. B",
    volume = "472",
    pages = "231--248",
    year = "1996"
}

@article{Tseytlin:1996it,
    author = "Tseytlin, Arkady A.",
    title = "{Selfduality of Born-Infeld action and Dirichlet three-brane of type IIB superstring theory}",
    eprint = "hep-th/9602064",
    archivePrefix = "arXiv",
    reportNumber = "IMPERIAL-TP-95-96-26",
    doi = "10.1016/0550-3213(96)00173-3",
    journal = "Nucl. Phys. B",
    volume = "469",
    pages = "51--67",
    year = "1996"
}

@article{Green:1996qg,
    author = "Green, Michael B. and Gutperle, Michael",
    title = "{Comments on three-branes}",
    eprint = "hep-th/9602077",
    archivePrefix = "arXiv",
    reportNumber = "DAMTP-96-12",
    doi = "10.1016/0370-2693(96)00331-0",
    journal = "Phys. Lett. B",
    volume = "377",
    pages = "28--35",
    year = "1996"
}

@article{Becker:2010ij,
    author = "Becker, Katrin and Guo, Guangyu and Robbins, Daniel",
    title = "{Higher Derivative Brane Couplings from T-Duality}",
    eprint = "1007.0441",
    archivePrefix = "arXiv",
    primaryClass = "hep-th",
    reportNumber = "MIFP-10-29",
    doi = "10.1007/JHEP09(2010)029",
    journal = "JHEP",
    volume = "09",
    pages = "029",
    year = "2010"
}

@article{Garousi:2011ut,
    author = "Garousi, Mohammad R. and Mir, Mozhgan",
    title = "{Towards extending the Chern-Simons couplings at order $O(\alpha'^2)$}",
    eprint = "1102.5510",
    archivePrefix = "arXiv",
    primaryClass = "hep-th",
    doi = "10.1007/JHEP05(2011)066",
    journal = "JHEP",
    volume = "05",
    pages = "066",
    year = "2011"
}

@article{Becker:2011ar,
    author = "Becker, Katrin and Guo, Guangyu and Robbins, Daniel",
    title = "{Four-Derivative Brane Couplings from String Amplitudes}",
    eprint = "1110.3831",
    archivePrefix = "arXiv",
    primaryClass = "hep-th",
    doi = "10.1007/JHEP12(2011)050",
    journal = "JHEP",
    volume = "12",
    pages = "050",
    year = "2011"
}

@article{BabaeiVelni:2016lpf,
    author = "Babaei Velni, Komeil",
    title = "{$T$-dual Ramond-Ramond couplings on D-branes from $S$-matrix elements}",
    eprint = "1603.00678",
    archivePrefix = "arXiv",
    primaryClass = "hep-th",
    doi = "10.1103/PhysRevD.93.066009",
    journal = "Phys. Rev. D",
    volume = "93",
    pages = "066009",
    year = "2016"
}

@article{Cheung:1997az,
    author = "Cheung, Yeuk-Kwan E. and Yin, Zheng",
    title = "{Anomalies, branes, and currents}",
    eprint = "hep-th/9710206",
    archivePrefix = "arXiv",
    reportNumber = "PUPT-1732, LBNL-40347, UCB-PTH-97-25",
    doi = "10.1016/S0550-3213(98)00115-1",
    journal = "Nucl. Phys. B",
    volume = "517",
    pages = "69--91",
    year = "1998"
}

@article{Craps:1998tw,
    author = "Craps, Ben and Roose, Frederik",
    title = "{(Non)anomalous D-brane and O-plane couplings: The Normal bundle}",
    eprint = "hep-th/9812149",
    archivePrefix = "arXiv",
    reportNumber = "KUL-TF-98-58",
    doi = "10.1016/S0370-2693(99)00164-1",
    journal = "Phys. Lett. B",
    volume = "450",
    pages = "358",
    year = "1999"
}

@article{Paulos:2008tn,
    author = "Paulos, Miguel F.",
    title = "{Higher derivative terms including the Ramond-Ramond five-form}",
    eprint = "0804.0763",
    archivePrefix = "arXiv",
    primaryClass = "hep-th",
    doi = "10.1088/1126-6708/2008/10/047",
    journal = "JHEP",
    volume = "10",
    pages = "047",
    year = "2008"
}

@article{Witten:1995gf,
    author = "Witten, Edward",
    title = "{On $S$-duality in Abelian gauge theory}",
    eprint = "hep-th/9505186",
    archivePrefix = "arXiv",
    reportNumber = "IASSNS-HEP-95-36",
    doi = "10.1007/BF01671570",
    journal = "Selecta Math.",
    volume = "1",
    pages = "383",
    year = "1995"
}

@article{Herderschee:2026completion,
    author = "Herderschee, Aidan and Ivo, Victor and Lin, Henry W. and Wang, Yifan",
    title = "{Completing the Leading Stringy Corrections to Type II Supergravity}",
    eprint = "2612.25096",
    archivePrefix = "arXiv",
    primaryClass = "hep-th",
    reportNumber = "PUPT-2669, MIT-CTP/6187",
    month = "12",
    year = "2026"
}

@article{DeWolfe:2002nn,
    author = "DeWolfe, Oliver and Giddings, Steven B.",
    title = "{Scales and hierarchies in warped compactifications and brane worlds}",
    eprint = "hep-th/0208123",
    archivePrefix = "arXiv",
    reportNumber = "UCSB-02-04",
    doi = "10.1103/PhysRevD.67.066008",
    journal = "Phys. Rev. D",
    volume = "67",
    pages = "066008",
    year = "2003"
}

@article{Greene:1989ya,
    author = "Greene, Brian R. and Shapere, Alfred D. and Vafa, Cumrun and Yau, Shing-Tung",
    title = "{Stringy Cosmic Strings and Noncompact Calabi-Yau Manifolds}",
    reportNumber = "HUTP-89-A047, IASSNS-HEP-89-47",
    doi = "10.1016/0550-3213(90)90248-C",
    journal = "Nucl. Phys. B",
    volume = "337",
    pages = "1--36",
    year = "1990"
}

@article{Hanany:1996ie,
    author = "Hanany, Amihay and Witten, Edward",
    title = "{Type IIB superstrings, BPS monopoles, and three-dimensional gauge dynamics}",
    eprint = "hep-th/9611230",
    archivePrefix = "arXiv",
    reportNumber = "IASSNS-HEP-96-121",
    doi = "10.1016/S0550-3213(97)00157-0",
    journal = "Nucl. Phys. B",
    volume = "492",
    pages = "152--190",
    year = "1997"
}

@article{Gibbons:1995vg,
    author = "Gibbons, Gary W. and Green, Michael B. and Perry, Malcolm J.",
    title = "{Instantons and seven-branes in type IIB superstring theory}",
    eprint = "hep-th/9511080",
    archivePrefix = "arXiv",
    reportNumber = "DAMTP-R-95-56",
    doi = "10.1016/0370-2693(95)01565-5",
    journal = "Phys. Lett. B",
    volume = "370",
    pages = "37--44",
    year = "1996"
}

@article{Tseytlin:1996hi,
    author = "Tseytlin, Arkady A.",
    title = "{'No force' condition and BPS combinations of p-branes in eleven-dimensions and ten-dimensions}",
    eprint = "hep-th/9609212",
    archivePrefix = "arXiv",
    reportNumber = "IMPERIAL-TP-95-96-70",
    doi = "10.1016/S0550-3213(96)00692-X",
    journal = "Nucl. Phys. B",
    volume = "487",
    pages = "141--154",
    year = "1997"
}

@article{Maldacena:1997re,
    author = "Maldacena, Juan Martin",
    title = "{The Large $N$ limit of superconformal field theories and supergravity}",
    eprint = "hep-th/9711200",
    archivePrefix = "arXiv",
    reportNumber = "HUTP-97-A097, HUTP-98-A097",
    doi = "10.4310/ATMP.1998.v2.n2.a1",
    journal = "Adv. Theor. Math. Phys.",
    volume = "2",
    pages = "231--252",
    year = "1998"
}

@article{Candelas:1989js,
    author = "Candelas, Philip and de la Ossa, Xenia C.",
    title = "{Comments on Conifolds}",
    reportNumber = "UTTG-14-89",
    doi = "10.1016/0550-3213(90)90577-Z",
    journal = "Nucl. Phys. B",
    volume = "342",
    pages = "246--268",
    year = "1990"
}

@article{Callan:1991at,
    author = "Callan, Jr., Curtis G. and Harvey, Jeffrey A. and Strominger, Andrew",
    title = "{Supersymmetric string solitons}",
    eprint = "hep-th/9112030",
    archivePrefix = "arXiv",
    reportNumber = "EFI-91-66",
    month = "11",
    year = "1991"
}

@article{Gibbons:2000mx,
    author = "Gibbons, Gary W. and Hashimoto, Koji",
    title = "{Nonlinear electrodynamics in curved backgrounds}",
    eprint = "hep-th/0007019",
    archivePrefix = "arXiv",
    reportNumber = "DAMTP-2000-65, YITP-00-36",
    doi = "10.1088/1126-6708/2000/09/013",
    journal = "JHEP",
    volume = "09",
    pages = "013",
    year = "2000"
}

@article{Douglas:1995bn,
    author = "Douglas, Michael R.",
    editor = "Baulieu, L. and Kazakov, V. and Picco, M. and Windey, Paul and Di Francesco, P. and Douglas, Michael R.",
    title = "{Branes within branes}",
    eprint = "hep-th/9512077",
    archivePrefix = "arXiv",
    reportNumber = "RU-95-92",
    journal = "NATO Sci. Ser. C",
    volume = "520",
    pages = "267--275",
    year = "1999"
}

@article{Banks:1996nj,
    author = "Banks, Tom and Douglas, Michael R. and Seiberg, Nathan",
    title = "{Probing F theory with branes}",
    eprint = "hep-th/9605199",
    archivePrefix = "arXiv",
    reportNumber = "RU-96-41",
    doi = "10.1016/0370-2693(96)00808-8",
    journal = "Phys. Lett. B",
    volume = "387",
    pages = "278--281",
    year = "1996"
}

@article{Vafa:1996xn,
    author = "Vafa, Cumrun",
    title = "{Evidence for F theory}",
    eprint = "hep-th/9602022",
    archivePrefix = "arXiv",
    reportNumber = "HUTP-96-A004",
    doi = "10.1016/0550-3213(96)00172-1",
    journal = "Nucl. Phys. B",
    volume = "469",
    pages = "403--418",
    year = "1996"
}

\end{document}